\documentclass[11pt]{article}
\usepackage{latexsym,amssymb,amsmath}
\usepackage[dvips]{graphics,graphicx,epsfig,color}
\usepackage[lofdepth,lotdepth]{subfig}
\begin{document}
\title{\bf Generalized Rayleigh  high-frequency theory for the 2D Helmholtz equation in a half-space subject to a radiation condition at infinity and a Dirichlet
condition on  1D periodically-uneven boundaries II. Numerical results}
\author{Armand Wirgin\thanks{retired from LMA, CNRS, UPR 7051, Aix-Marseille Univ, Centrale
Marseille, F-13453 Marseille Cedex 13, France, ({\tt armand.wirgin@gmail.com})} }
\date{\today}
\maketitle
\begin{abstract}
My previous contribution generalized Rayleigh's  theory of
reflection gratings to 1D profiles of general shape. This was based on the use of an   outgoing and evanescent  plane wave representation of the diffracted field response of the grating to an incoming (propagative) TE plane wave, involved the employment of this representation in the Dirichlet boundary condition in order to solve for the amplitudes of the outgoing and evanescent plane waves, and was shown to  be achievable in either an outright numerical manner, or via a perturbation technique,  so as to yield high frequency approximations of the outgoing plane wave amplitudes, the latter having the important advantage of being in mathematically-explicit form. This property will be shown, in this second contribution, to make more understandable Rayleigh's remarks concerning diffraction gratings whose grooves are of rectangular shape. In addition, the domain of application and accuracy of both the full numerical and perturbation method predictions associated with the generalized Rayleigh theory will be established for reflection gratings with grooves of sinusoidal, triangular and rectangular shape.
\end{abstract}
\newline
\newline
Abbreviated title: Rayleigh's diffraction grating theory for a Dirichlet boundary condition revisited. II Numerics.
\newline
\newline
Corresponding author: Armand Wirgin, \\ e-mail: armand.wirgin@gmail.com
\newpage
\tableofcontents
\section{Introduction}\label{intro}
\subsection{Rayleigh's introduction to 'On the dynamical theory of gratings'}
The following lines constitute the introductory text in Rayleigh's second publication on diffraction gratings \cite{ra07}.

"In the usual theory of gratings, upon the lines laid down by Fresnel, the various parts of the primary wave-front after undergoing influences, whether affecting the phase or the amplitude, are conceived to pursue their course as if they still formed the fronts of waves of large area. This supposition, justifiable as an approximation when the grating interval is large, tends to fail altogether when the interval is reduced so as to be comparable with the wave-length. A simple example will best explain the nature of the failure. Consider a grating of perfectly reflecting material whose alternate parts are flat and parallel and equally wide, but so disposed as to form a groove of depth equal to a quarter wave-length, and upon this let light be incident perpendicularly. Upon Fresnel's principles the central regularly reflected
\begin{figure}[ht]
\begin{center}
\includegraphics[width=0.25\textwidth]{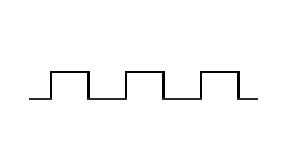}
\label{rectgrat}
\end{center}
\end{figure}
image must vanish, being constituted by the combination of equal and opposite vibrations. If the grating interval be large enough, this conclusion is approximately correct and could be verified by experiment. But now suppose that the grating interval is reduced until it is less than the wavelength of light. The conclusion is now entirely wide of the mark. Under the circumstances supposed there are no lateral spectra and the {\it whole} of the incident energy is necessarily thrown into the regular reflection, which is accordingly total instead of evanescent. A closer consideration shows that the recesses in this case act as resonators in a manner not covered by Fresnel's investigations, and illustrates the need of a theory more strictly dynamical."
\\\\
I will return to this text further on in the present contribution in an effort to discern what Rayleigh is trying to say here and how it is related to what he wrote in his earlier publication \cite{ra96}.
\subsection{Recollection of the 'more strictly dynamical' theory provided by Rayleigh in his first publication on diffraction gratings and its generalization}

 In a previous contribution \cite{wi26a} I generalized Rayleigh's  theory of
reflection gratings \cite{ra96} to 1D profiles of general shape. This: a) was based on the use of an   outgoing and evanescent  plane wave representation of the diffracted field response of the grating to an incoming (propagative) TE plane wave, b) involved the employment of this representation in the Dirichlet boundary condition in order to solve for the amplitudes of the outgoing and evanescent plane waves, c) and was shown to  be achievable in either an outright numerical manner, or via a perturbation technique,  so as to yield high frequency approximations of the outgoing plane wave amplitudes, the latter having the advantage of being in mathematically-explicit form. This latter property will  make more understandable the content of the above-quoted paragraph of \cite{ra07} concerning diffraction gratings with grooves of rectangular shape.

A natural follow-up of \cite{wi26a} is to determine the range of validity of the aforementioned  approximations, notably by comparison to their counterparts either in the fully-numerical Rayleigh method or some other more obviously-rigorous method. This program will be carried out in what follows for grating profiles of sinusoidal, triangular and rectangular shape.
\section{The formulation and proposals of methods of resolution of the scattering problem in the context of the Rayleigh theory}\label{boundval}
\begin{figure}[ht]
\begin{center}
\includegraphics[width=0.75\textwidth]{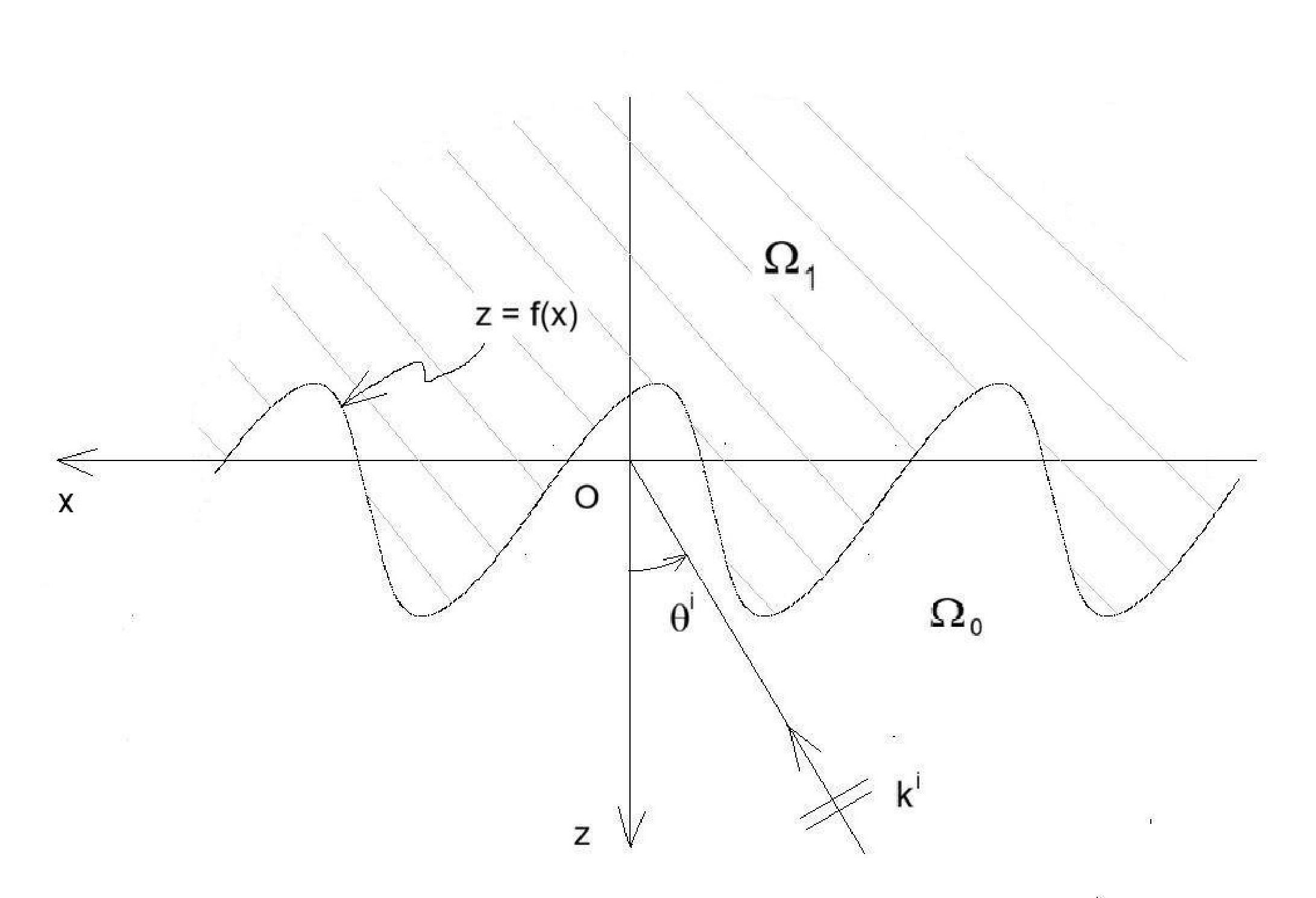}
\caption{Sagittal plane view of 2D scattering configuration.}
\label{config}
\end{center}
\end{figure}
Fig. \ref{config} describes the scattering configuration. The lower medium (vacuum) is separated from the upper (infinitely-conducting) medium by a
periodically-uneven (i.e., non-planar)  boundary, termed grating, whose profile (in the
$Oxyz$ cartesian coordinate system) is assumed, in the Rayleigh theory, to be describable by
$z=f(x)=f(x+d): \forall x\in \mathbb{R},\forall y\in \mathbb{R}$, with
$d$ the geometric period of the grating. $\mathbf{k}^{i}=\mathbf{k}^{i}(\theta^{i},\omega)=(ks^{i},0,kc^{i})$ is
the wavevector of the incident plane wave, oriented so that its $y$  component is nil,
$\theta^{i}$  the angle of incidence, $s^{i}=\sin\theta^{i}$, $c^{i}=\cos\theta^{i}$,
$\|k^{i}\|=k=\omega/c=2\pi/\lambda$, with $\omega$ the angular frequency, $c$ the velocity of electromagnetic waves in the vacuum and $\lambda$ the wavelength. The electric field vanishes in the upper medium and is therefore of no interest.

The incident vectorial wavefield is assumed to be
transverse-electric (TE)-polarized which means that the incident electric field (in the bottom
medium) is of the form $\mathbf{E}^{i}=(0,E^{i}_{y}(x,z,t),0)$ with $t$ the time). Since neither
the scattering boundary nor the incident wavefield depend on $y$, it ensues that the scattered
and total wavefields in the bottom medium do not depend on $y$ either.  Thus, the problem is 2D
and all the fields (whose $\exp(-\imath\omega t)$ temporal dependence is henceforth implicit) are describable in the sole $xOz$ (sagittal) plane wherein I define $\Omega_{0}$ and $\Omega_{1}$ to
be the bottom and top half-planes respectively on the two sides of  the interface function
$z=f(x)$.
\subsection{Mathematical formulation of the boundary-value problem}
With the definitions: $\mathbf{x}=(x,z)$ and $u^{i}(\mathbf{x})=E^{i}_{y}(\mathbf{x})$, the
to-be-determined scattered and total wavefields take the forms
$u^{s}(\mathbf{x})=E^{s}_{y}(\mathbf{x })$ and $u(\mathbf{x})=E_{y}(\mathbf{x})$ respectively,
with
\begin{equation}\label{ray_30}
 u(\mathbf{x})=u^{i}(\mathbf{x})+u^{s}(\mathbf{x})~
\end{equation}
and
\begin{equation}\label{ray_40}
 u^{i}(\mathbf{x})=\exp(\imath \mathbf{k}^{i}\cdot\mathbf{x})=\exp[ik(s^{i}x-c^{i}z)]~.
\end{equation}
 On account of the independence of the wavefield on $y$, the TE polarization and the
impenetrable nature of the rough boundary, Maxwells' equations reduce to the single 2D partial
differential Helmholtz equation
\begin{equation}\label{ray_50}
 u_{,xx}(\mathbf{x})+u_{,zz}(\mathbf{x})+k^{2}u(\mathbf{x})=0~;\forall
 \mathbf{x}\in\Omega_{0}~,
\end{equation}
 (wherein $F_{,\eta}=\frac{\partial F}{\partial\eta}$ and
$F_{,\eta\eta}=\frac{\partial^{2}F}{\partial \eta^{2}}$) and to the Dirichlet boundary condition
\begin{equation}\label{ray_60}
 u(x,f(x))=0~;~\forall x\in \mathbb{R}~.
\end{equation}
Finally, the scattered wavefield satisfies the radiation condition
\begin{equation}\label{ray_70}
 u^{s}(\mathbf{x})\sim \text{outgoing waves}~;~\|\mathbf{x}\|\rightarrow\infty~,
\end{equation}
$u^{i}$ being incoming with respect to the scattering
boundary.
\subsection{Scattered wavefield representation}\label{urep}
Eq. (\ref{ray_40}) implies that
\begin{equation}\label{ray_80}
 u^{i}(x+d,z)=u^{i}(x,z)\exp(\imath ks^{i}d)~;~\forall \mathbf{x}\in \Omega_{0}~,
\end{equation}
whence, on account of (\ref{ray_50}), (\ref{ray_60}) and the $d$-periodicity of $f$,
\begin{equation}\label{ray_90}
 u(x+d,z)=u(x,z)\exp(\imath ks^{i}d)~;~\forall \mathbf{x}\in \Omega_{0}~,
\end{equation}
 so that separation of variables as well as the radiation condition translate to the following (Rayleigh) representation of $u^{s}$:
\begin{equation}\label{ray_120}
 u^{s}(x,z)=
 \sum_{n=-\infty}^{\infty}B_{n}\exp[\imath k(s_{n}x+c_{n}z)]~;~\forall \mathbf{x}\in
[0,d]~,
\end{equation}
in which
\begin{equation}\label{ray_130}
 s_{n}=s^{i}+\frac{2\pi n}{kd}~,~c_{n}=[1-(s_{n})^2]^{\frac{1}{2}}~,\Re(c_{n})\ge
 0~,~\Im(c_{n})\ge 0~.
\end{equation}
and real $c_{n}$ corresponds to a propagative plane wave, whereas imaginary $c_{n}$ corresponds to an evanescent plane wave.
\subsection{Application of the Rayleigh field representation in the Dirichlet boundary condition to obtain the $B_{n}$}
From (\ref{ray_60}) and (\ref{ray_120}) it follows that %
\begin{equation}\label{ray_160}
 u(x,f(x))=0=\exp[\imath k(s^{i}x-c^{i}f(x))]+
 \sum_{n=-\infty}^{\infty}B_{n}\exp[\imath k(s_{n}x+c_{n}f(x))]~;~\forall x\in [0,d]~,
\end{equation}
which, after  projection, and the change of variables $x=\zeta d$, $f(x)=f(\zeta d)=g(\zeta)$, becomes
\begin{equation}\label{ray_180}
 \sum_{n=-\infty}^{\infty}\gamma_{mn}B_{n}=\alpha_{m}~;~\forall m\in\mathbb{Z}~,
\end{equation}
 in which:
\begin{multline}\label{ray_190}
 \gamma_{mn}=\int_{0}^{1}\exp[\imath(2\pi(n-m)\zeta+(c_{n}-c_{0})kg(\zeta))]d\zeta~,~\\
 \alpha_{m}=-\int_{0}^{1}\exp[\imath(-2\pi m\zeta-2c_{0}kg(\zeta))]d\zeta
 ~.
\end{multline}
\subsection{The fully-numerical Rayleigh method}
The integrals in (\ref{ray_190}) can be evaluated either by numerical integration for general profile functions, or in terms of Bessel functions for a cosinusoidal profile ($g(\zeta)=h\cos(2\pi\zeta)$) in which case:
\begin{equation}\label{ray_192}
 \gamma_{mn}=\imath^{m-n}J_{m-n}(kh(c_{n}-c_{0})),~~\alpha_{m}=-(\imath^{-m})J_{m}(2khc_{0})~,
\end{equation}
wherein $J_{m}(~\xi)$ is the $m$-th order Bessel function of the first kind.

Eq. (\ref{ray_180}) is the infinite set of linear equations by which the infinite set of
unknown plane wave amplitudes ($B_{n}$) can, in principle, be numerically solved-for.

In reality, I solve for a finite subset of the $B_{n}^{[N]}$ via the finite set of equations
\begin{equation}\label{ray_195}
 \sum_{n=-N}^{N}\gamma_{mn}B_{n}^{[N]}=\alpha_{m}~;~\forall m\in {-N,...,-1,0,1,...N}~,
\end{equation}
by, for instance, gaussian elimination, increase $N$, and again resolve the linear system, etc.,  with the hope that the successive values of $B_{n}^{[N]}$ stabilize and attain the true $B_{n}$. As I shall show later on, this actually occurs for grating profiles that are smooth (i.e., without sharp corners), not too deep,  and for relatively low temporal frequencies.

Those who are further interested in the question of rigor and numerical possibilities of the Rayleigh method can refer to the literature \cite{vf79,wi80,wi82}. The main point is that this method, as exposed in these publications, yields solutions to the diffraction problem that are merely {\it numerical} in nature. Nevertheless, these solutions are useful for comparisons to other types of solutions.

Amongst the latter are the so-called high-frequency perturbation solutions initially derived by Rayleigh for sinusoidal gratings, and generalized  in the recent contribution \cite{wi26a} to grating profiles of arbitrary shape.

As shown in the latter study, the distinguishing feature of the high-frequency perturbation solutions are that they are {\it mathematically-explicit} rather than numerical, and easy to interpret  at low perturbation orders.
\subsection{Conservation of flux(energy)}
Rayleigh mentions in \cite{ra96} that his outgoing plane wave amplitudes $B_{n}$ must satisfy a relation accounting for the conservation of energy (I prefer to replace energy by flux). In \cite{wi26a} I gave this relation as:
\begin{equation}\label{ray_194}
\mathfrak{F}=\sum_{n=-\infty}^{\infty}\mathfrak{F}_{n}=
\sum_{n=-\infty}^{\infty}|B_{n}|^{2}\Re \frac{c_{n}}{c^{i}}~,
\end{equation}
wherein $\mathfrak{F}$ designates the total normalized flux and $\mathfrak{F}_{n}$ the $n$-th order partial normalized flux (oft-named '$n$-th order efficiency' in the optics community). Note that (\ref{ray_194}) also expresses the fact that the evanescent waves in the Rayleigh representation of the diffracted wavefield do not intervene in (\ref{ray_194}) since $\mathfrak{F}_{n}=0$ for imaginary $c_{n}$.
Eq. (\ref{ray_194}) is useful for determining whether a numerical or perturbational result concerning the $B_{n}$ is in error.
\subsection{High-frequency ($\epsilon$-)perturbation solutions for 'arbitrary' periodic boundary profiles}
The perturbation scheme is based on the assumption that the parameter
\begin{equation}\label{ray_200}
 \epsilon=\frac{2\pi}{kd}=\frac{2\pi c}{\omega d}~
\end{equation}
is small compared to unity. Then, the so-called $L$-th order ($L\ge 0$) perturbation approximation of $B_{n}$ is of the form
\begin{equation}\label{ray_205}
 B_{n}\sim_{L}B_{n}=\sum_{l=0}^{L}B_{n}^{(l)}\epsilon^{l}~,
\end{equation}
wherein ($g=g(\zeta)$):
\begin{equation}\label{ray_260}
    B_{m}^{(0)}=-\int_{0}^{1}\exp[i(-2\pi m\zeta-2c_{0}kg)]d\zeta~,
\end{equation}
\begin{equation}\label{ray_340}
     B_{m}^{(1)}=\frac{\imath k^{2}s_{0}}{\pi}\int_{0}^{1}gg_{,\zeta}\exp[-\imath(2\pi
     m\zeta+2c_{0}kg)]d\zeta~.
\end{equation}
\begin{multline}\label{ray_390}
     B_{m}^{(2)}=\Big(\frac{k^{2}}{4\pi^{2}}\Big)
     \int_{0}^{1}\Big[\frac{1}{c_{0}^{2}}g g_{,\zeta\zeta}-\imath
     2kc_{0}g(g_{,\zeta})^{2}+
     \Big(\frac{\imath ks_{0}^{2}}{c_{0}}\Big)g^{2}g_{,\zeta\zeta}+
     2k^{2}s_{0}^{2}g^{2}(g_{,\zeta})^{2}\Big]\times\\
     \exp[-\imath(2\pi m\zeta+2c_{0}kg)]d\zeta~,
\end{multline}
and so on for higher perturbation orders.
\subsection{$\epsilon$-perturbation solutions for a sinusoidal grating}
In the only case studied by Rayleigh \cite{ra96}, the grating profile is sinusoidal, i.e.,
\begin{equation}\label{ray_400}
    f(x)=h\cos \Big(\frac{2\pi}{d}x\Big)~~\Rightarrow~~g(\zeta)=h\cos(2\pi\zeta)
\end{equation}
whence I found in \cite{wi26a} (in which $J_{m}(~)$ is the $m$-th order Bessel of the first kind):
\begin{equation}\label{ray_420}
    B_{m}^{(0)}=-(-\imath)^{m}J_{m}(2khc_{0})~,
\end{equation}
\begin{equation}\label{ray_430}
    B_{m}^{(1)}=(kh)^{2}\frac{s_{0}}{2}(-\imath)^{m}
    [J_{m-2}(2khc_{0})-J_{m+2}(2khc_{0})],
\end{equation}
\begin{multline}\label{ray_460}
    B_{m}^{(2)}=-\frac{k
    h}{4c_{0}^{3}}(-\imath)^{m}\Big[[J_{m+1}(2khc_{0})-J_{m-1}(2khc_{0})]+\\
    m[J_{m-1}(2khc_{0})+J_{m+1}(2khc_{0})]-m kh c_{0}[J_{m-2}(2khc_{0})-J_{m+2}(2khc_{0})]-\\
m\frac{(k h)^{2}s_{0}^{2}c_{0}^{2}}{2}[J_{m-1}(2khc_{0})+J_{m+1}(2khc_{0})-
J_{m+3}(2khc_{0})-J_{m-3}(2khc_{0})]\Big]~.
\end{multline}
\newpage
\section{Numerical results for grooves of cosinuoidal shape}
\subsection{Comparison of the Rayleigh $\epsilon$- perturbation results with the experimental results of LaCasce and Tamarkin}
The experiments of LaCasce and Tamarkin \cite{lt56} (see also \cite{fo69}) are relative to an acoustic pressure plane wave incident in water on a pressure release cosinusoidal grating for which $f(x)=h\cos((2\pi/d)x)$. This configuration is equivalent to that of an electromagnetic TE  plane wave incident on a perfectly-conducting cosinusoidal grating.

In the following four figures, I employ the notations: $C=\epsilon=2\pi/(kd)$, $H=kh$, $A_{0}=B_{0}$, $_{0}A_{0}=_{0}B_{0}$, $_{2}A_{0}=_{2}B_{0}$ and 'exp' refers to an experimental curve.
\begin{figure}[ht]
\begin{center}
\includegraphics[width=0.75\textwidth]{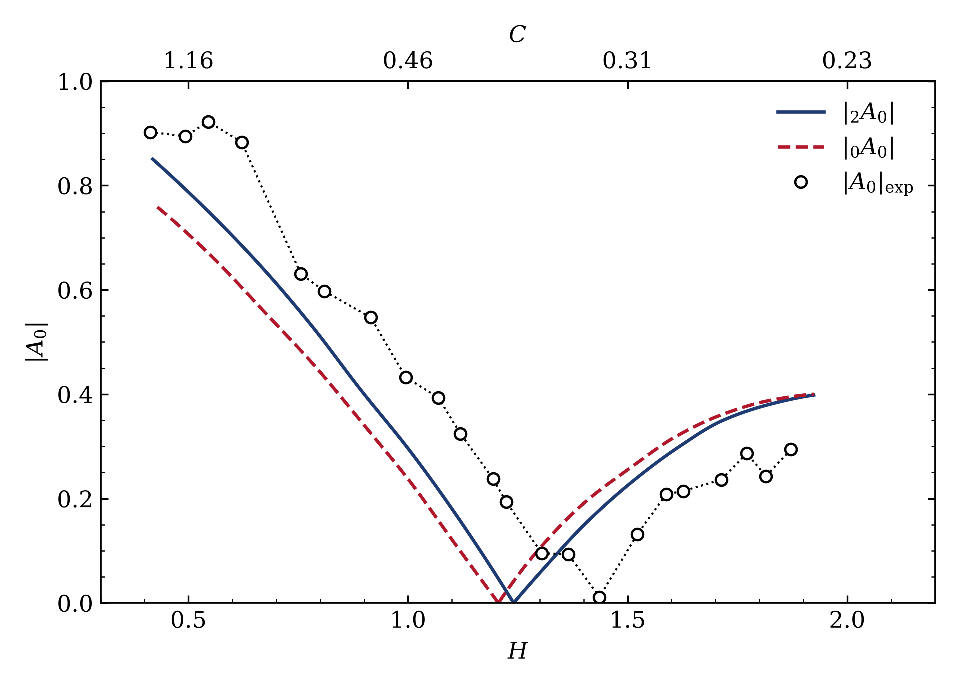}
\caption{$f(x)=h\cos(2\pi x/d),~~ d=2.04,~~ h=0.15,~~ \theta^{i}=0^{o}$.}
\label{exp1}
\end{center}
\end{figure}
\begin{figure}[ht]
\begin{center}
\includegraphics[width=0.75\textwidth]{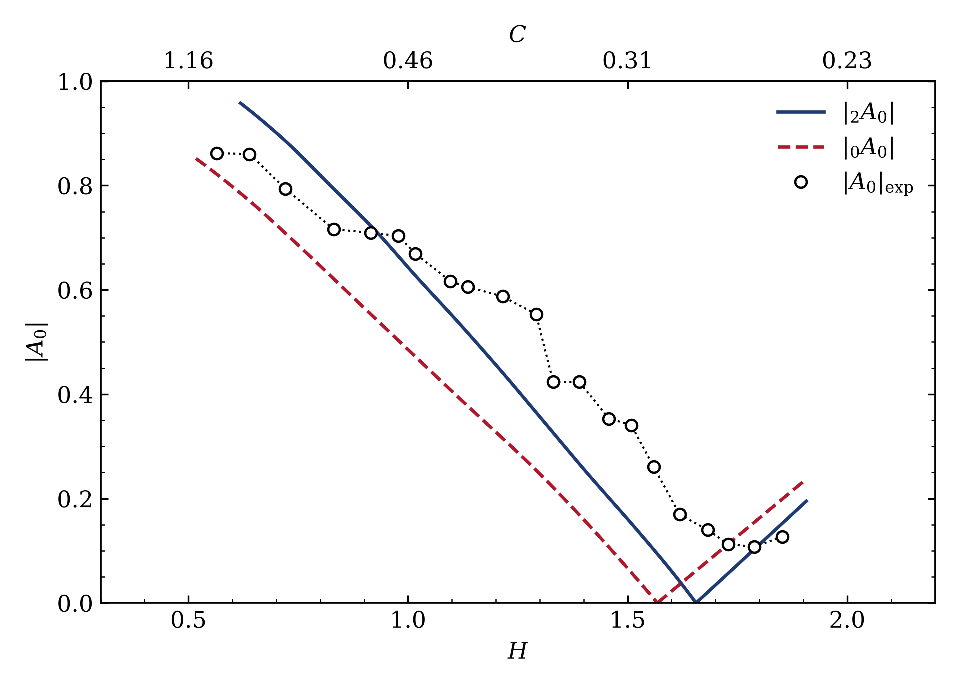}
\caption{$f(x)=h\cos(2\pi x/d),~~ d=2.04,~~ h=0.15,~~ \theta^{i}=40^{o}$.}
\label{exp2}
\end{center}
\end{figure}
\begin{figure}[ht]
\begin{center}
\includegraphics[width=0.75\textwidth]{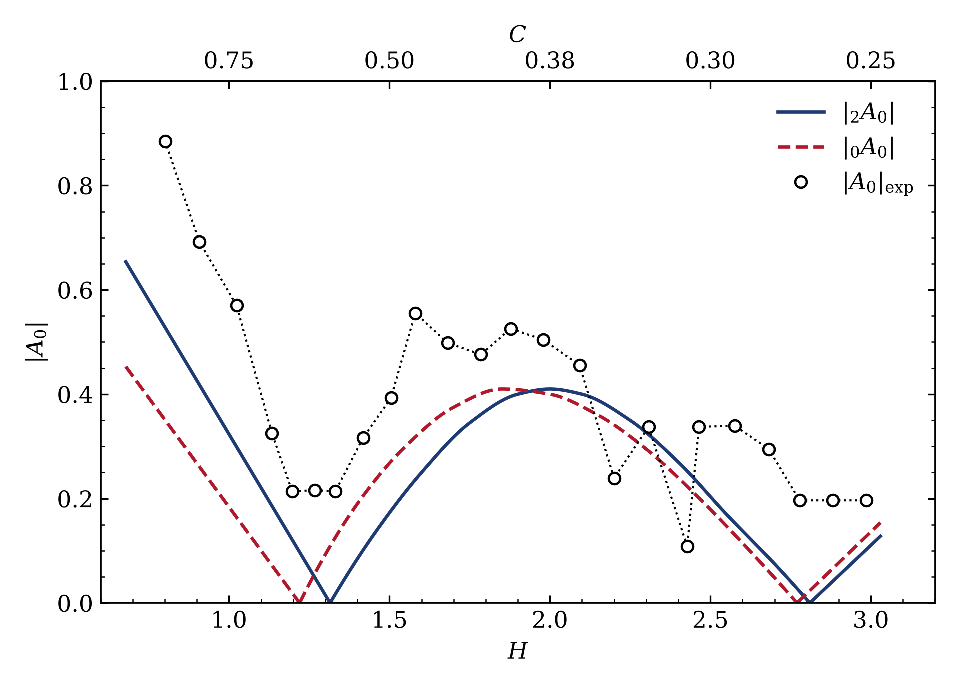}
\caption{$f(x)=h\cos(2\pi x/d),~~ d=2.01,~~ h=0.24,~~ \theta^{i}=0^{o}$.}
\label{exp3}
\end{center}
\end{figure}
\begin{figure}[ht]
\begin{center}
\includegraphics[width=0.75\textwidth]{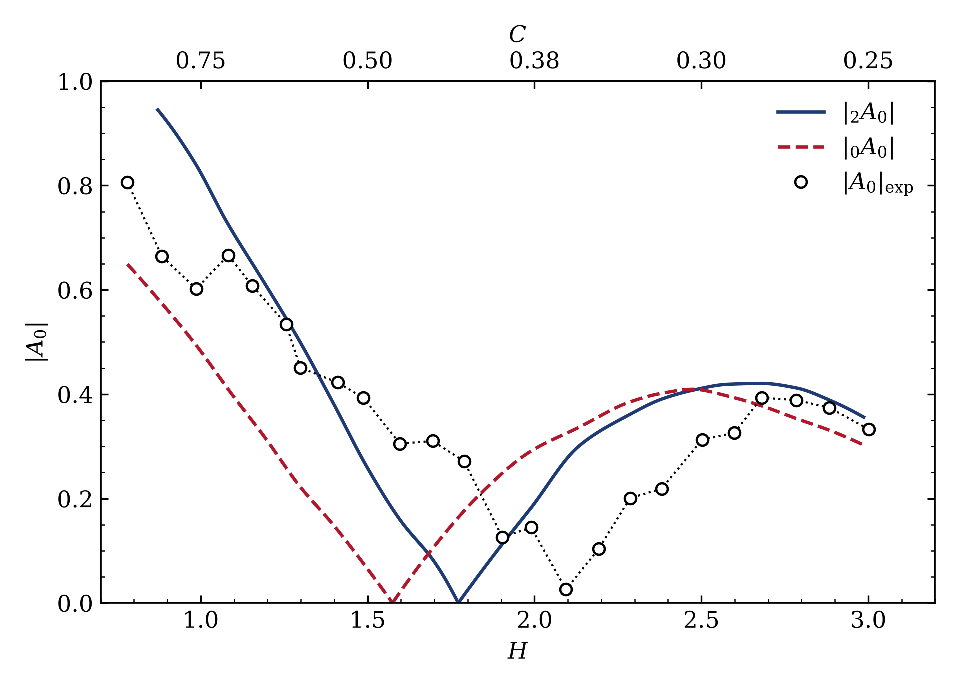}
\caption{$f(x)=h\cos(2\pi x/d),~~ d=2.01,~~ h=0.24,~~ \theta^{i}=40^{o}$.}
\label{exp4}
\end{center}
\end{figure}
\clearpage
These figures show that: 1) the Rayleigh zeroth- and second-order perturbation results are only in fair agreement with their experimental counterparts, 2) the discrepancy worsens for the deeper grating, and 3) the second-order perturbation results  constitute a better match than the zeroth-order perturbation results to their experimental counterparts. At this stage, it is impossible to ascertain whether these discrepancies are due to faulty predictions of the Rayleigh perturbation theory or to experimental inaccuracies. To clear up this issue, it is necessary to compare the Rayleigh perturbation predictions to those of a rigorous or quasi-rigorous theory. This will be done hereafter.
\subsection{Comparison of full Rayleigh-Bessel function method solutions to the corresponding perturbation solutions}
What I qualified as 'a quasi-rigorous' theory in the previous section is just a prediction stemming from the so-called 'full Rayleigh-Bessel method' represented by a calculation via (\ref{ray_195}), wherein the integrals are computed in terms of Bessel functions.

In the following four figures I compare the zeroth-, first- and second-order $\epsilon$-perturbation results to the their counterparts stemming from the full Rayleigh-Bessel method. This is done for the same two gratings and same two angles of incidence as those employed by  LaCasce and Tamarkin in their experiments.
\\\\
Each of the figures have six panels.
The upper left panel depicts one spatial period of the profile of the grating.\\
The upper right panel depicts:\\ ------- = $|B_{0}|$ from full Rayleigh method,
- - - - = $|_{0}B_{0}|$ from perturbation method, \\- . - . - . = $|_{1}B_{0}|$ from  perturbation method, . . . . = $|_{2}B_{0}|$ from perturbation method.\\
The middle left panel depicts:\\ ------- = $|B_{-1}|$ from full Rayleigh method,
- - - - = $|_{0}B_{-1}|$ from perturbation method, \\- . - . - . = $|_{1}B_{-1}|$ from  perturbation method, . . . . = $|_{2}B_{-1}|$ from  perturbation method.\\
The middle right panel depicts:\\ ------- = $|B_{+1}|$ from full Rayleigh method,
- - - - = $|_{0}B_{+1}|$ from perturbation method, \\- . - . - . = $|_{1}B_{+1}|$ from perturbation method, . . . . = $|_{2}B_{+1}|$ from perturbation method.\\
The lower left panel depicts:\\ ------- = $|B_{-2}|$ from full Rayleigh method,
- - - - = $|_{0}B_{-2}|$ from perturbation method, \\- . - . - . = $|_{1}B_{-1}|$ from  perturbation method, . . . . = $|_{2}B_{-2}|$ from perturbation method.\\
The lower right panel depicts:\\ ------- = $|B_{+2}|$ from full Rayleigh method,
- - - - = $|_{0}B_{+2}|$ from perturbation method, \\- . - . - . = $|_{1}B_{+2}|$ from  perturbation method, . . . . = $|_{2}B_{+2}|$ from perturbation method.
\begin{figure}[ht]
\begin{center}
\includegraphics[width=0.95\textwidth]{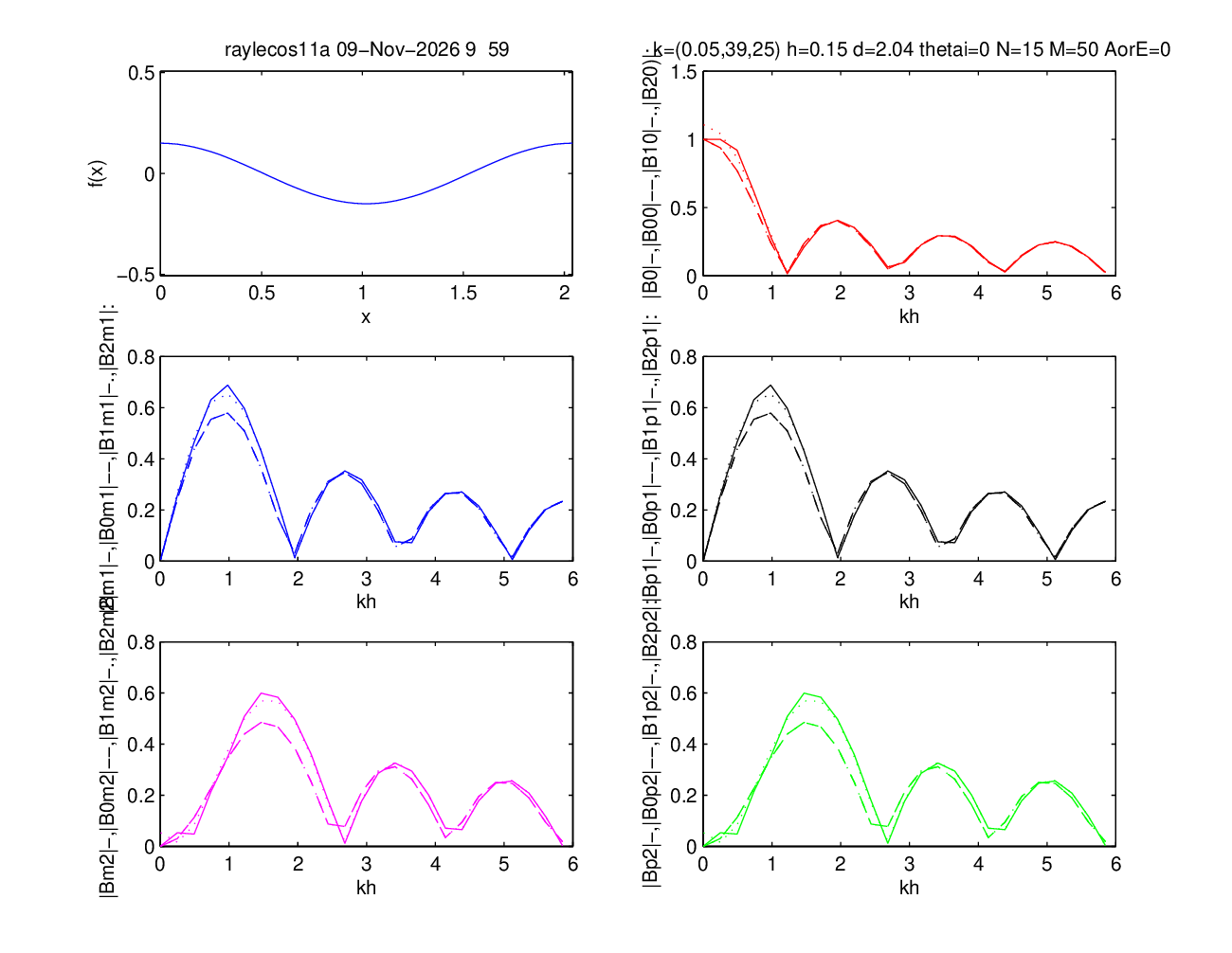}
\caption{$f(x)=h\cos(2\pi x/d),~~ d=2.04,~~ h=0.15,~~ \theta^{i}=0^{o},~~N=20$.}
\end{center}
\end{figure}
\begin{figure}[ht]
\begin{center}
\includegraphics[width=0.95\textwidth]{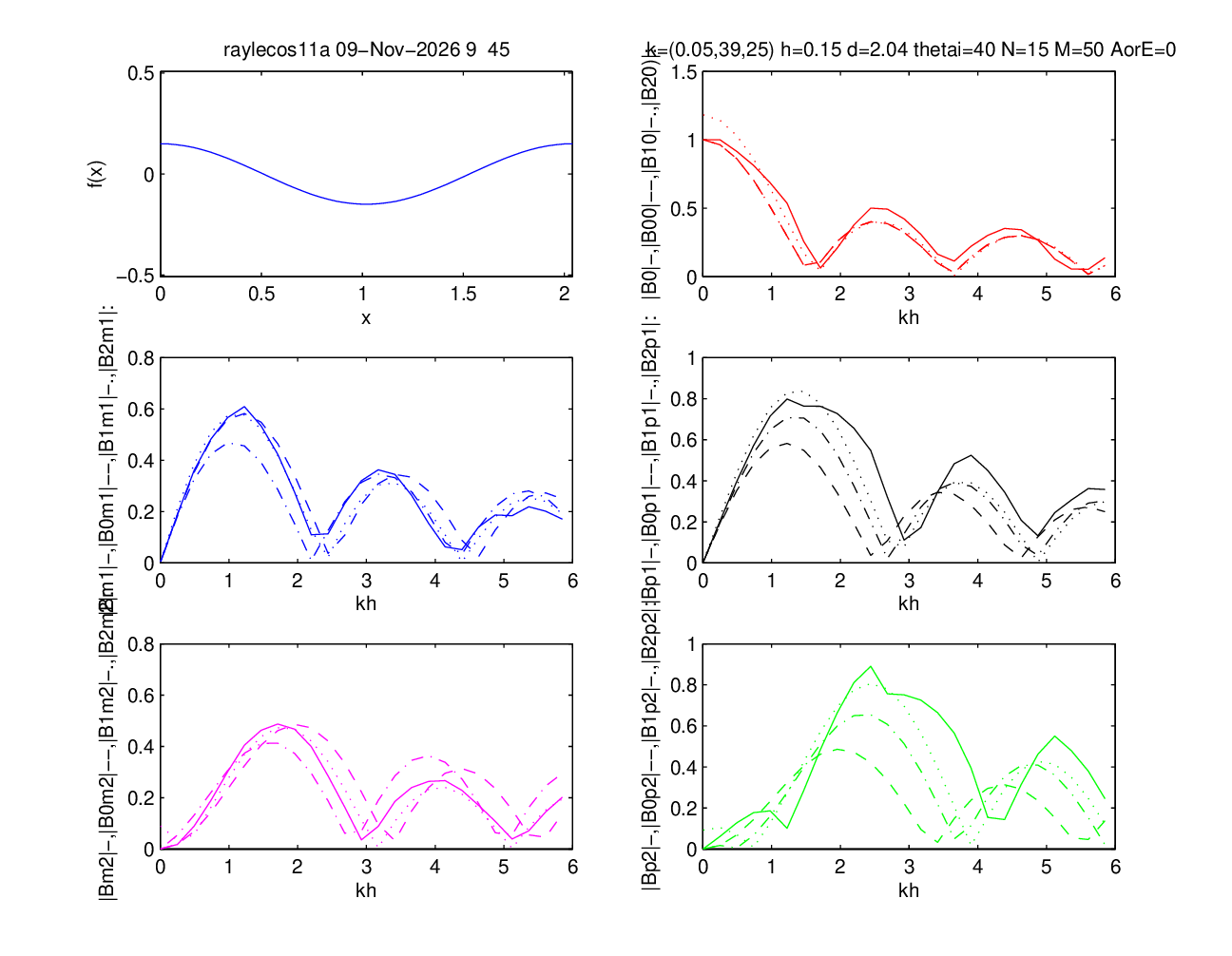}
\caption{$f(x)=h\cos(2\pi x/d),~~ d=2.04,~~ h=0.15,~~ \theta^{i}=40^{o},~~N=20$.}
\end{center}
\end{figure}
\begin{figure}[ht]
\begin{center}
\includegraphics[width=0.95\textwidth]{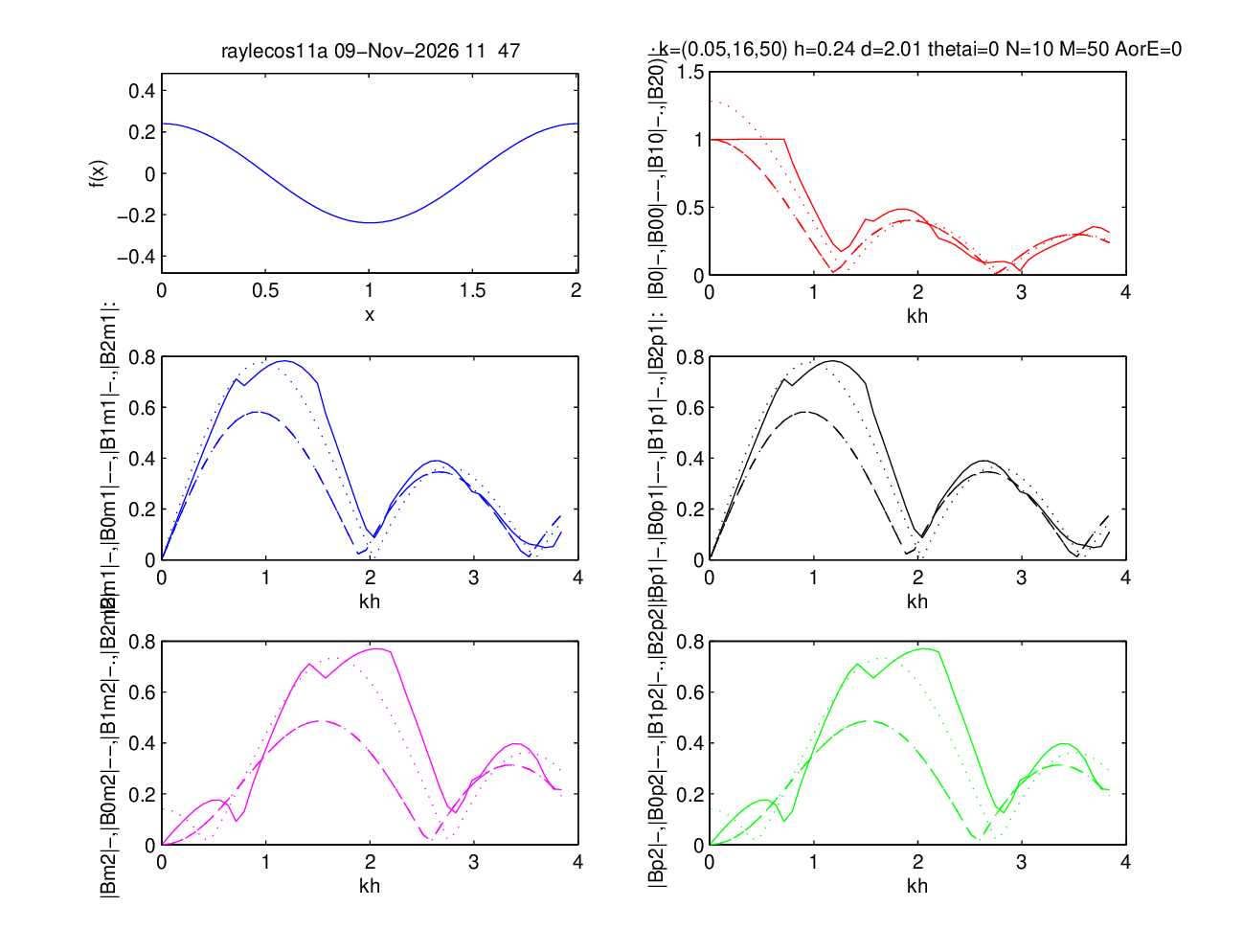}
\caption{$f(x)=h\cos(2\pi x/d),~~ d=2.01,~~ h=0.24,~~ \theta^{i}=0^{o},~~N=20.$}
\end{center}
\end{figure}
\begin{figure}[ht]
\begin{center}
\includegraphics[width=0.95\textwidth]{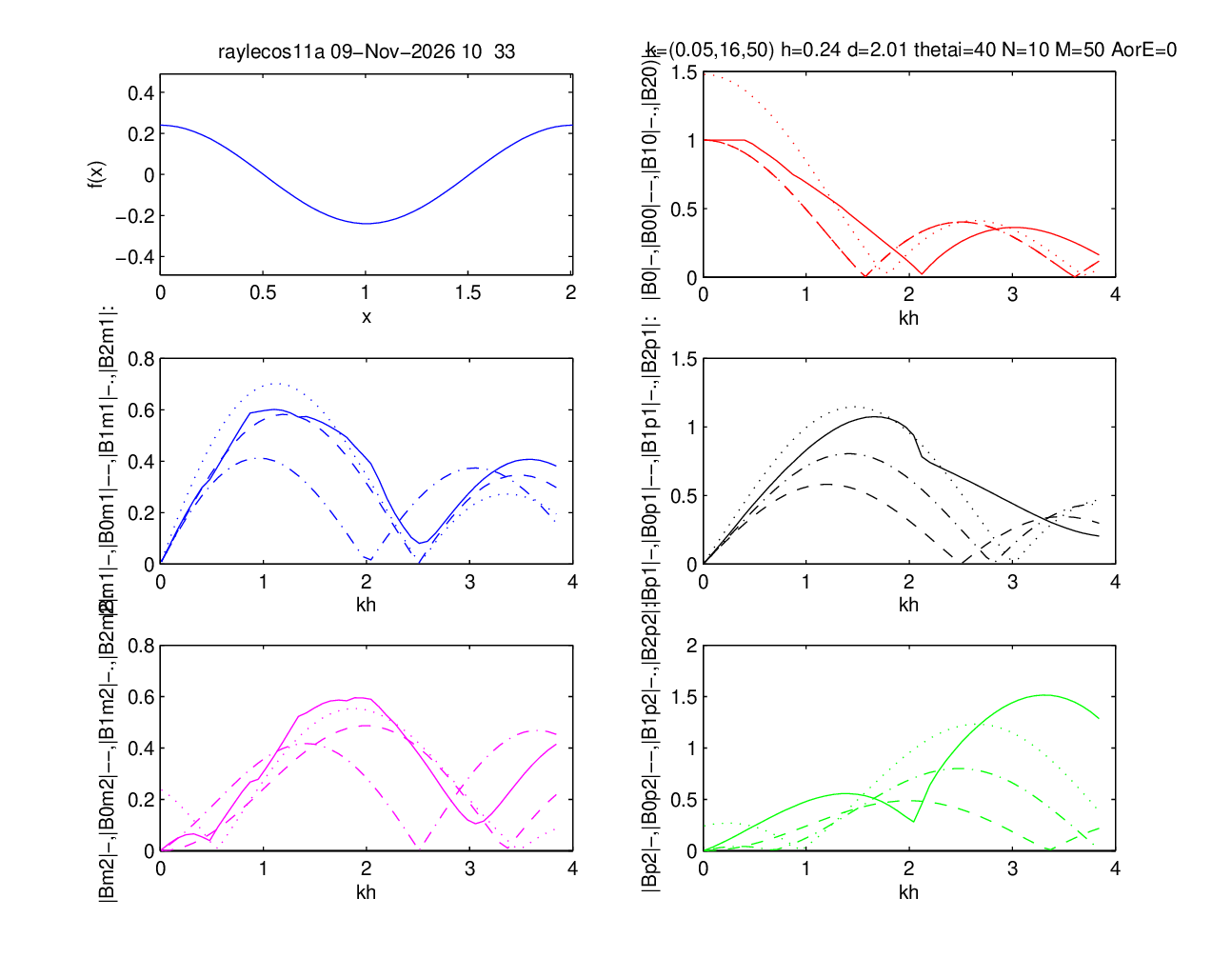}
\caption{$f(x)=h\cos(2\pi x/d),~~ d=2.01,~~ h=0.24,~~ \theta^{i}=40^{o},~~N=20$.}
\end{center}
\end{figure}
\clearpage
These figures show that: 1) the Rayleigh zeroth-, first- and second-order perturbation results are only in fair agreement with their full Rayleigh-Bessel counterparts, 2) the discrepancy worsens for the deeper grating and non-normal incidence, 3) the second-order perturbation results constitute a better match to the full Rayleigh-Bessel curves than the first- and zeroth-order perturbation counterparts, and 4) all the perturbation curves compare more favorably to their full Rayleigh-Bessel counterparts as $kh$ (and therefore $kd$) increases, which is what one would expect since the perturbation method relies on the assumption that $kd>>2\pi$.

At this stage, it is impossible to ascertain whether these discrepancies are due to faulty predictions of the Rayleigh perturbation theory or to inaccuracies of the full Rayleigh-Bessel method. To help clear up this issue, I chose: 1) in the next subsection, to determine whether the full Rayleigh-Bessel method predictions are such as to verify the conservation of flux relation (\ref{ray_194}) (which is one of the reasons why I computed the amplitudes of all the propagative amplitudes instead of just $B_{0)})$, and 2) in the succeeding subsection, to compare the Rayleigh perturbation predictions to those of the full Rayleigh method with computation of the integrals therein by numerical quadrature.
\newpage
\subsection{Conservation of flux indication of the quality of the full Rayleigh-Bessel  solutions}
The following four figures, devoted uniquely to full Rayleigh-Bessel computations of the partial and total fluxes versus $kh$,  are each composed of three panels. The left-hand panel depicts in red $\mathfrak{F}_{0}$ and in yellow $\mathfrak{F}$ (which should equal 1 if flux is conserved), the middle panel depicts in blue $\mathfrak{F}_{-1}$ and in black $\mathfrak{F}_{1}$, and the right-hand panel depicts in magenta $\mathfrak{F}_{-2}$ and in green $\mathfrak{F}_{2}$.
\begin{figure}[ht]
\begin{center}
\includegraphics[width=0.75\textwidth]{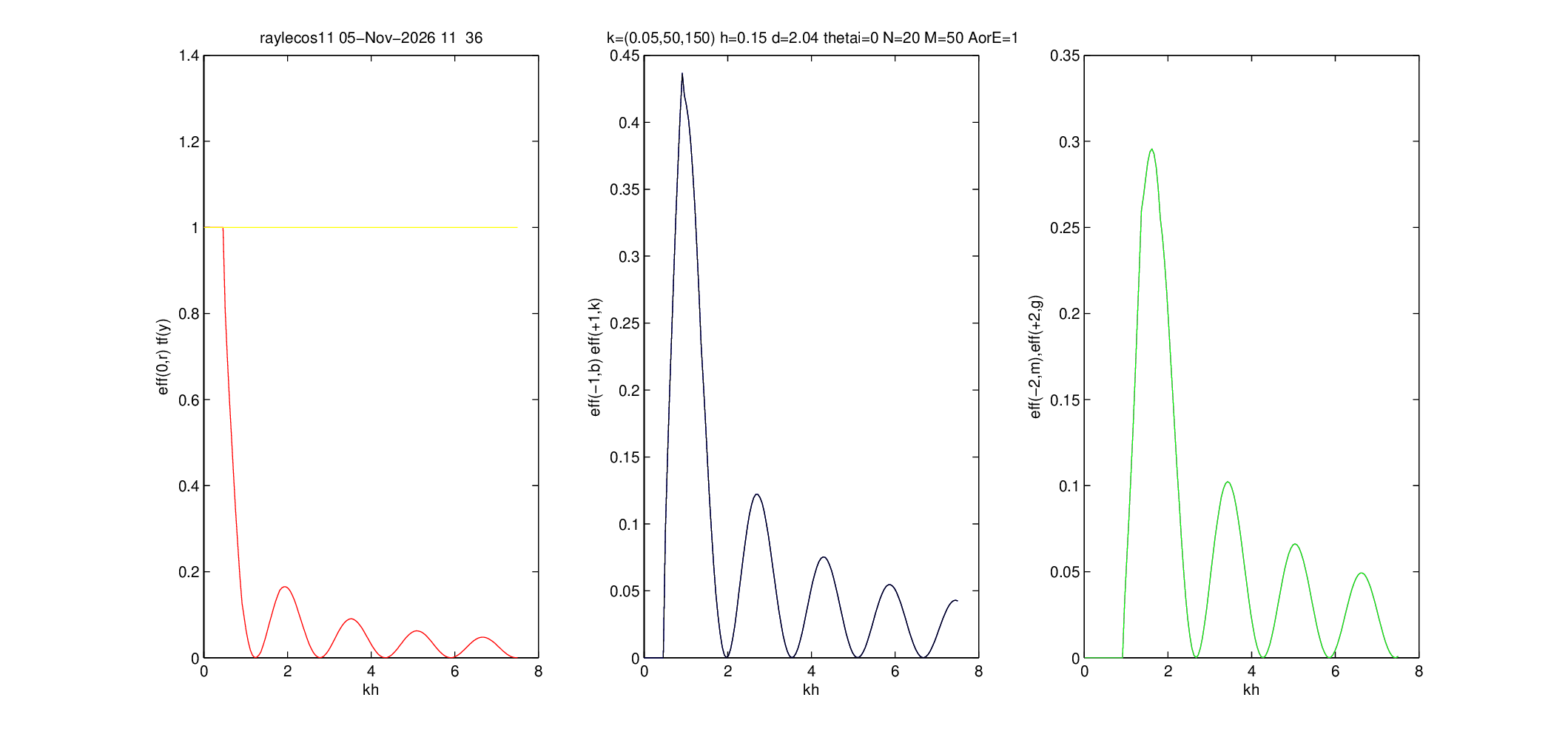}
\caption{Fluxes for $f(x)=h\cos(2\pi x/d),~~ d=2.04,~~ h=0.15,~~ \theta^{i}=0^{o},~~N=20.$}
\label{flx2}
\end{center}
\end{figure}
\begin{figure}[ht]
\begin{center}
\includegraphics[width=0.75\textwidth]{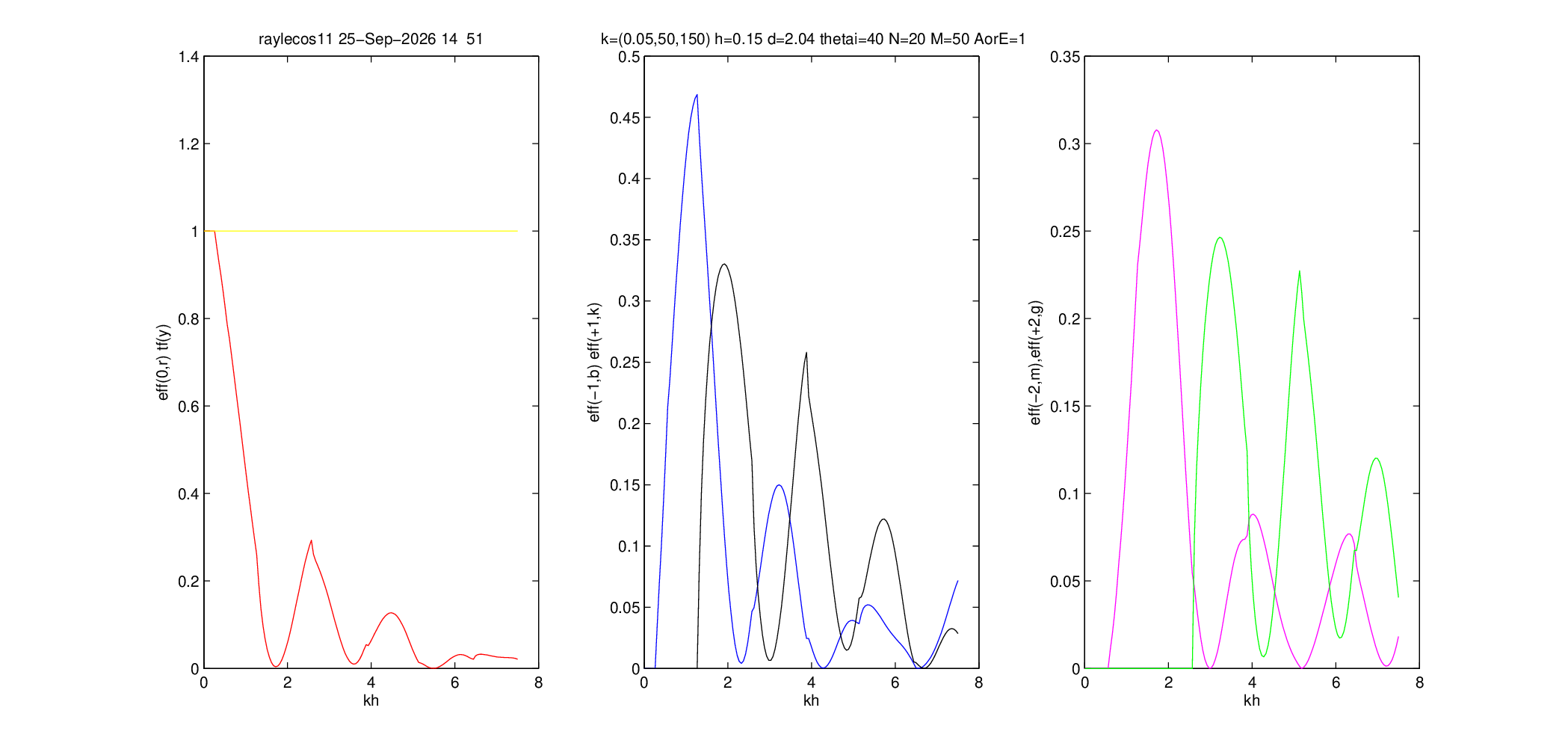}
\caption{Fluxes for $f(x)=h\cos(2\pi x/d),~~ d=2.04,~~ h=0.15,~~ \theta^{i}=40^{o},~~N=20$.}
\label{flx3}
\end{center}
\end{figure}
\begin{figure}[ht]
\begin{center}
\includegraphics[width=0.75\textwidth]{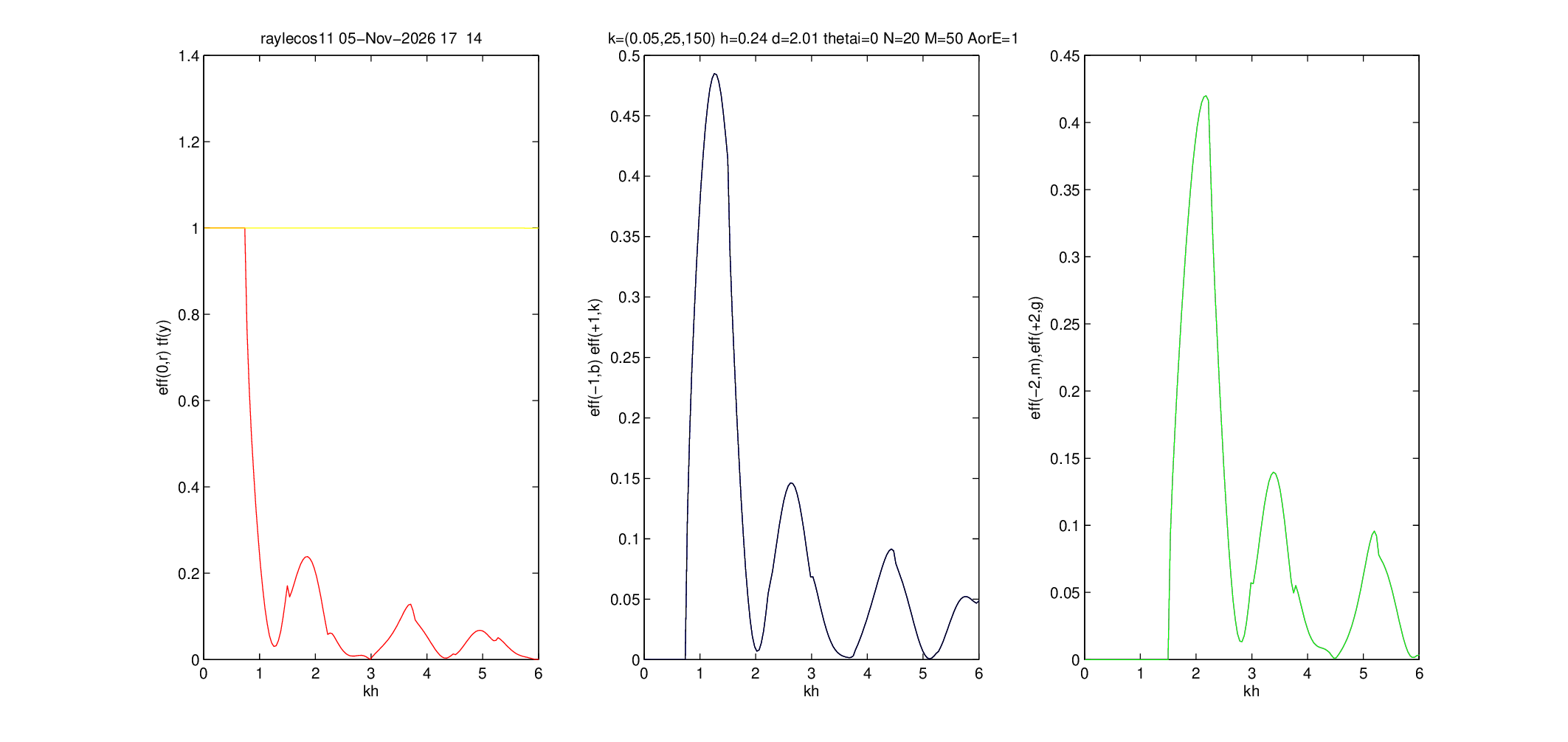}
\caption{Fluxes for $f(x)=h\cos(2\pi x/d),~~ d=2.01,~~ h=0.24,~~ \theta^{i}=0^{o},~~N=20.$}
\label{flx6}
\end{center}
\end{figure}
\begin{figure}[ht]
\begin{center}
\includegraphics[width=0.75\textwidth]{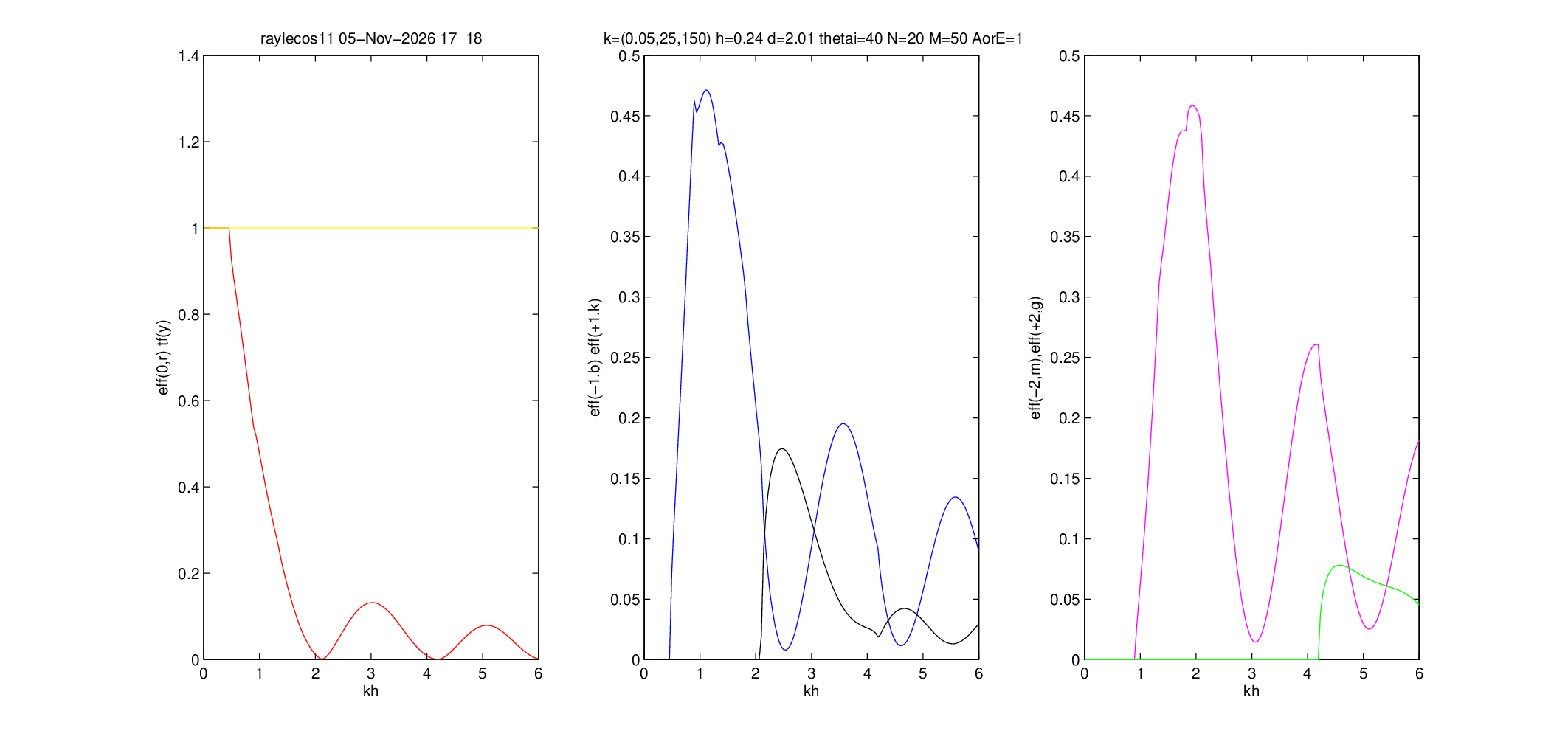}
\caption{Fluxes for $f(x)=h\cos(2\pi x/d),~~ d=2.01,~~ h=0.24,~~ \theta^{i}=40^{o},~~N=20.$}
\label{flx7}
\end{center}
\end{figure}
\clearpage
The upshot of these results is that flux is always conserved in the presented full Rayleigh-Bessel results, which fact tends to show that the aforementioned discrepancies are rather due to inadequacies of the perturbation results, but as written earlier, this does not mean that the Rayleigh-Bessel results are good (i.e., the flux test shows only that they are not too bad).
%
\subsection{Comparison of Rayleigh-Bessel numerical results to those obtained when the integrals are computed  by numerical quadrature}
      The  full and perturbation Rayleigh method integrals resulted in sums of Bessel functions  for cosinusoidal grating profiles. Another way is simply to numerically evaluate these integrals by adaptive Gauss-Kronrod quadrature. The comparisons between the two approaches for cosinusoidal profiles is made in the following four figures.
\begin{figure}[ht]
  \begin{center}
    \subfloat[]{
      \includegraphics[width=0.42\textwidth]{raylecos11a-091126-0959.eps}
                         }
    \subfloat[]{
      \includegraphics[width=0.42\textwidth]{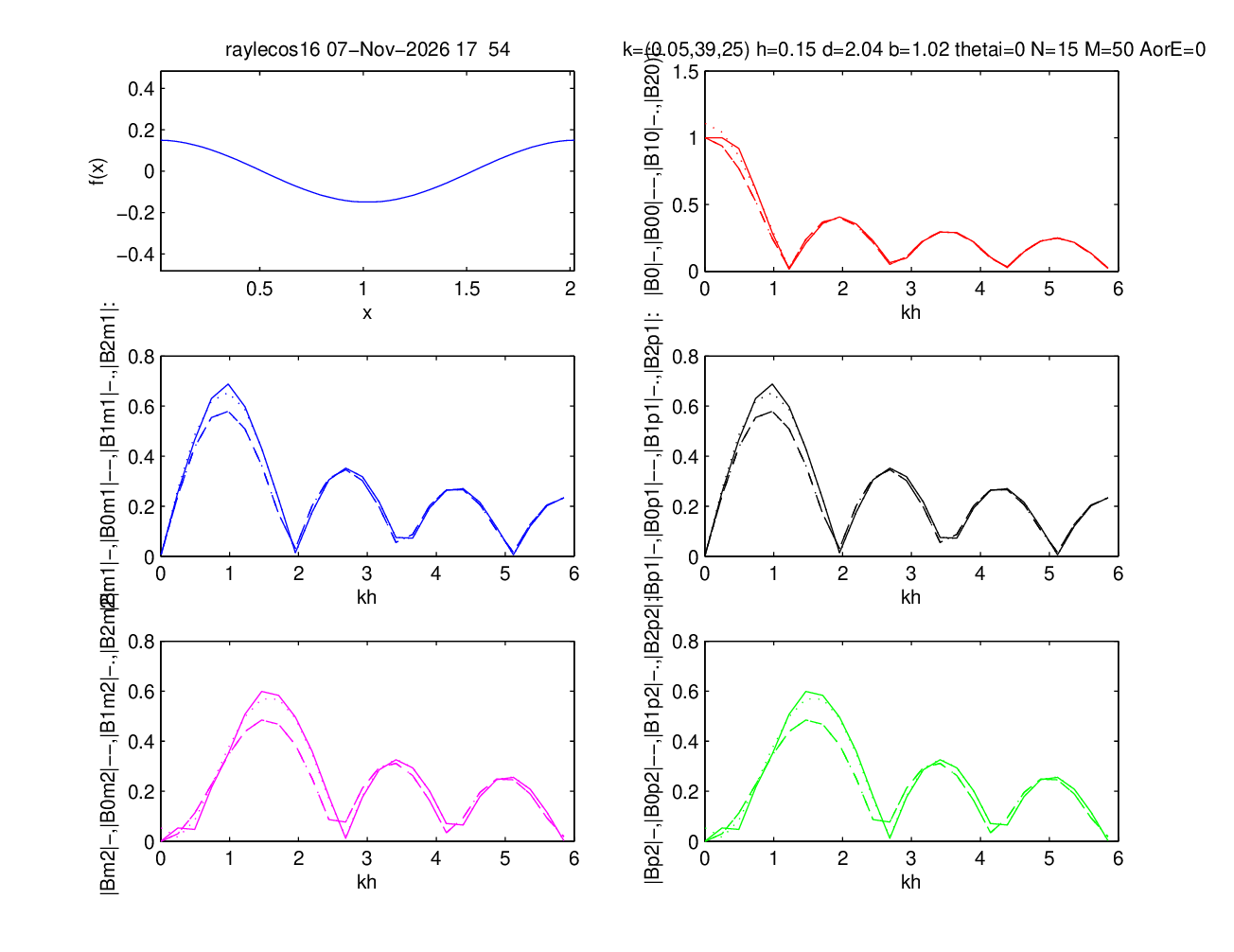}
                         }
    \caption{$f(x)=h\cos(2\pi x/d),~~ d=2.04,~~ h=0.15,~~ \theta^{i}=0^{o},~~N=15$:\\
(a) Integration via Bessel functions,  (b) Integration via numerical quadrature.
}
    \label{comp1}
  \end{center}
\end{figure}
%
%
\begin{figure}[ht]
  \begin{center}
    \subfloat[]{
      \includegraphics[width=0.42\textwidth]{raylecos11a-091126-0945.eps}
                         }
    \subfloat[]{
      \includegraphics[width=0.42\textwidth]{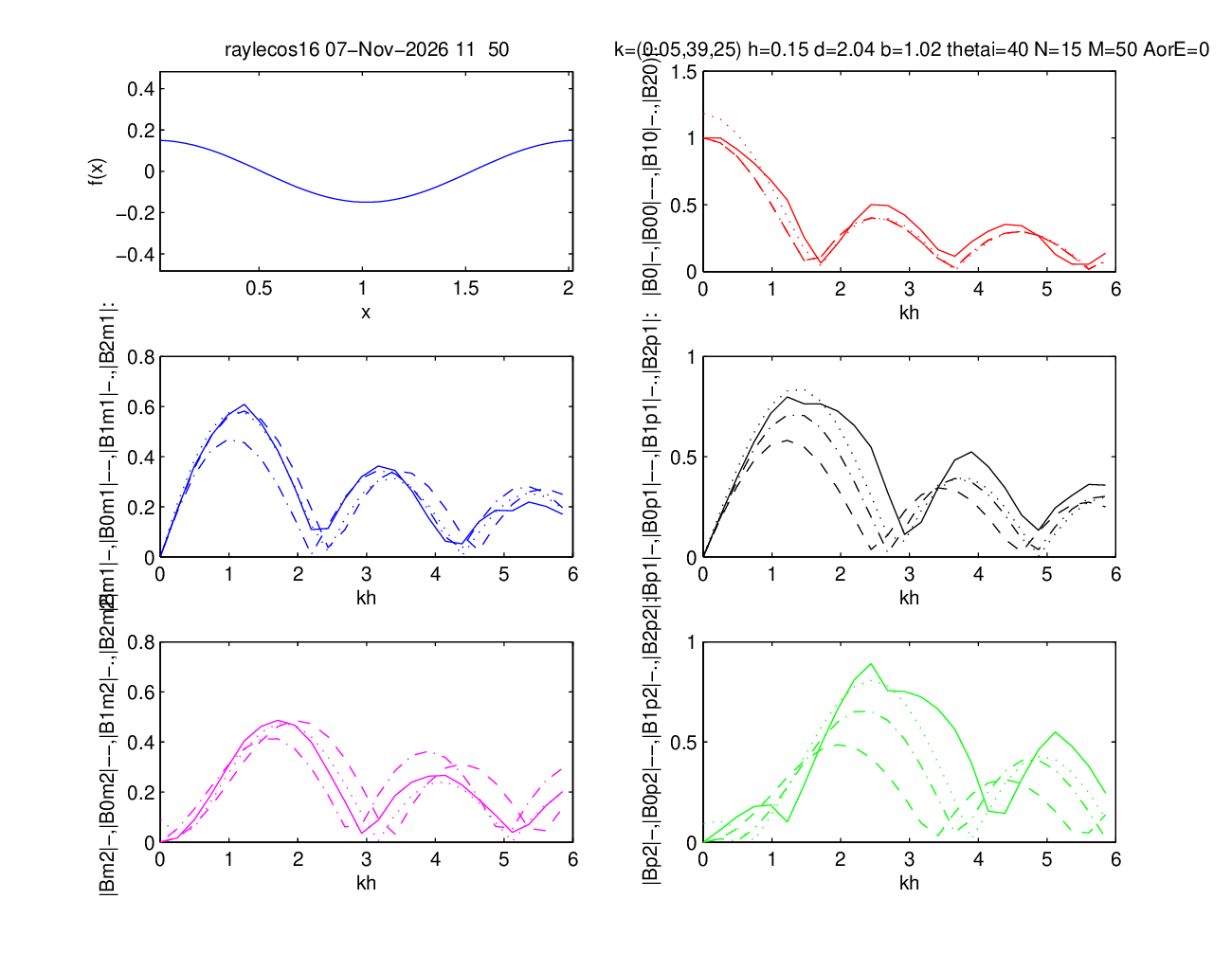}
                         }
    \caption{$f(x)=h\cos(2\pi x/d),~~ d=2.04,~~ h=0.15,~~ \theta^{i}=40^{o},~~N=15:$\\
(a) Integration via Bessel functions,  (b) Integration via numerical quadrature.
}
    \label{comp2}
  \end{center}
\end{figure}
%
%
\begin{figure}[ht]
  \begin{center}
    \subfloat[]{
      \includegraphics[width=0.42\textwidth]{raylecos11a-091126-1147.eps}
                         }
    \subfloat[]{
      \includegraphics[width=0.42\textwidth]{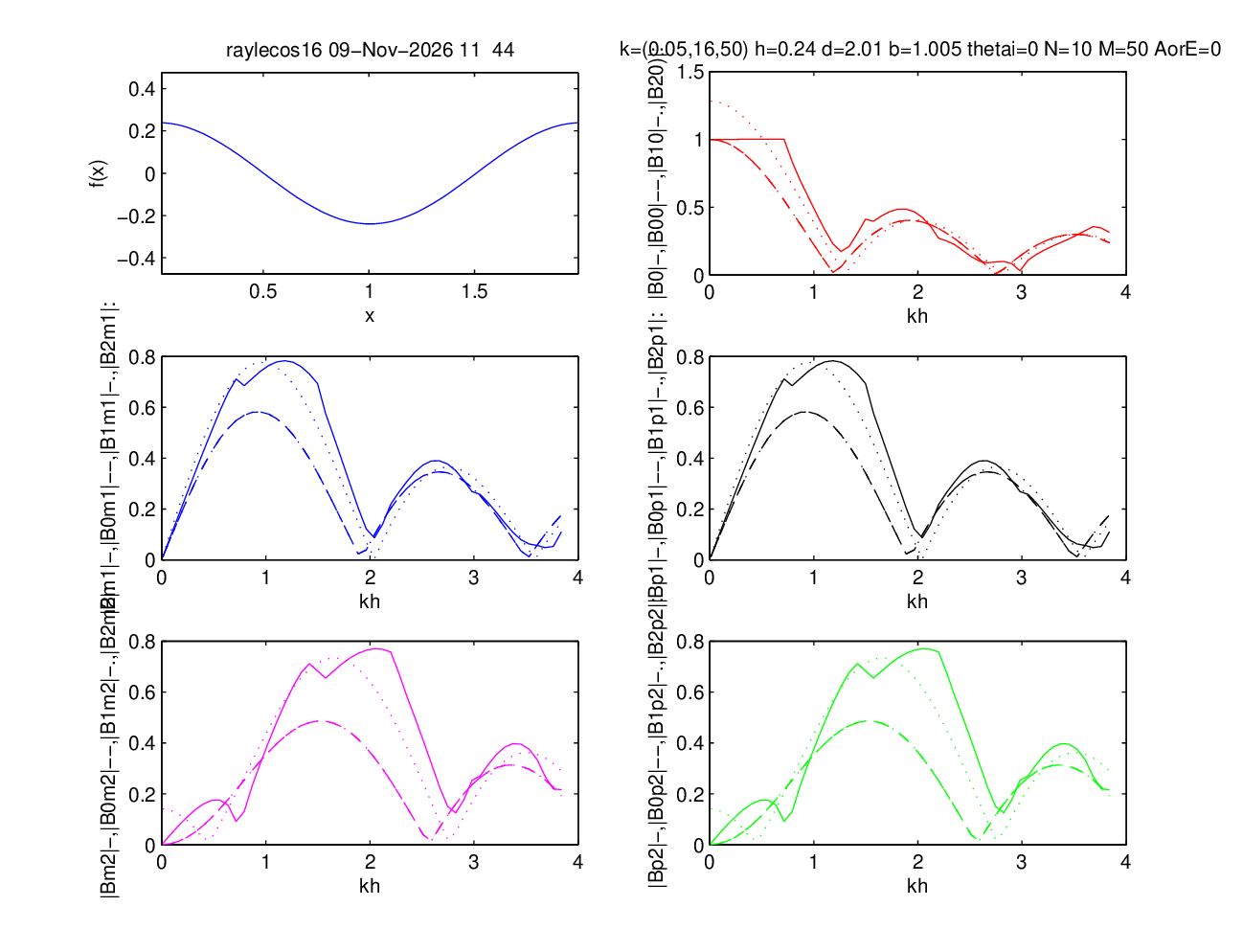}
                         }
    \caption{$f(x)=h\cos(2\pi x/d),~~ d=2.01,~~ h=0.24,~~ \theta^{i}=0^{o},~~N=10:$\\
(a) Integration via Bessel functions,  (b) Integration via numerical quadrature
}
    \label{comp3}
  \end{center}
\end{figure}
%
%
\begin{figure}[ht]
  \begin{center}
    \subfloat[]{
      \includegraphics[width=0.42\textwidth]{raylecos11a-091126-1033.eps}
                         }
    \subfloat[]{
      \includegraphics[width=0.42\textwidth]{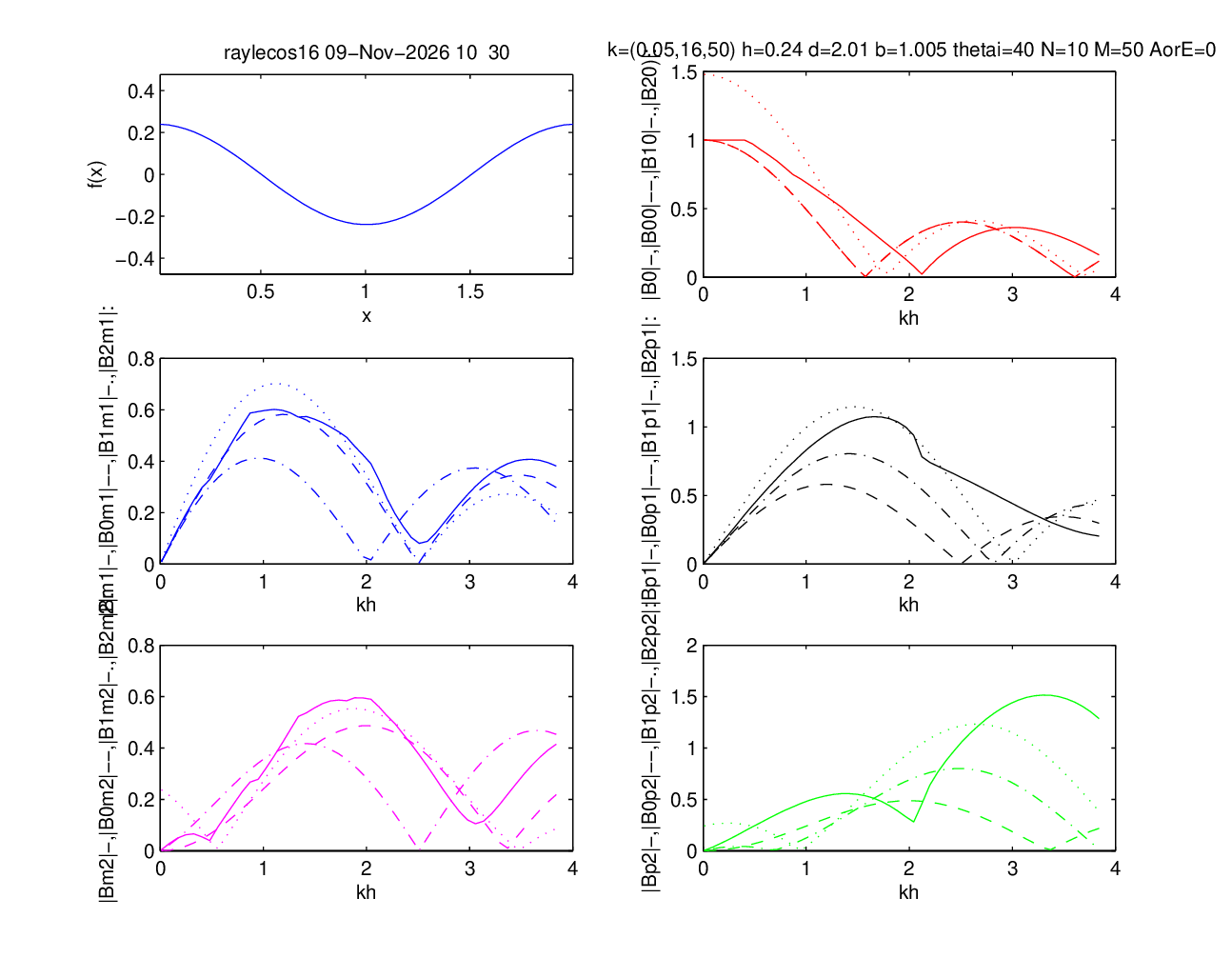}
                         }
    \caption{$f(x)=h\cos(2\pi x/d),~~ d=2.01,~~ h=0.24,~~ \theta^{i}=40^{o},~~N=10$:\\
(a) Integration via Bessel functions,  (b) Integration via numerical quadrature.
}
    \label{comp4}
  \end{center}
\end{figure}
\clearpage
These results demonstrate that the numerical quadrature of the integrals involved in both the full-Rayleigh and perturbative-Rayleigh methods leads to results that are identical to those of the (full and perturbative) Rayleigh-Bessel method. This is a very useful finding in that there is no other way of evaluating the said integrals for gratings with profiles other than cosinusoidal.
\section{Numerical results for gratings whose grooves have triangular and pseudo-triangular shapes}
\begin{figure}[ht]
\begin{center}
\includegraphics[width=0.65\textwidth]{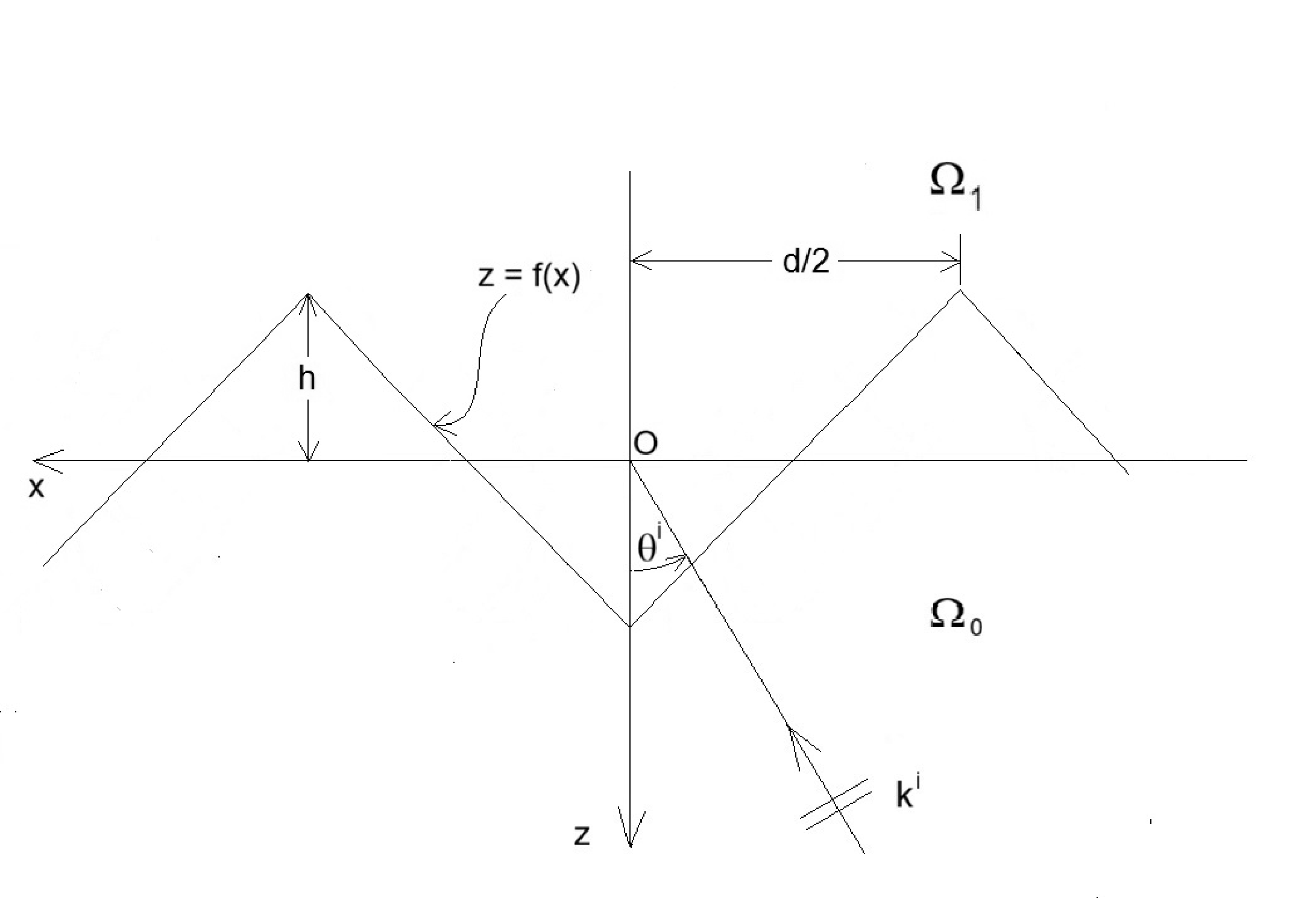}
\caption{Profile of the symmetrical triangular grating}
\label{triang}
\end{center}
\end{figure}

At the outset, my intention was to present numerical results relative to gratings having the symmetrical triangular profile depicted in fig.\ref{triang} whose mathematical expression is:
\begin{equation}\label{ray_500}
f(x)=\left\{
\begin{array}{cc}
  -4\frac{h}{d}x+h & ; 0\le x\le \frac{d}{2} \\
  4\frac{h}{d}x-3h & ;\frac{d}{2}\le x\le d
\end{array}
~,
 \right.
\end{equation}
\clearpage
\noindent but I found it more meaningful to replace this profile by the one obtained by the Fourier series representation of  (\ref{ray_500})
\begin{equation}\label{ray_510}
f(x)=\sum_{p=0}^{\infty}a_{p}\cos\left(\frac{2\pi}{d}x\right)
~,
\end{equation}
wherein
\begin{equation}\label{ray_520}
a_{p}=\varepsilon_{p}\int_{0}^{d}f(x)\cos\left(\frac{2\pi}{d}x\right)\frac{dx}{d}
~,
\end{equation}
and $\varepsilon_{0}=1$, $\varepsilon_{p>0}=2$.

Inserting (\ref{ray_500}) into (\ref{ray_520}) yields
\begin{equation}\label{ray_530}
a_{p}=\varepsilon_{p}h(-1)^{p}\left[-\left( \text {sinc}(\pi p/2)\right)^{2}+\delta_{p,0}\right]~,
\end{equation}
wherein $\delta_{p,q\ne p}=0$, $\delta_{p,p}=1$ and $\text{sinc}\xi=\sin(\xi)^{}/\xi$. It ensues that:
\begin{equation}\label{ray_540}
f(x)=2h\left(\frac{2}{\pi}\right)^{2}\sum_{p=1}^{\infty}
\frac{
\cos\left(\frac{2\pi}{d}(2p-1)x\right)
}
{(2p-1)^{2}}~.
\end{equation}
In reality, I take only a finite number of terms in the Fourier series, i.e.,
\begin{equation}\label{ray_550}
f(x)=2h\left(\frac{2}{\pi}\right)^{2}\sum_{p=1}^{P}
\frac{
\cos\left(\frac{2\pi}{d}(2p-1)x\right)
}
{(2p-1)^{2}}~.
\end{equation}
 and call the corresponding profile {\it pseudo triangular grating of order P}.

 The numerical results which follow will apply only to $P=1,2,3$. The choice $P=1$ corresponds to the very crude approximation of the triangular profile which is none other than the cosinusoid $f(x)=2h\left(\frac{2}{\pi}\right)^{2}\cos\left(\frac{2\pi}{d}x\right)$ whose amplitude is slightly different from the one ($h$) under consideration until now.
\newpage
\subsection{Numerical results for cases $P=1,2,3$}
The following four figures are for the deepest grooves, and therefore represent worst cases for the full Rayleigh theory (in which all the integrals are evaluated by numerical integration).
\begin{figure}[ht]
  \begin{center}
    \subfloat[]{
      \includegraphics[width=0.3\textwidth]{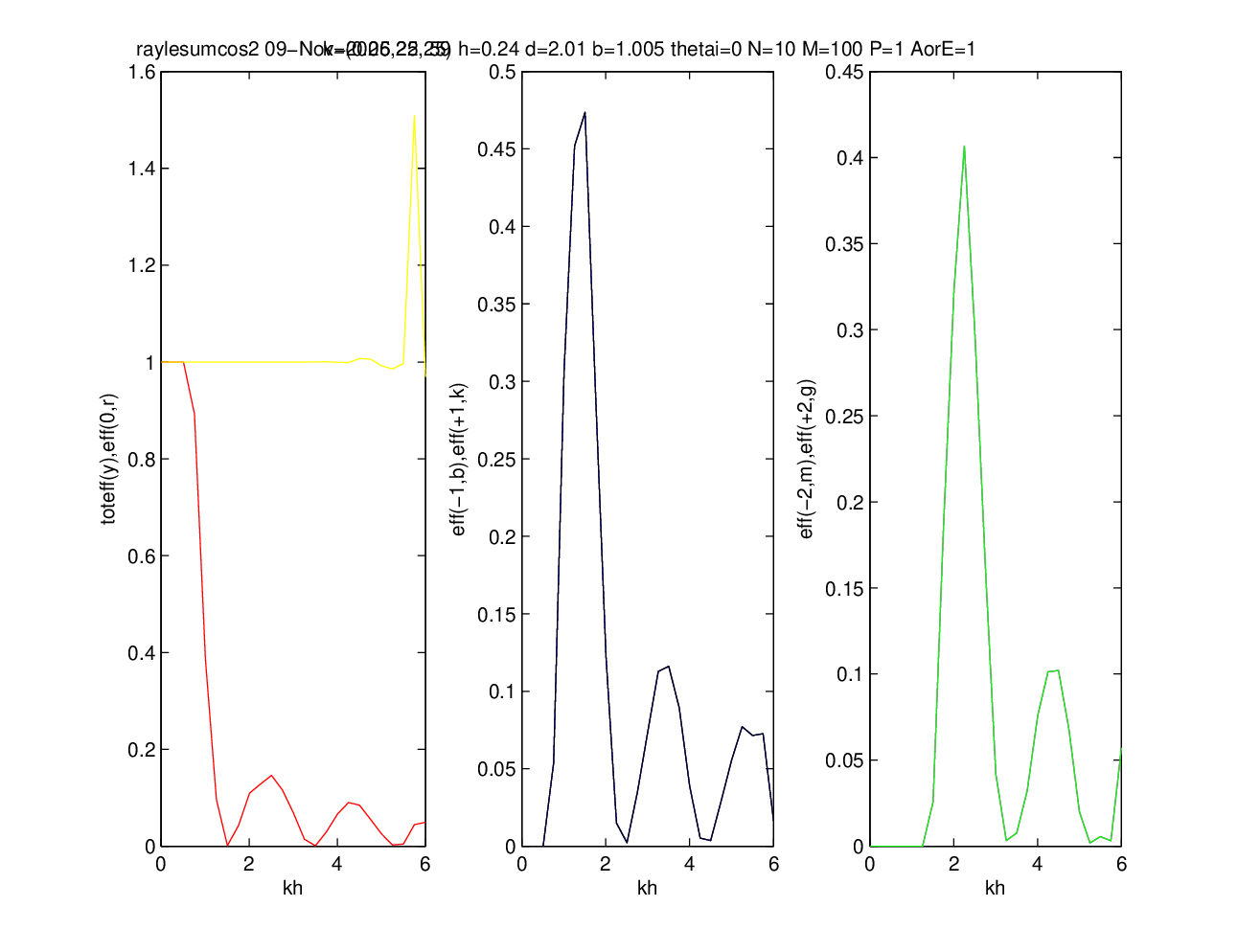}
                         }
    \subfloat[]{
      \includegraphics[width=0.3\textwidth]{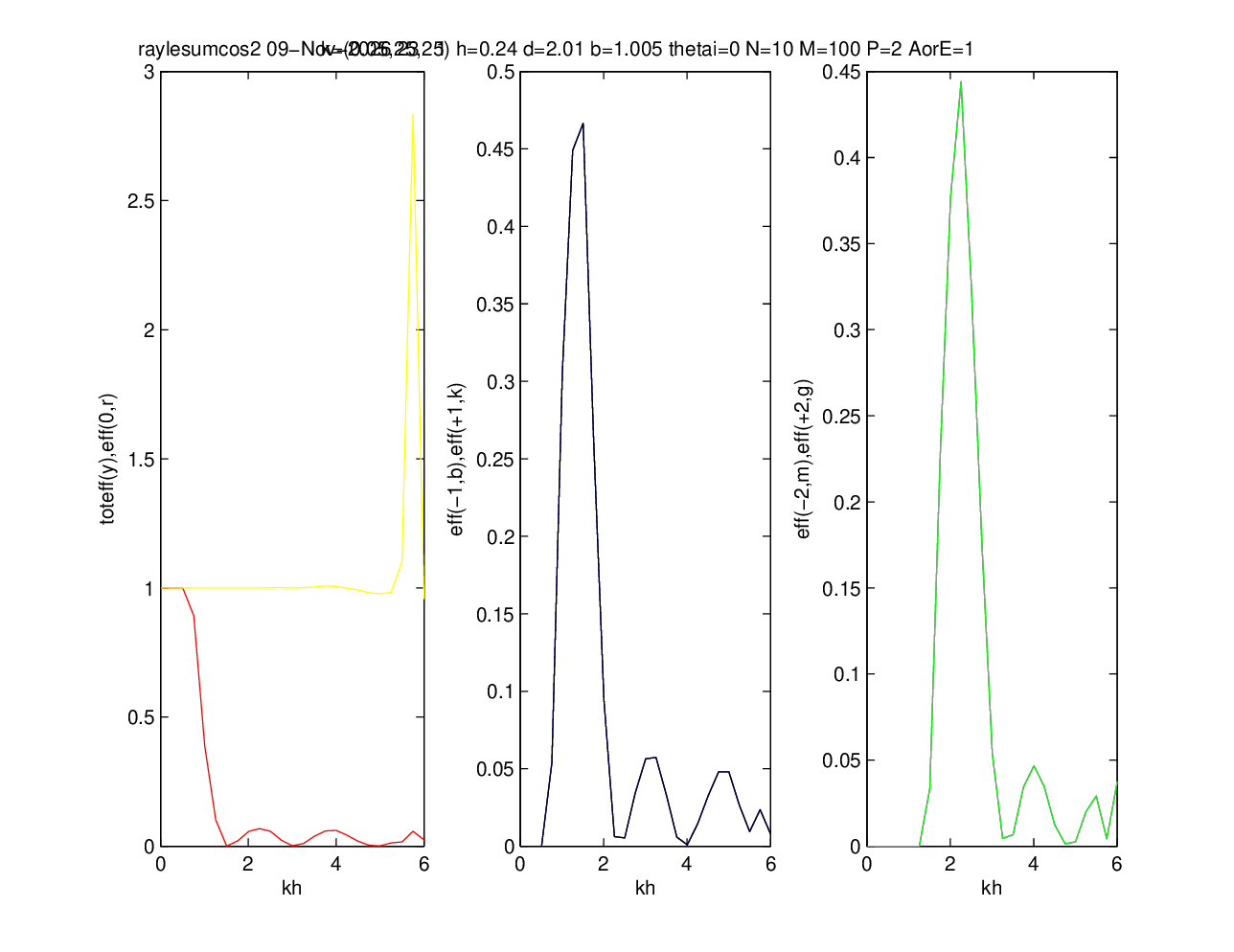}
                         }
    \subfloat[]{
      \includegraphics[width=0.3\textwidth]{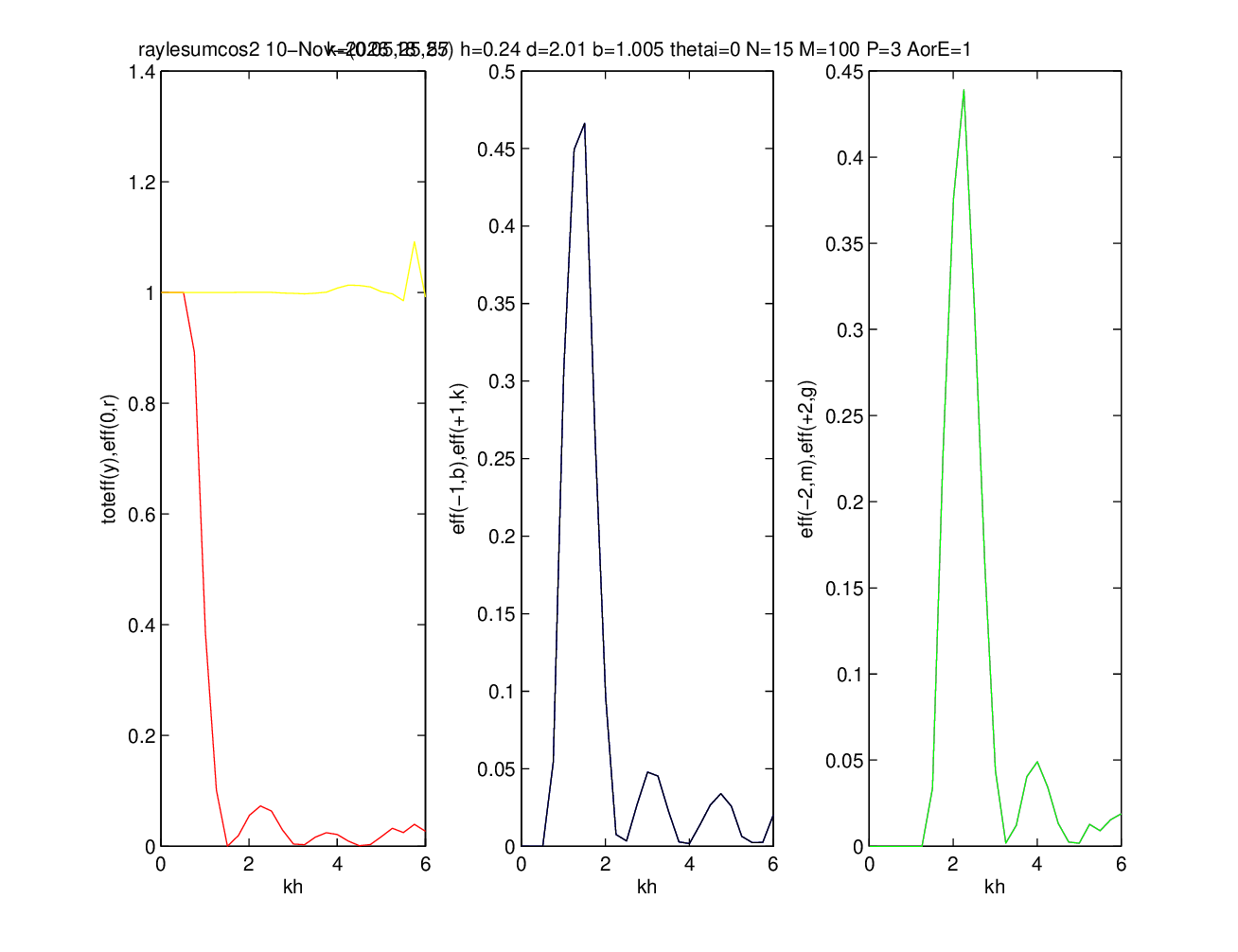}
                         }
    \caption{Fluxes for pseudo-triangular gratings of order $P$,~~$d=2.01,~~ h=0.24,~~ \theta^{i}=0^{\circ},~~N=15$:\\
(a) $P=1$,  (b) $P=2$,  (c) $P=3$  }
    \label{comp5}
  \end{center}
\end{figure}
\begin{figure}[ht]
  \begin{center}
    \subfloat[]{
      \includegraphics[width=0.3\textwidth]{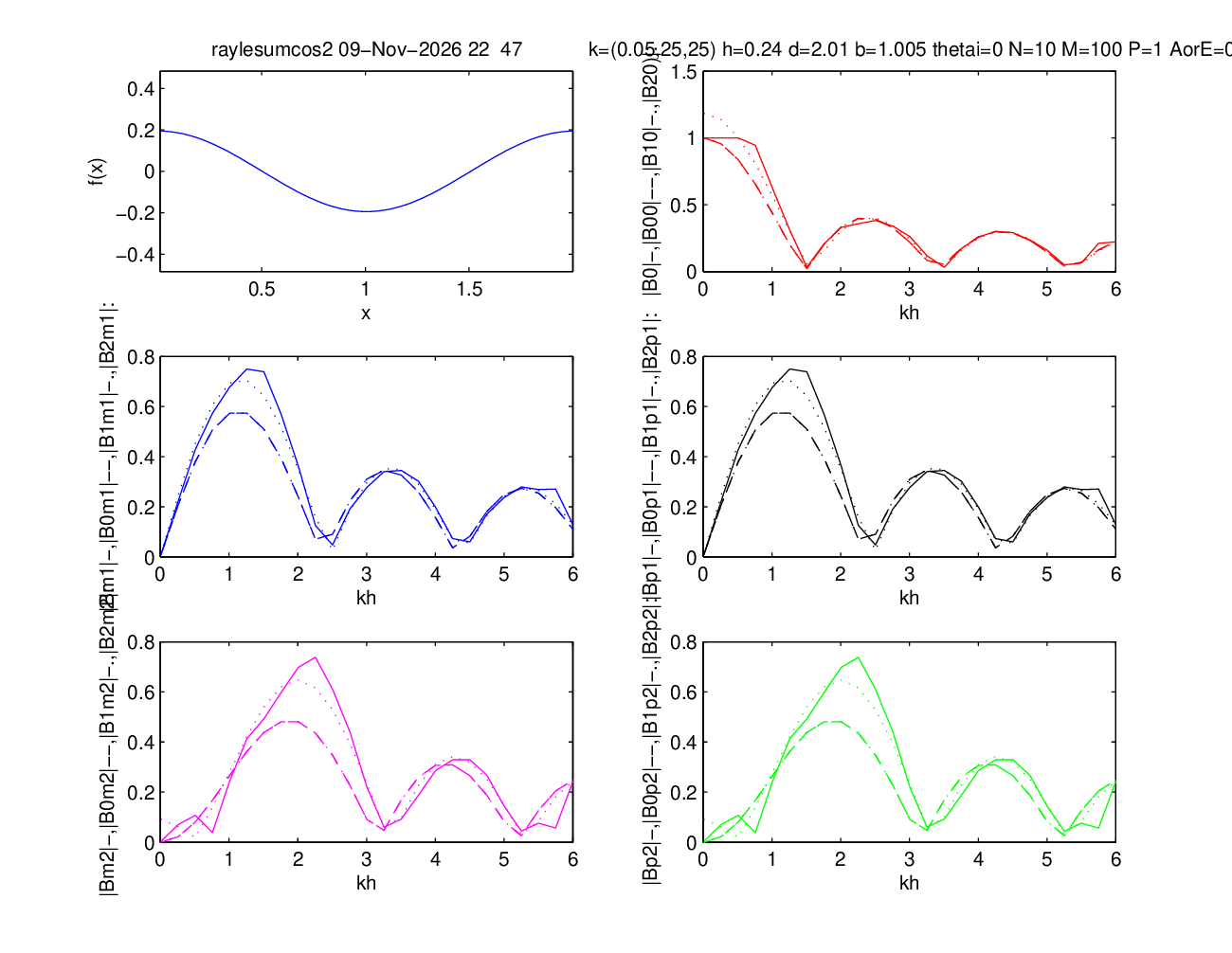}
                         }
    \subfloat[]{
      \includegraphics[width=0.3\textwidth]{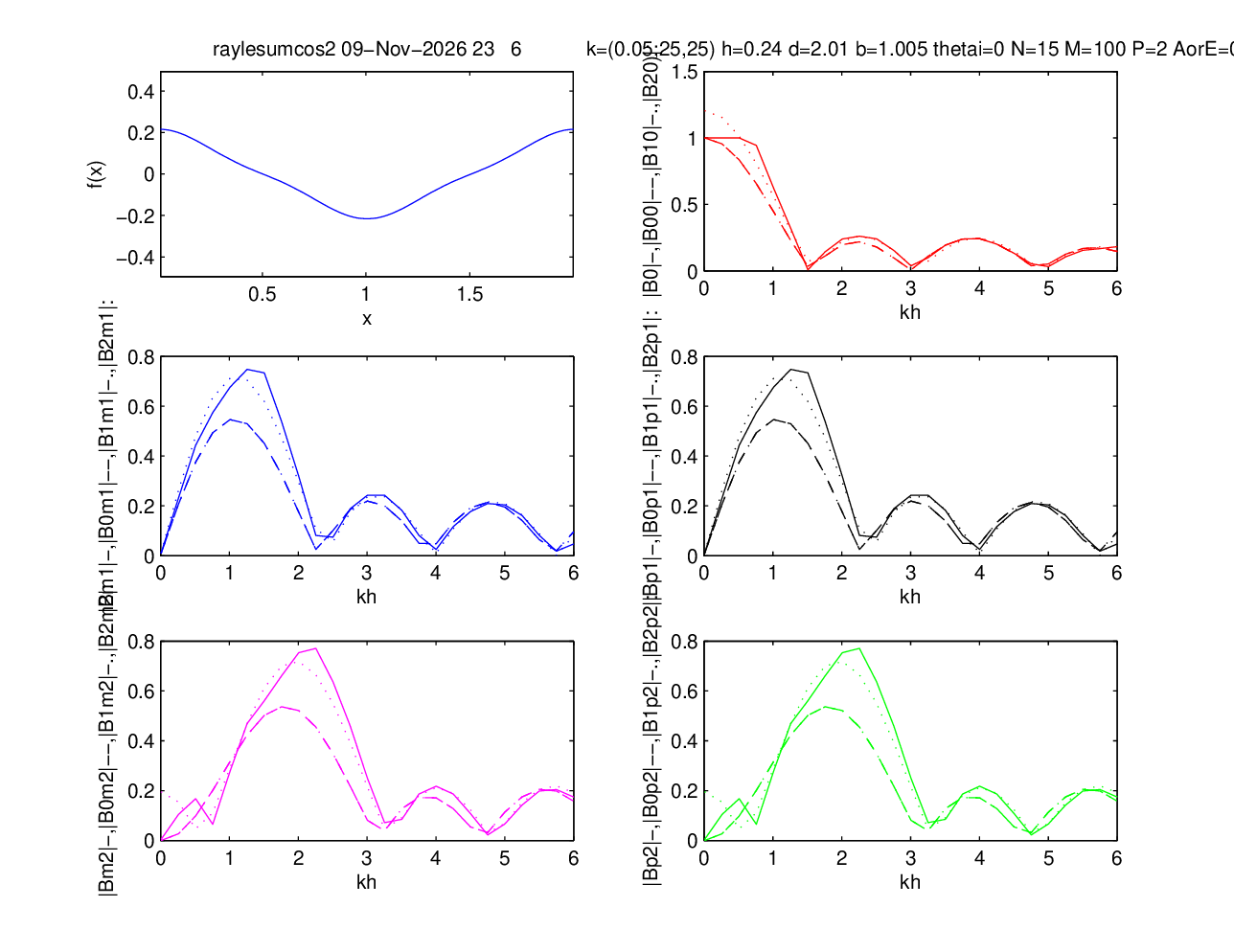}
                         }
    \subfloat[]{
      \includegraphics[width=0.3\textwidth]{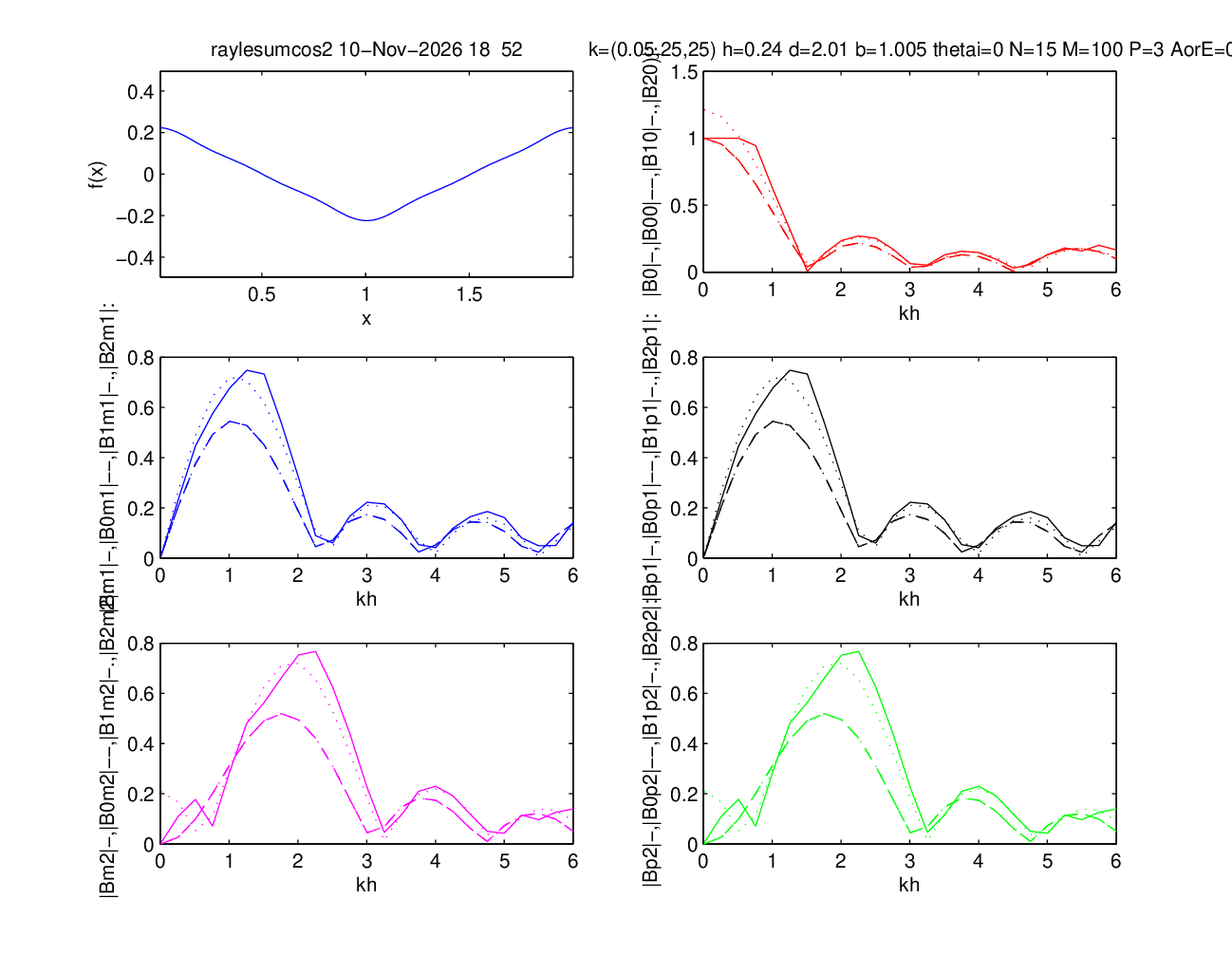}
                         }
    \caption{Plane-wave amplitudes for pseudo-triangular gratings of order $P$,~~$d=2.01,~~ h=0.24,~~ \theta^{i}=0^{\circ},~~N=15$:\\
(a) $P=1$,  (b) $P=2$,  (c) $P=3$  }
    \label{comp6}
  \end{center}
\end{figure}
\begin{figure}[ht]
  \begin{center}
    \subfloat[]{
      \includegraphics[width=0.3\textwidth]{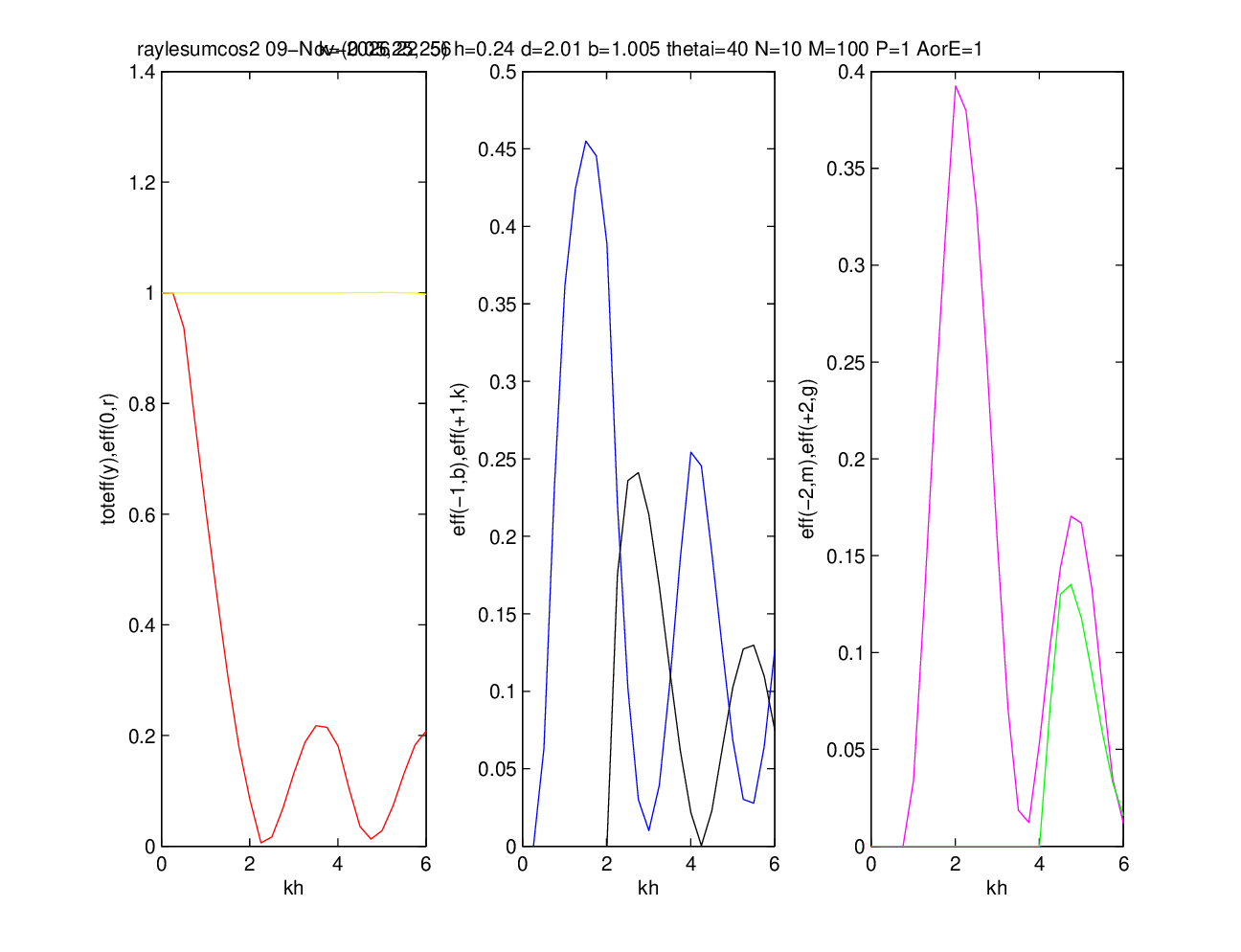}
                         }
    \subfloat[]{
      \includegraphics[width=0.3\textwidth]{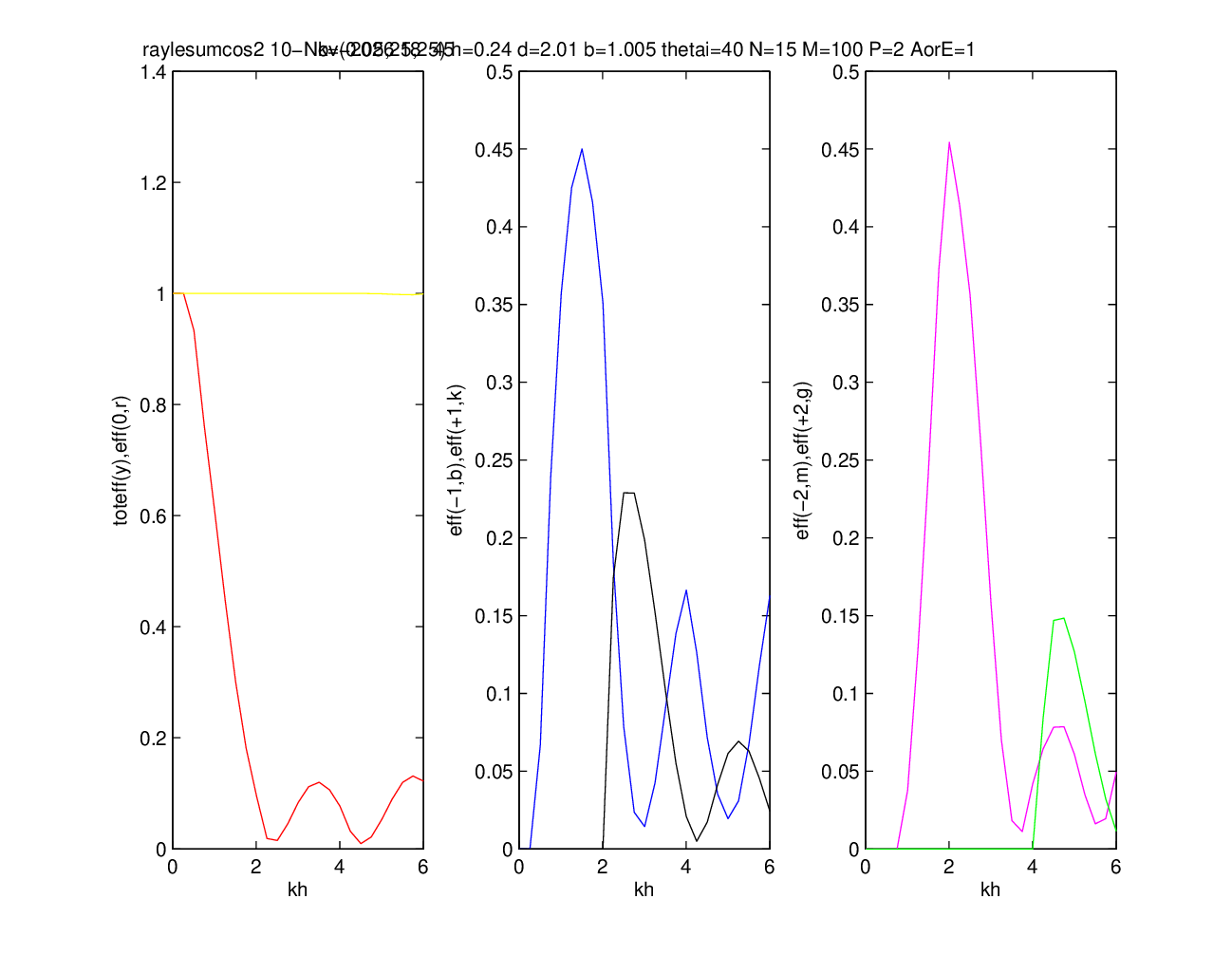}
                         }
    \subfloat[]{
      \includegraphics[width=0.3\textwidth]{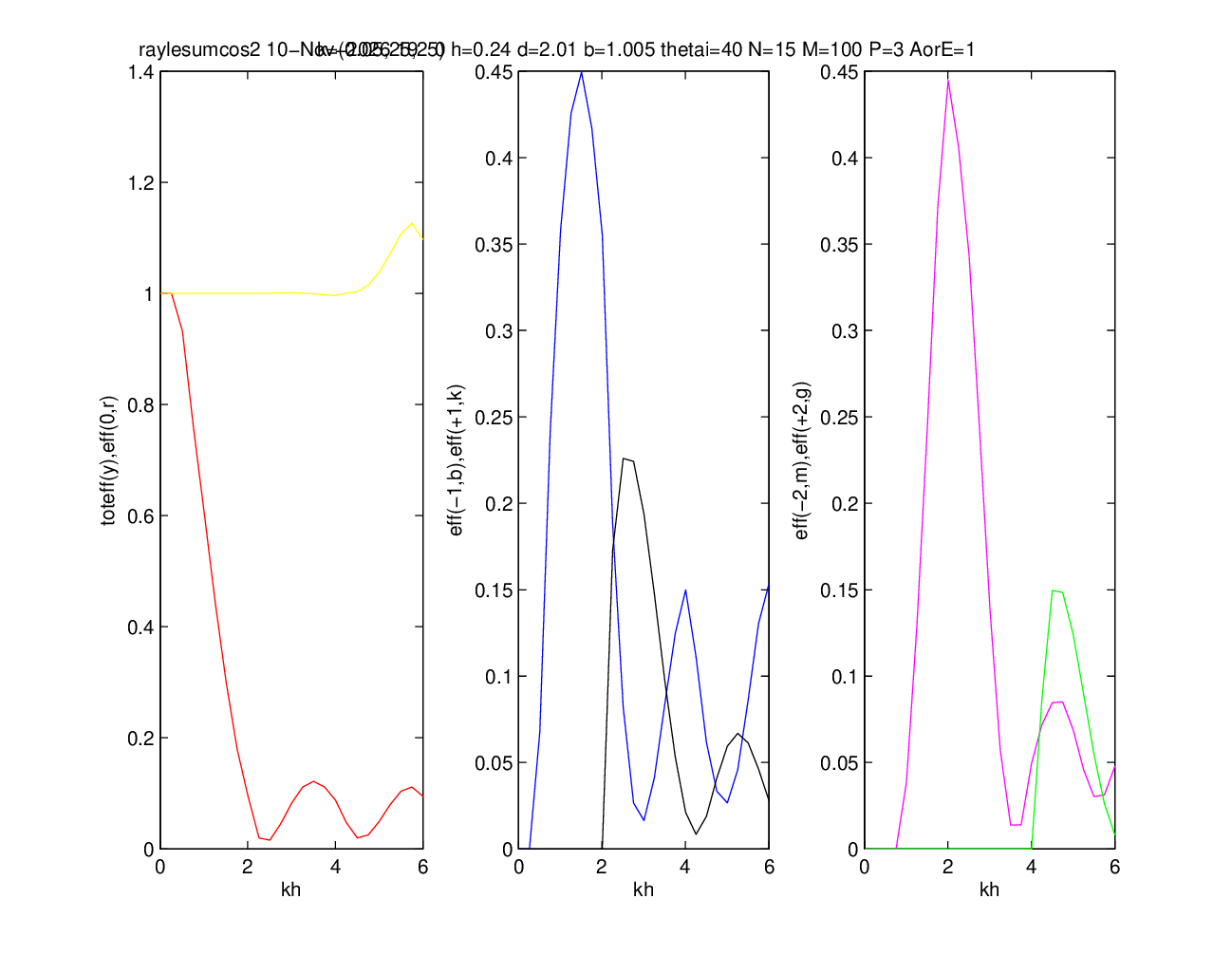}
                         }
    \caption{Fluxes for pseudo-triangular gratings of order $P$,~~$d=2.01,~~ h=0.24,~~ \theta^{i}=40^{\circ},~~N=15$:\\
(a) $P=1$,  (b) $P=2$,  (c) $P=3$  }
    \label{comp7}
  \end{center}
\end{figure}
\begin{figure}[ht]
  \begin{center}
    \subfloat[]{
      \includegraphics[width=0.3\textwidth]{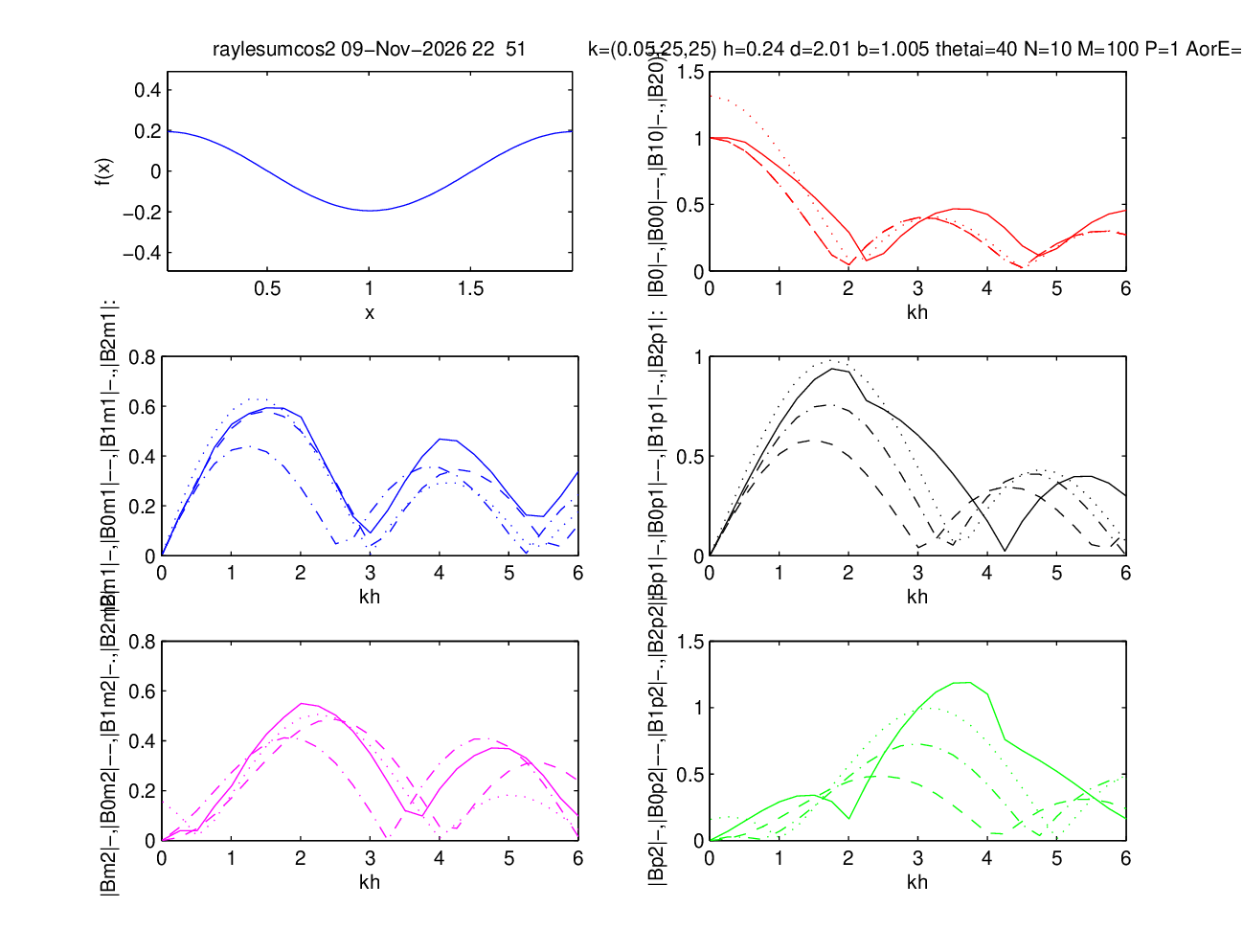}
                         }
    \subfloat[]{
      \includegraphics[width=0.3\textwidth]{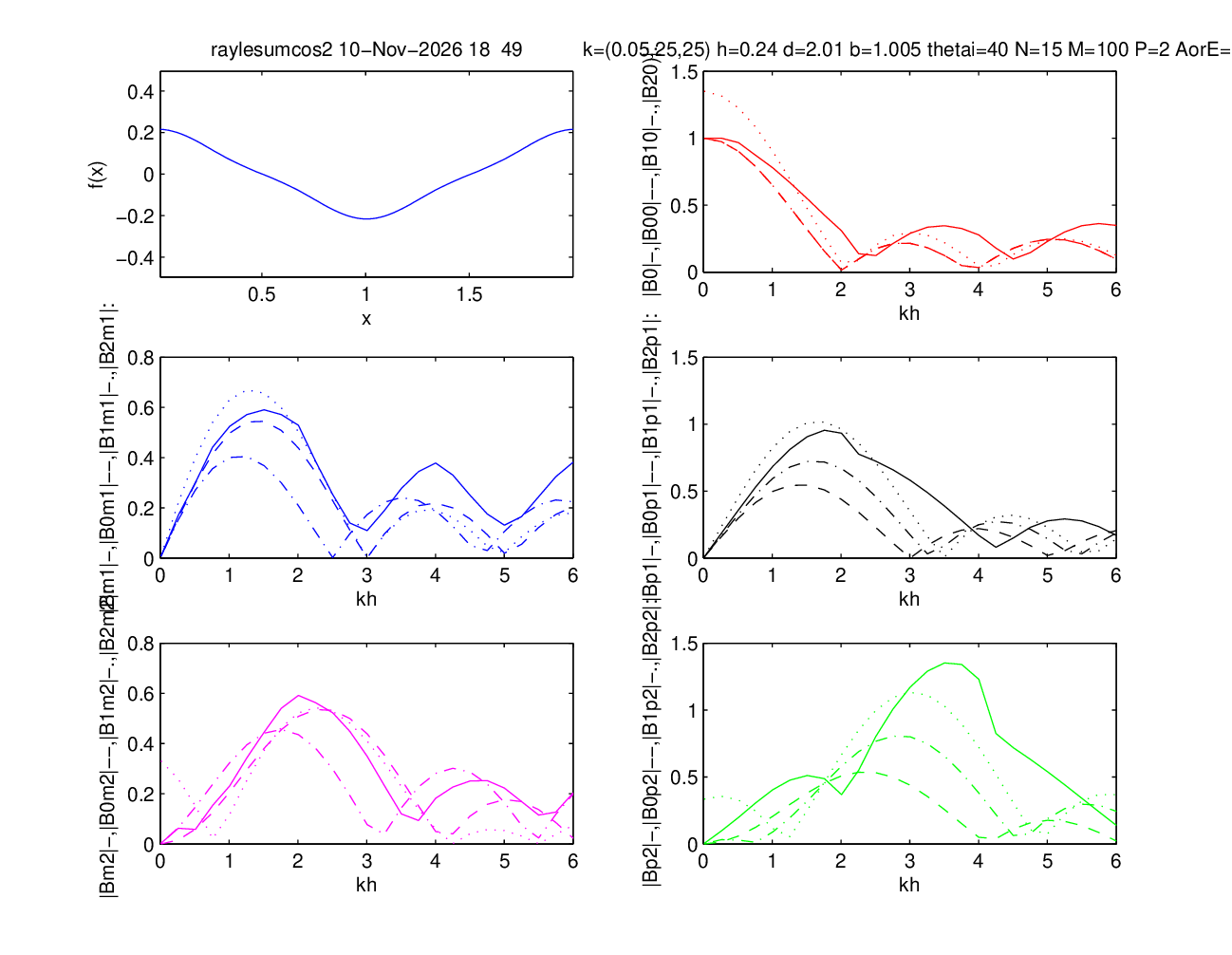}
                         }
    \subfloat[]{
      \includegraphics[width=0.3\textwidth]{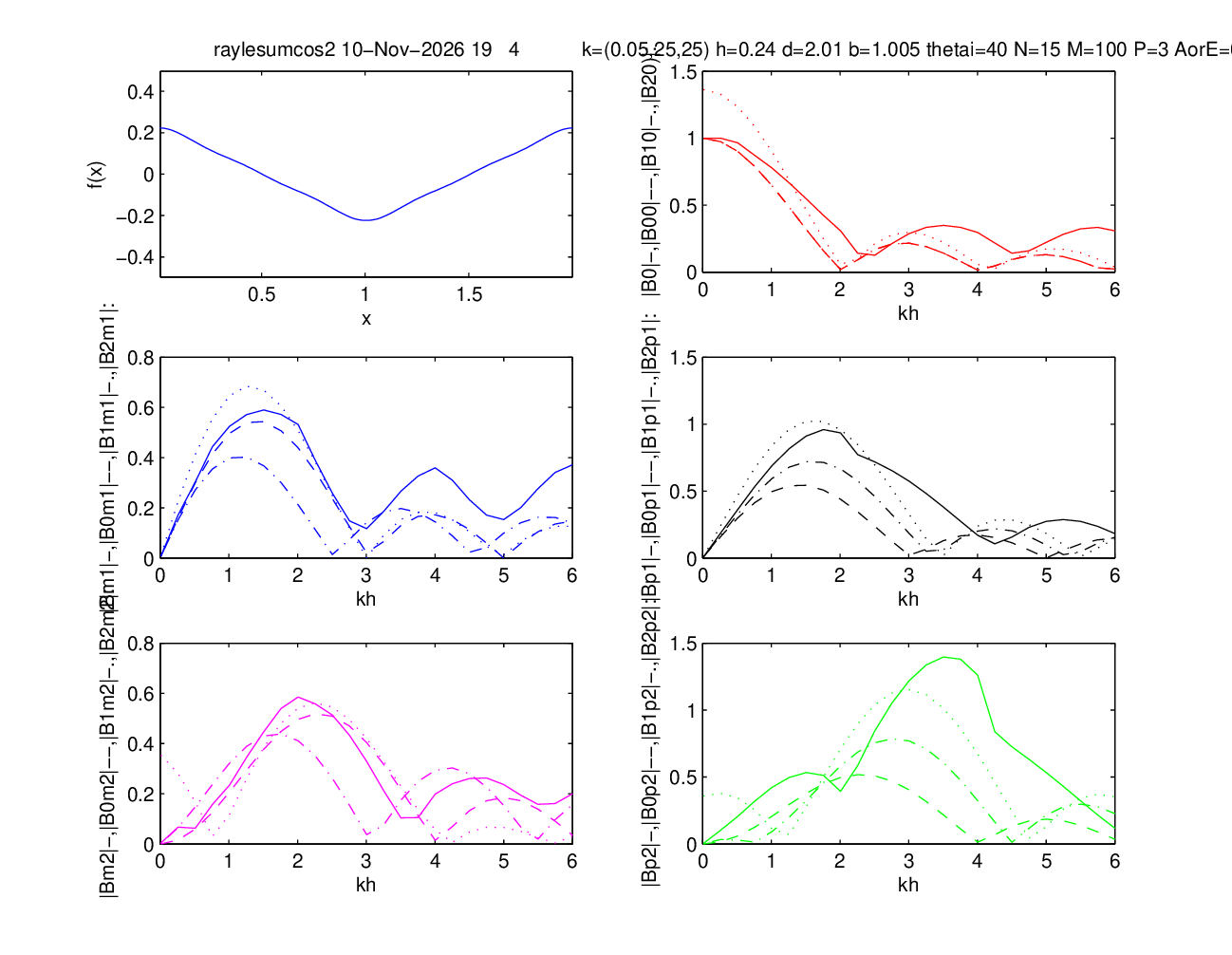}
                         }
    \caption{Plane wave amplitudes for pseudo-triangular gratings of order $P$,~~$d=2.01,~~ h=0.24,~~ \theta^{i}=40^{\circ},~~N=15$:\\
(a) $P=1$,  (b) $P=2$,  (c) $P=3$  }
    \label{comp8}
  \end{center}
\end{figure}
\clearpage
As predicted by mathematical considerations \cite{vf79}, the full Rayleigh theory is all the more deficient, the larger is $P$, notably due to the increased presence of high spatial frequency components in $f(x)$. Less well-known is the fact that the full Rayleigh theory is increasingly deficient, numerically-speaking, as $kd$ ($kh$ for constant $h/d$) increases. These facts are confirmed in the two figures depicting the fluxes.

The results concerning the plane wave amplitudes show that: 1) the comparison between the full Rayleigh and perturbation results is satisfactory for normal incidence, but only fair for skew incidence, 2) the second-order perturbation results constitute a better match to the full Rayleigh curves than the first- and zeroth-order perturbation counterparts, and 3) surprisingly, the grating responses are rather insensitive to $P$ (at least for small $P$).
\section{Numerical~~ results~~ for~~ gratings~~ whose~grooves~have~pseudo-rectangular shapes}
\subsection{Introductory remarks}
\begin{figure}[ht]
\begin{center}
\includegraphics[width=0.75\textwidth]{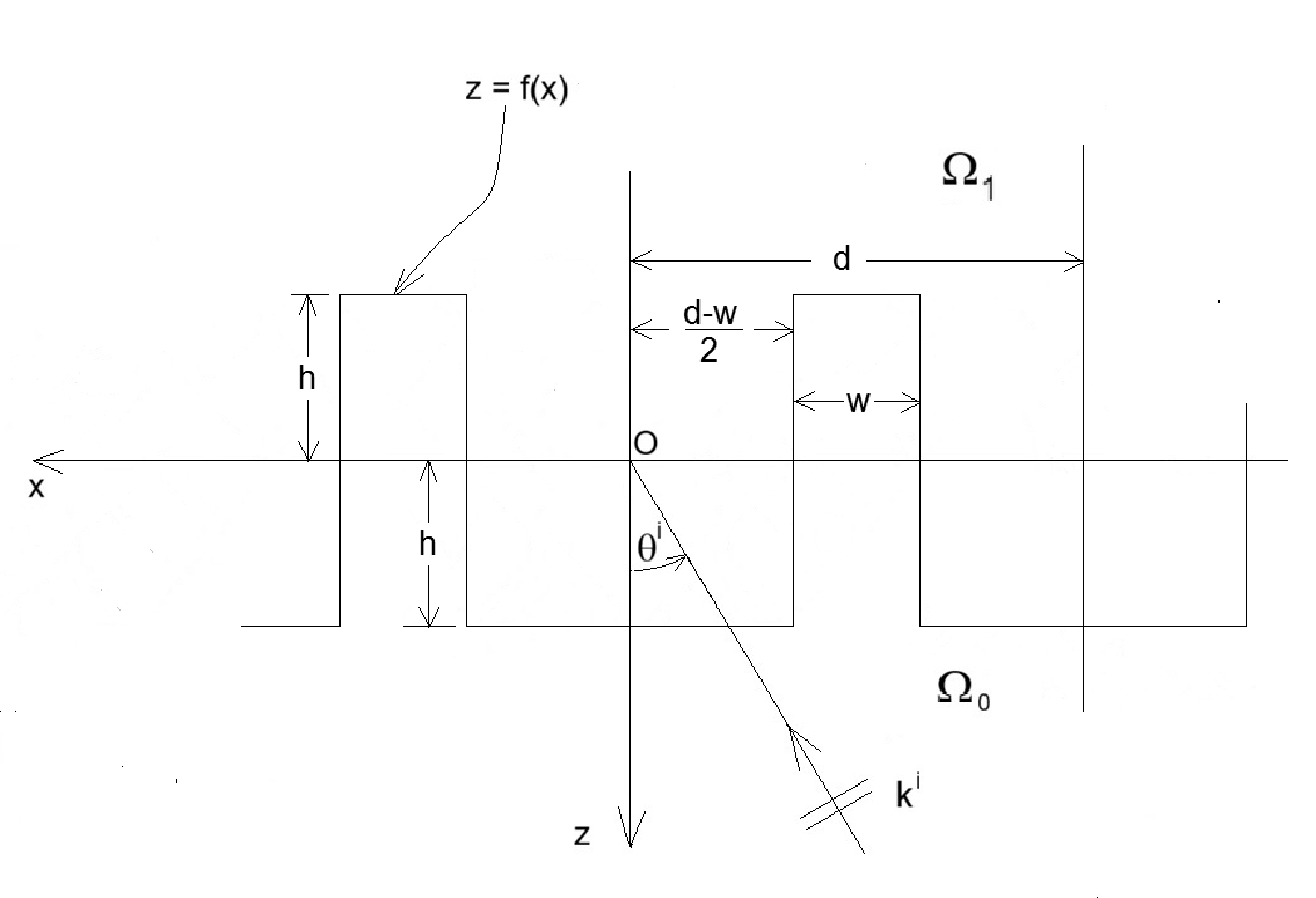}
\caption{Profile of symmetrical rectangular grating}
\label{rectang}
\end{center}
\end{figure}

At the outset, my intention was to present numerical results relative to gratings having the symmetrical rectangular profile depicted in fig.\ref{rectang} whose mathematical expression is:
\begin{equation}\label{ray_600}
f(x)=\left\{
\begin{array}{cc}
  ~h & ; 0\le x\le \frac{d-w}{2} \\
  -h & ; \frac{d-w}{2}\le x\le \frac{d+w}{2}\\
  ~h & ; \frac{d+w}{2}\le x\le d
\end{array}
~,
 \right.
\end{equation}

\noindent but I found it more meaningful (due to computational problems in the full Rayleigh method and to the impossibility of obtaining $\epsilon-$ perturbation solutions beyond order 0) to replace this profile by the one obtained by the Fourier series representation of (\ref{ray_600}), and, in order for this latter profile to be as close as possible to the cosinusoid, I chose $w=d/2$ in (\ref{ray_600}), whence it ensues that:
\begin{equation}\label{ray_620}
a_{p}=\varepsilon_{p}h\left[\delta_{p,0}-\text{sinc}(p \pi/2)\cos(p \pi)\right]~,
\end{equation}
so that
\begin{equation}\label{ray_630}
f(x)=\frac{4h}{\pi}\sum_{p=1}^{\infty}\frac{(-1)^{p+1}}{2p-1}\cos\left(\frac{2\pi}{d}(2p-1)x\right)~.
\end{equation}
As in the pseudo-triangular case, I shall take only a (small) finite amount of the terms in this series in my numerical applications of the full Rayleigh theory.
%
\subsection{Numerical results for $P=1,2,3$}
The following three figures are for the deepest grooves for which it was possible to carry out the computations via the full Rayleigh theory (in which all the integrals are evaluated by numerical integration).
\begin{figure}[ht]
  \begin{center}
    \subfloat[]{
      \includegraphics[width=0.3\textwidth]{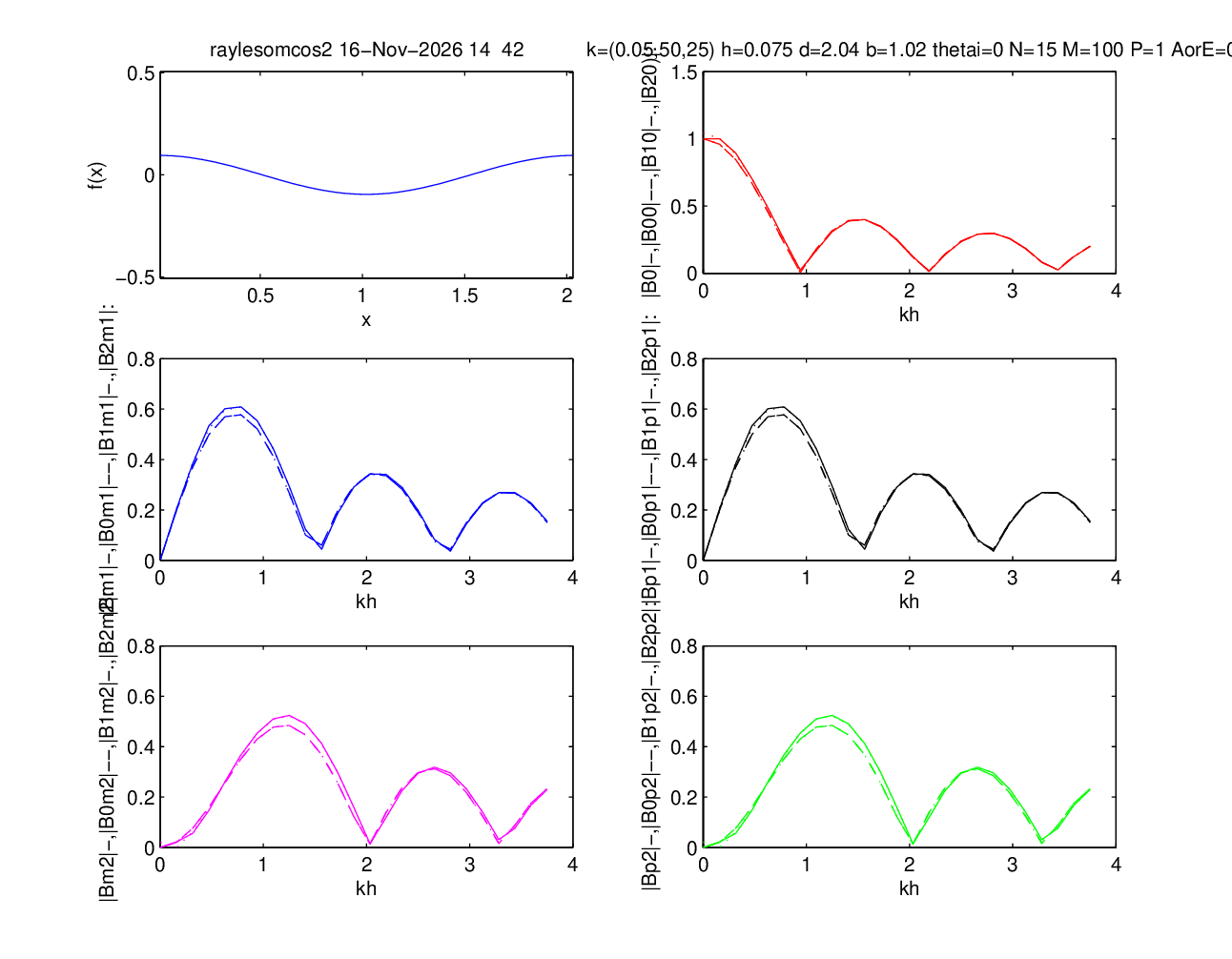}
                         }
    \subfloat[]{
      \includegraphics[width=0.3\textwidth]{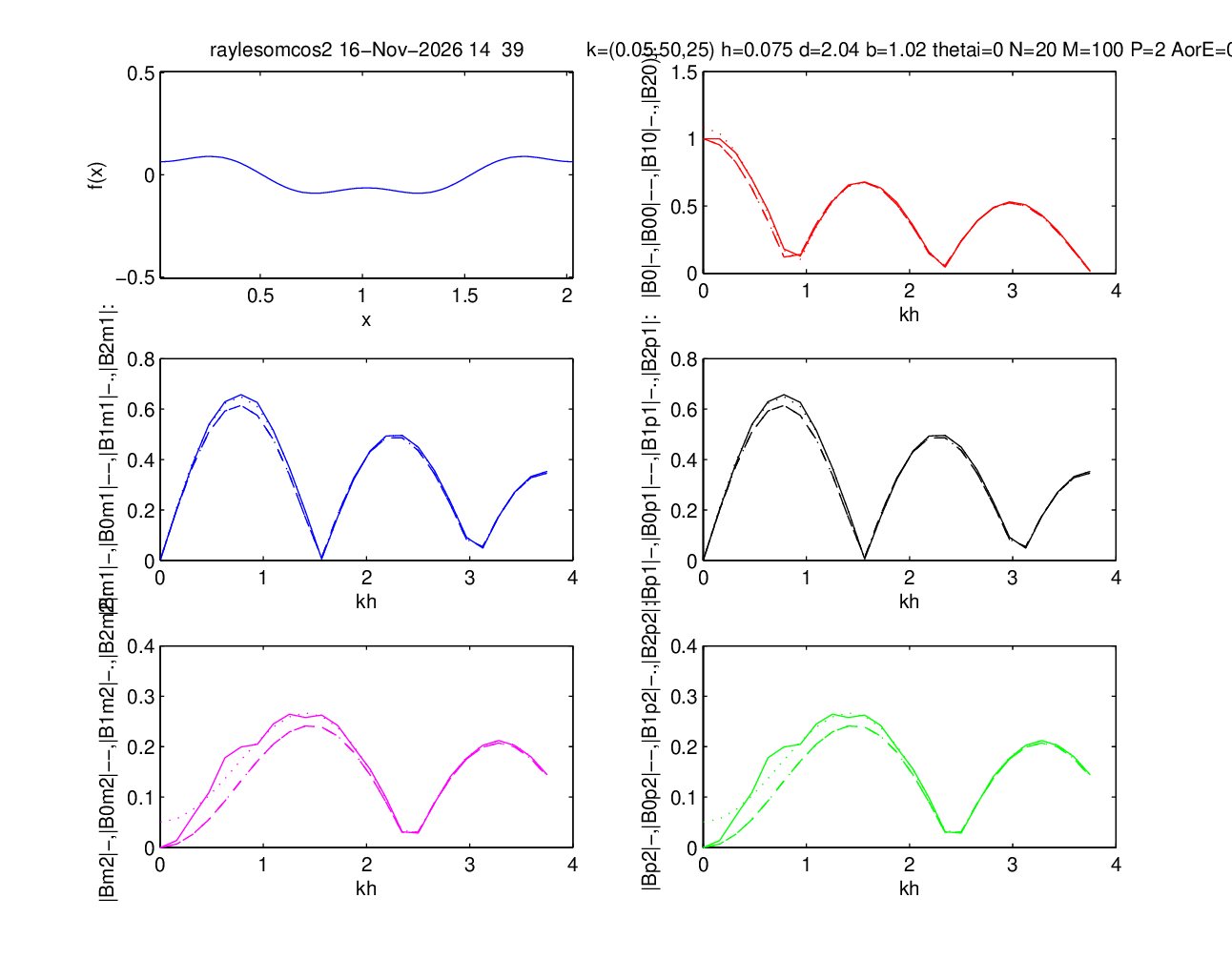}
                         }
    \subfloat[]{
      \includegraphics[width=0.3\textwidth]{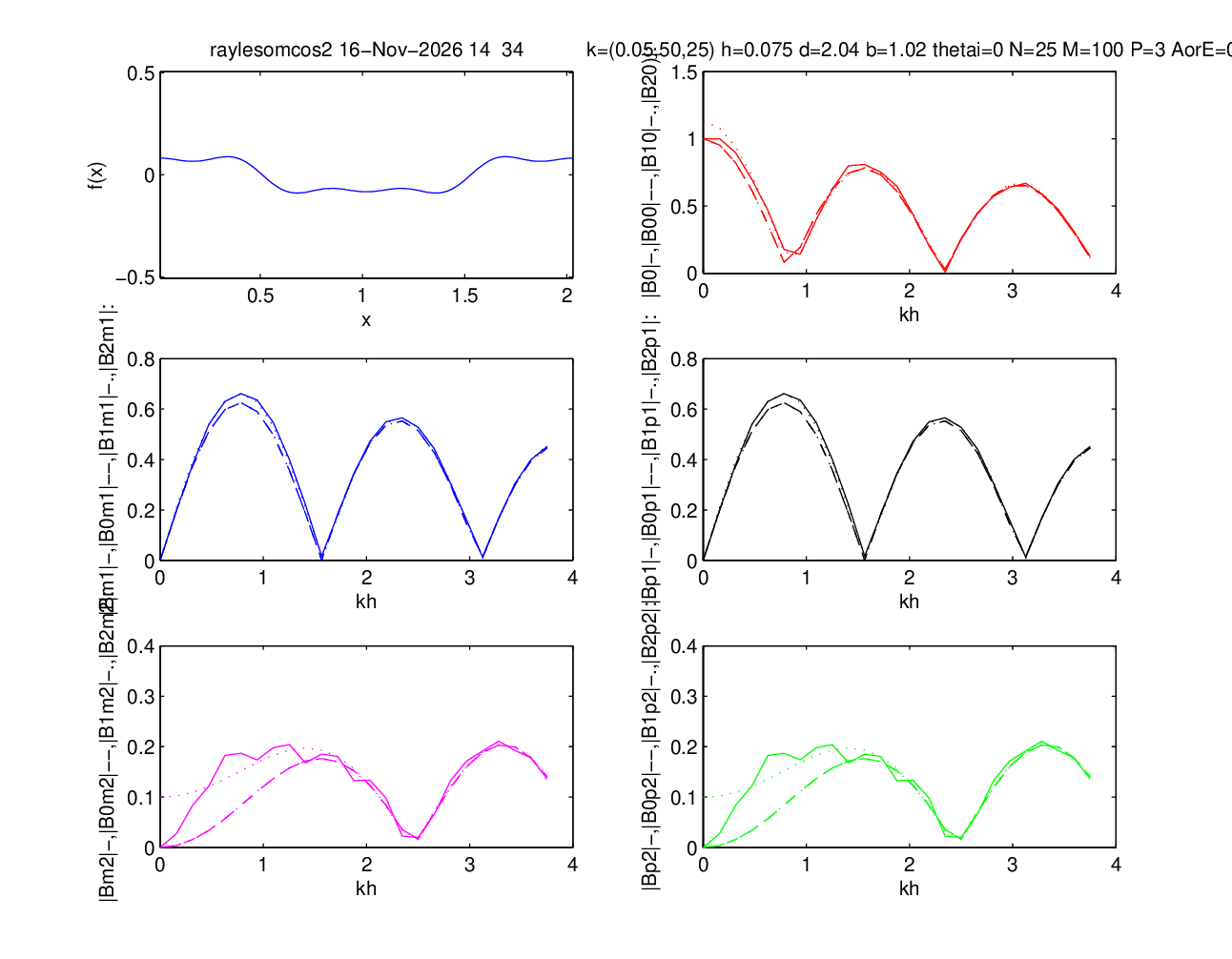}
                         }
    \caption{Plane wave amplitudes for pseudo-rectangular gratings of order $P$,~~$d=2.04,~~ h=0.075,~~ \theta^{i}=0^{\circ},~~N=15-25$:\\
(a) $P=1$,  (b) $P=2$,  (c) $P=3$  }
    \label{comp9}
  \end{center}
\end{figure}
\begin{figure}[ht]
  \begin{center}
    \subfloat[]{
      \includegraphics[width=0.3\textwidth]{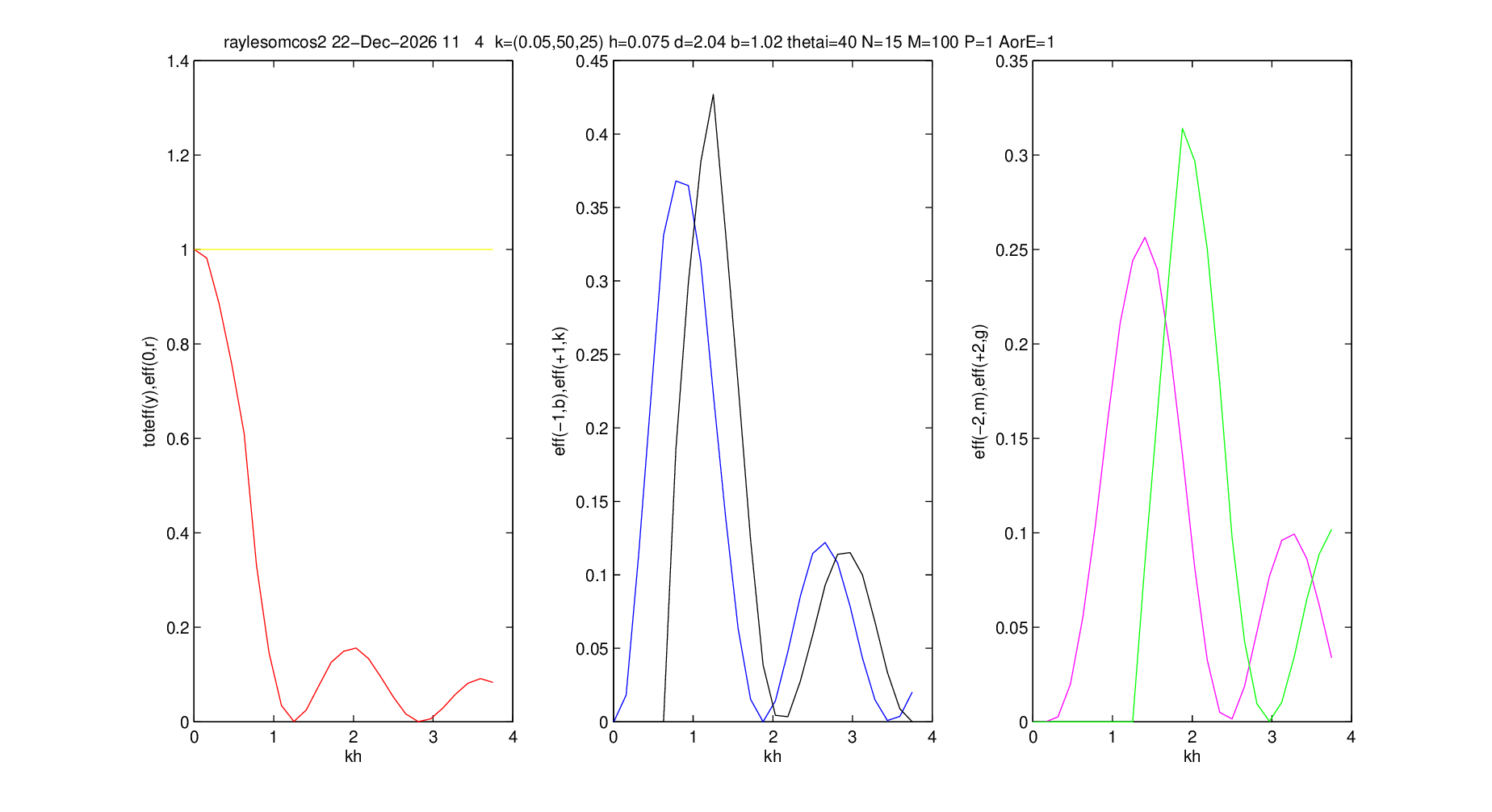}
                         }
    \subfloat[]{
      \includegraphics[width=0.3\textwidth]{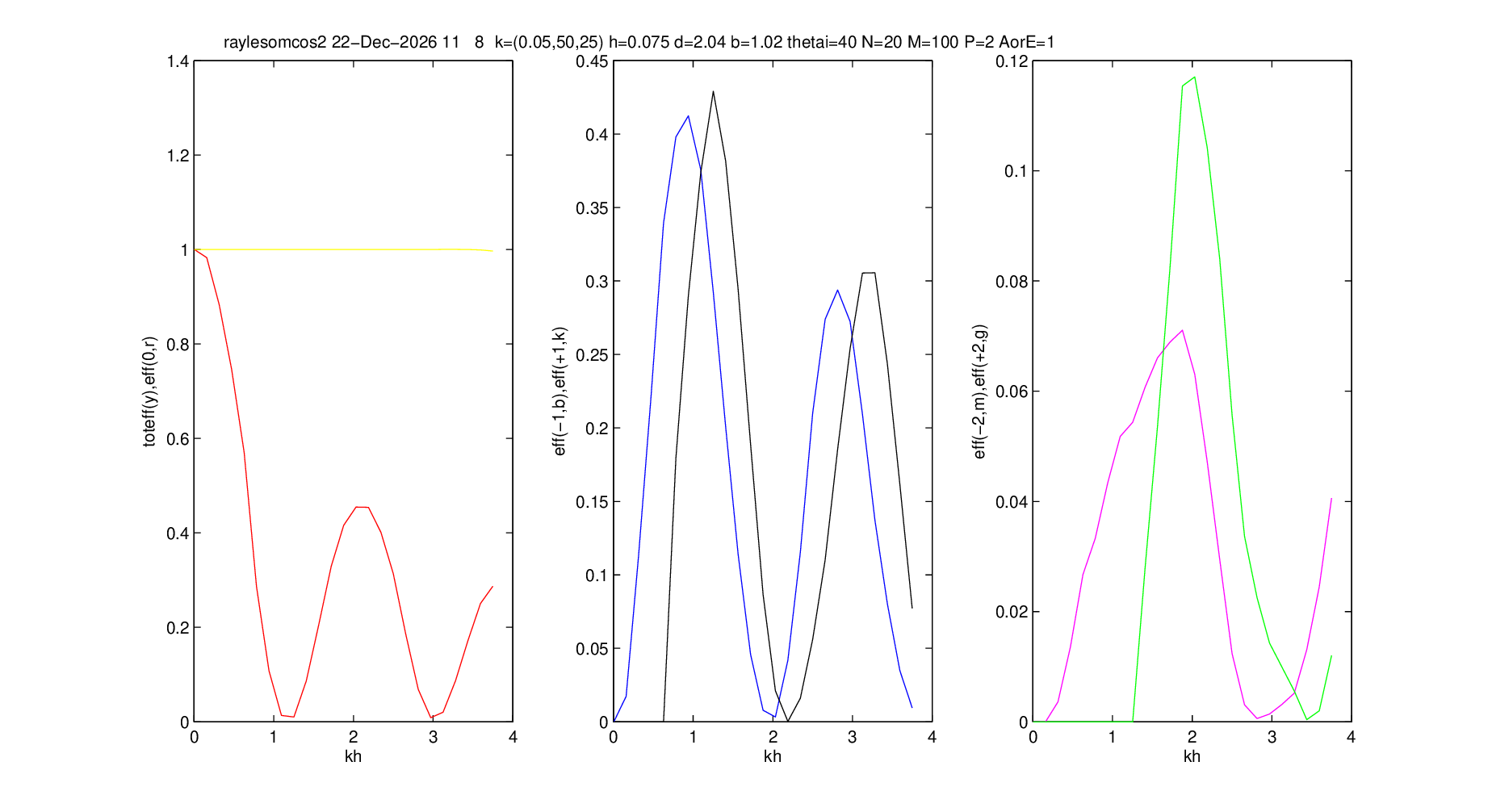}
                         }
    \subfloat[]{
      \includegraphics[width=0.3\textwidth]{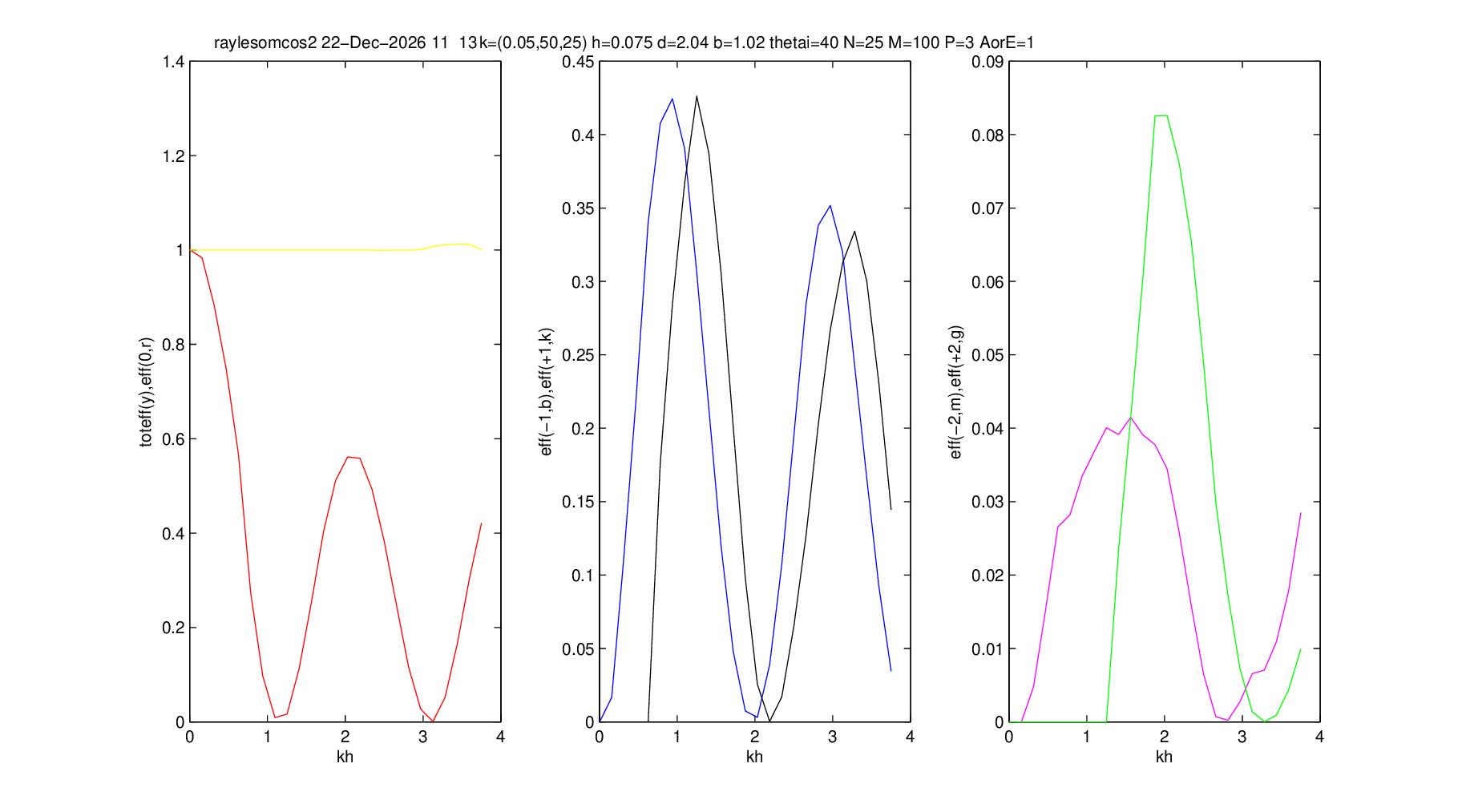}
                         }
    \caption{Fluxes for pseudo-rectangular gratings of order $P$,~~$d=2.04,~~ h=0.075,~~ \theta^{i}=40^{\circ},~~N=15-25$:\\
(a) $P=1$,  (b) $P=2$,  (c) $P=3$  }
    \label{comp10}
  \end{center}
\end{figure}
\begin{figure}[ht]
  \begin{center}
    \subfloat[]{
      \includegraphics[width=0.3\textwidth]{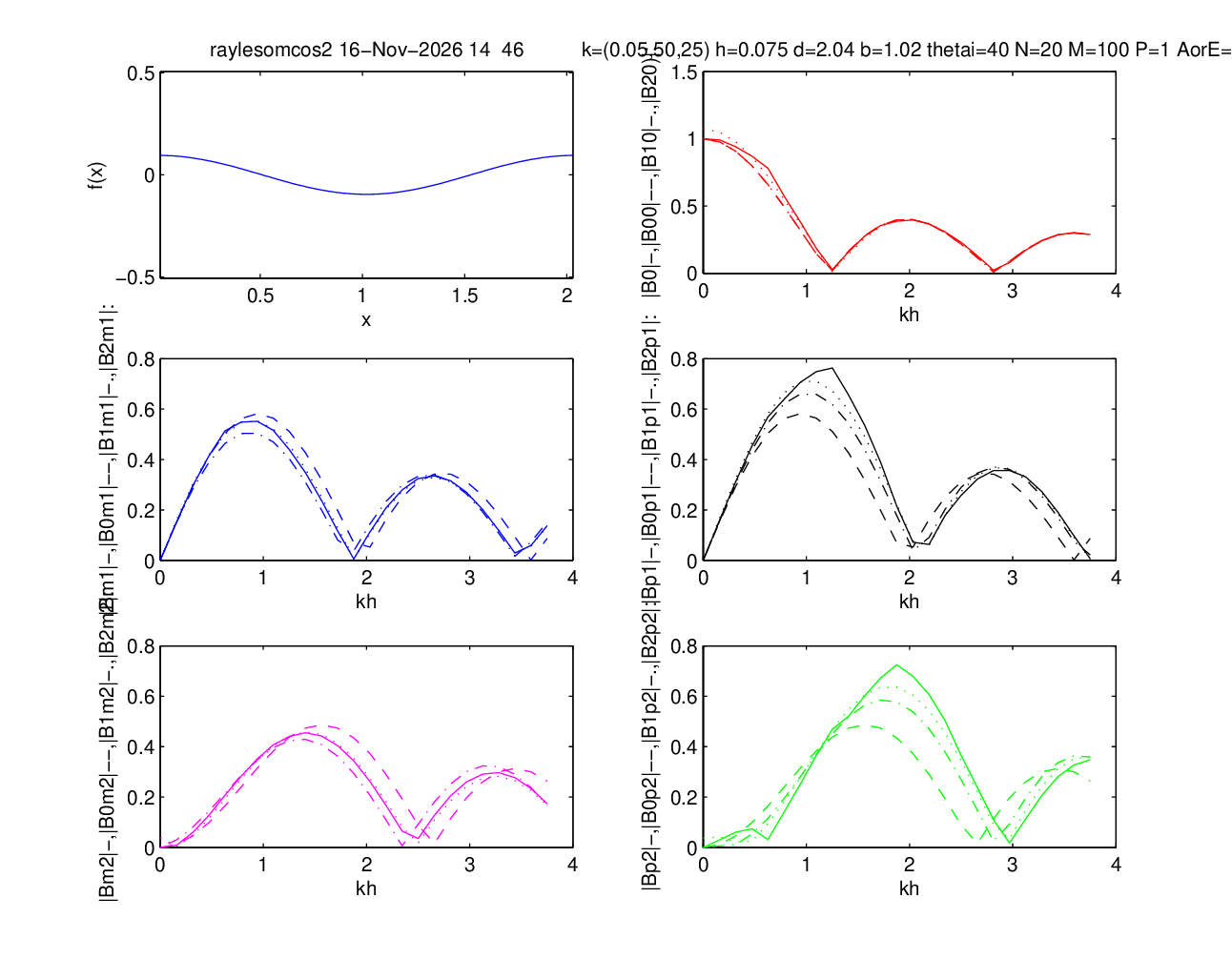}
                         }
    \subfloat[]{
      \includegraphics[width=0.3\textwidth]{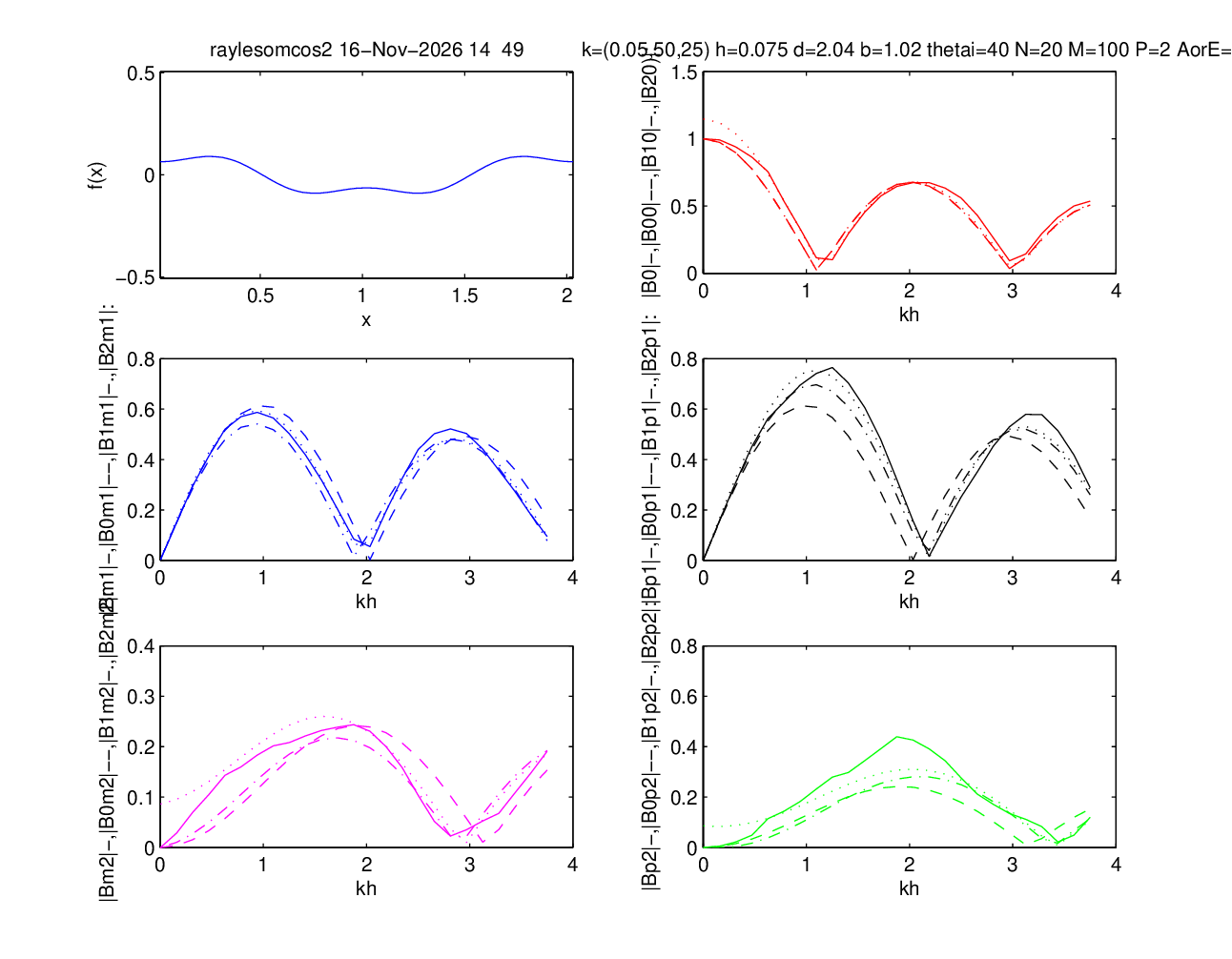}
                         }
    \subfloat[]{
      \includegraphics[width=0.3\textwidth]{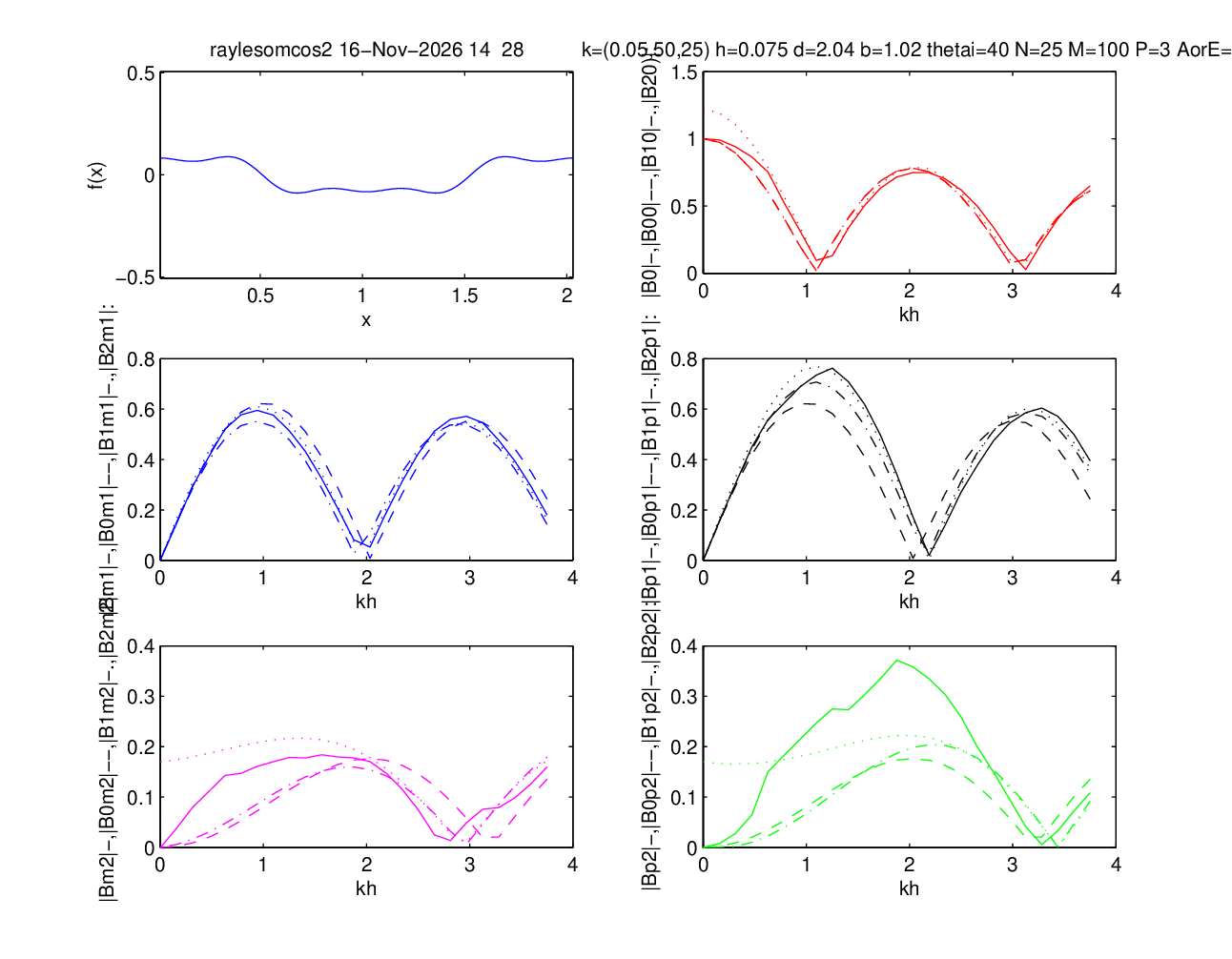}
                         }
    \caption{Plane wave amplitudes for pseudo-rectangular gratings of order $P$,~~$d=2.04,~~ h=0.075,~~ \theta^{i}=40^{\circ},~~N=15-25$:\\
(a) $P=1$,  (b) $P=2$,  (c) $P=3$  }
    \label{comp11}
  \end{center}
\end{figure}
\clearpage
As predicted by mathematical considerations \cite{vf79}, the full Rayleigh theory is all the more deficient, the larger is $P$, notably due to the increased presence of high spatial frequency components in $f(x)$. As found previously for the pseudo-triangular gratings, I find that the full Rayleigh theory is increasingly deficient, numerically-speaking, as $kd$ ($kh$ for constant $h/d$) increases. These facts are confirmed in the  figure depicting the flux.

The results concerning the plane wave amplitudes show that: 1) the comparison between the full Rayleigh and perturbation results is satisfactory for normal incidence, but only fair for skew incidence, 2) the second-order perturbation results constitute a better match to the full Rayleigh-Bessel curves than the first- and zeroth-order perturbation counterparts,  3) the zeroth-order amplitudes (deriving from both the full and perturbation Rayleigh methods), increasingly tend to periodic functions of $kh$ with increasing $P$, which fact suggests that $|B_{0}|$ becomes a periodic function of $kh$ when the pseudo-rectangular profile grating becomes a rectangular profile grating. This latter prediction will be confirmed in theoretical manner in the last section of this contribution.
\section{Plane-wave response of gratings whose grooves have rectangular shapes}
As mentioned above, the full Rayleigh method cannot be applied for gratings with profiles (\ref{ray_600}), even for $w=d/2$, in order to furnish quasi-rigorous reference solutions which are to be compared to the high frequency perturbation solutions beyond $P=3$ for such profiles, and then only for  structures associated with rather small values of $h/d$.

However, it {\it is possible} to compute the zeroth-order perturbation solution, and it {\it is possible} to obtain rigorous reference solutions by another (termed 'modal') method. These two facts make it possible to address the problem of the plane wave response of gratings with rectangular profiles (\ref{ray_600}).

In addition, it is possible, by these means, to provide  the full meaning of what Rayleigh  wrote in his introduction (quoted above) to the publication \cite{ra07}.
\subsection{The zeroth-order $\epsilon-$ perturbation approximation stemming from the full Rayleigh theory for gratings whose grooves have  rectangular shapes}
For convenience, I displace the profile horizontally and vertically so that it takes the functional form (over one spatial period $d$):
\begin{equation}\label{ray_640}
f(x)=\left\{
\begin{array}{cc}
  ~-2h & ; -w/2\le x\le w/2 \\
  ~0 & ; w/2\le x\le d-w/2
\end{array}
~,
 \right.
\end{equation}
and attempt to obtain the zeroth-order $\epsilon-$ perturbation approximation  $B_{j}^{[0]}$ of $B_{j}$. Recalling that $\zeta=x/d$, I found previously that
\begin{equation}\label{ray_650}
B_{j}^{[0]}=-\int_{-w/2d}^{1-w/2d}d\zeta\exp[-\imath(2\pi j\zeta+2kc^{i}g(\zeta))]~,
\end{equation}
or, more specifically,
\begin{equation}\label{ray_660}
B_{j}^{[0]}=-\int_{-w/2d}^{w/2d}d\zeta\exp[-\imath( 2\pi j\zeta-4kc^{i}h)]
-\int_{-w/2d}^{1-w/2d}d\zeta\exp[-\imath 2\pi j\zeta]~,
\end{equation}
which, after integrations, becomes:
\begin{equation}\label{ray_670}
B_{j}^{[0]}=\left[-\frac{\exp(-\imath 2\pi jw/d)}{-\imath 2\pi j}\left(\exp(\imath 4kc^{i}h)-1\right)\right]
+\frac{\exp(\imath 2\pi jw/d)}{-\imath 2\pi j}\left(\exp(\imath 4kc^{i}h)-\exp(-\imath 2\pi j)\right)~,
\end{equation}
or
\begin{equation}\label{ray_680}
B_{j}^{[0]}=[~]+\frac{\exp(\imath 2\pi jw/d)}{\imath 2\pi j}\left(\exp(\imath 4kc^{i}h)-1\right)+\frac{\exp(\imath 2\pi jw/d)}{-\imath 2\pi j}\left(1-\exp(-\imath 2\pi j)\right)~,
\end{equation}
whence
\begin{equation}\label{ray_690}
B_{j}^{[0]}=-\delta_{j,0}-\frac{w}{d}
\left(\exp(\imath 4c^{i}kh)-1\right)\text{sinc}(\pi jw/d)~.
\end{equation}
It then follows that
\begin{equation}\label{ray_695}
B_{0}^{[0]}=-\left(\frac{d-w}{d}\right)-\frac{w}{d}
\exp(\imath 4c^{i}kh)~,
\end{equation}
which is a result that will be discussed further on in connection with Rayleigh's introduction to his publication \cite{ra07}.
\subsection{Introduction to the rigorous (modal) theory for gratings whose grooves have  the rectangular shape}
The $z=f(x)$ representation (\ref{ray_640}) of the rectangular grating profile in fig. \ref{rectang} is inadequate in the context of the about-to-be-presented modal theory since the latter requires the specification of the boundary conditions on the vertical faces of the grating profile. More specifically, the modal theory views the space $\Omega_{0}$ underneath the grating profile (i.e., the continuous curve $\Gamma$) as being divided into two subspaces: $\Omega^{+}$ (the half space $z>0$), and $\Omega^{-}$ (the infinite set of rectangular grooves of width $w$ and depth $2h$, displaced regularly along the $x$ axis by the distance $d$).
\subsection{The boundary value problem in the context of the modal theory}

Consequently, the modal theory boundary value problem is cast in the following form:
\begin{equation}\label{ray_700}
u_{,xx}(\mathbf{x})+u_{,zz}(\mathbf{x})+k^{2}u(\mathbf{x})=0~;~
\mathbf{x}\in\Omega^{+}\cup\Omega^{-}~,
\end{equation}
\begin{equation}\label{ray_710}
u(\mathbf{x})=u^{-}(\mathbf{x})~;~\mathbf{x}\in\Omega^{-}~,
\end{equation}
\begin{equation}\label{ray_720}
u(\mathbf{x})=u^{+}(\mathbf{x})=u^{i}(\mathbf{x})+u^{d}(\mathbf{x})~;~\mathbf{x}\in\Omega^{+}~,
\end{equation}
\begin{equation}\label{ray_730}
u^{i}(\mathbf{x})=\exp[ik(s^{i}x-c^{i}z)]~,
\end{equation}
\begin{equation}\label{ray_740}
u^{d}(\mathbf{x})\sim\text{outgoing waves}~;~\|\mathbf{x}\|\rightarrow\infty~,
\end{equation}
\begin{equation}\label{ray_750}
u^{+}(x,0)=u^{-}(x,0)~;~\forall x\in[-w/2,w/2]~,
\end{equation}
\begin{equation}\label{ray_760}
u_{,z}^{+}(x,0)=u_{,z}^{-}(x,0)~;~\forall x\in[-w/2,w/2]~,
\end{equation}
\begin{equation}\label{ray_770}
u^{+}(x,0)=0~;~\forall x\in[w/2,d-w/2]~,
\end{equation}
\begin{equation}\label{ray_780}
u^{-}(-w/2,0)=0~;~\forall z\in[-2h,0]~,
\end{equation}
\begin{equation}\label{ray_790}
u^{-}(w/2,0)=0~;~\forall z\in[-2h,0]~,
\end{equation}
\begin{equation}\label{ray_800}
u^{-}(x,-2h)=0~;~\forall x\in[-w/2,w/2]~.
\end{equation}
Eq. (\ref{ray_730}) and the periodicity of the grating profile entail the (Floquet) relation
\begin{equation}\label{ray_810}
u^{\pm}(x+d,z)=u^{\pm}(x,z)\exp(iks^{i}d)~,
\end{equation}
which is the reason why the continuity and boundary conditions (\ref{ray_750})-(\ref{ray_800}) have been expressed only for the single (central) through whose domain is henceforth denoted by $\Omega^{-}$.
\subsection{The expression of the field in the half-space below the grooves}
Since $u^{+}(x,z)$ satisfies the same relations (\ref{ray_700})-(\ref{ray_740}) as $u(x,z)$ in the Rayleigh theory, it admits to the Rayleigh plane wave representation:
\begin{equation}\label{ray_820}
u^{+}(\mathbf{x})=u^{i}(\mathbf{x})+\sum_{n=-\infty}^{\infty}B_{n}\exp[\imath  k(s_{n}x+c_{n}z)]~;~
\forall\mathbf{x}\in\Omega^{+}~.
\end{equation}
\subsection{The modal expression of the groove field}
Separation of variables applied to (\ref{ray_700}) as well as the boundary conditions (\ref{ray_780})-(\ref{ray_800}), lead to the following representation of the groove field:
\begin{equation}\label{ray_830}
u^{-}(\mathbf{x})=\sum_{m=1}^{\infty}D_{m}~\sin[k\alpha_{m}(x+w/2)]\sin[k\beta_{m}(z+2h)]~;~
\forall\mathbf{x}\in\Omega^{-}
~,
\end{equation}
wherein
\begin{equation}\label{ray_840}
\alpha_{m}=\frac{m\pi}{kw}~~,~~\beta_{m}=[1-(\alpha_{m})^2]^\frac{1}{2}~;~\Re(\beta_{m})\ge 0~,~\Im(\beta_{m})\ge 0~.
\end{equation}
\subsection{Expressions for the modal and Rayleigh amplitudes via the conditions concerning the field on $z=0$}
Relations (\ref{ray_750})-(\ref{ray_770}) entail:
\begin{equation}\label{ray_850}
\int_{-w/2}^{d-w/2}u^{+}(x,0)\exp(-\imath ks_{j}x)\frac{dx}{d}=
\int_{-w/2}^{w/2}u^{-}(x,0)\exp(-\imath ks_{j}x)\frac{dx}{d}~;~
\forall j\in \mathbb{Z}~,
\end{equation}
\begin{equation}\label{ray_860}
\int_{-w/2}^{w/2}u_{,z}^{+}(x,0)\sin[k\alpha_{\mu}(x+w/2)]\frac{dx}{w}=
\int_{-w/2}^{w/2}u_{,z}^{-}(x,0)\sin[k\alpha_{\mu}(x+w/2)]\frac{dx}{w}~;~
\forall \mu\in \{1,2,....\}~,
\end{equation}
from which it is straightforward to find:
\begin{equation}\label{ray_870}
B_{j}=-\delta_{j,0}+\frac{w}{\imath 2d}\sum_{m=1}^{\infty}D_{m}\sin|k\beta_{m}2h]K_{m,j}^{-}~;~
\forall j\in \mathbb{Z}~,
\end{equation}
\begin{equation}\label{ray_880}
D_{\mu}=-\frac{c^{i}}{\beta_{\mu}}\sec(k \beta_{\mu}2h)K_{\mu,0}^{+}+\frac{\sec(k \beta_{\mu}2h)}{\beta_{\mu}}\sum_{n\in\mathbb{Z}}B_{n}c_{n}K_{\mu,n}^{+}~;~
\forall \mu\in \{1,2,...\}~,
\end{equation}
wherein
\begin{multline}\label{ray_890}
 K_{m,j}^{\pm}= 2\imath\exp(\mp\imath s_{j}kw/2)
 \int_{0}^{w}\sin(k\alpha_{m}\xi)\exp(\pm\imath ks_{j}\xi)\frac{d\xi}{w}=\\
 \imath^{m}\text{sinc}\left[\frac{kw}{2}(\alpha_{m}\pm s_{j})\right]-
 \imath^{-m}\text{sinc}\left[\frac{kw}{2}(-\alpha_{m}\pm s_{j})\right]~.
\end{multline}
\subsection{Linear systems either for $B_{j}$ only or for $D_{\mu}$ only}
The introduction of (\ref{ray_880}) into (\ref{ray_870}) gives rise to the linear system of equations for the $B_{j}$ only:
\begin{equation}\label{ray_900}
B_{j}=-\delta_{j,0}-\frac{wc^{i}}{\imath 2d}\sum_{m=1}^{\infty}\frac{\tan[k\beta_{m}2h]}{\beta_{m}}K_{m,j}^{-}K_{m,0}^{+}+
\frac{w}{\imath 2d}\sum_{n\in\mathbb{Z}}B_{n}c_{n}\sum_{m=1}^{\infty}
\frac{\tan[k\beta_{m}2h]}{\beta_{m}}K_{m,j}^{-}K_{m,n}^{+}~;~
\forall j\in \mathbb{Z}~,
\end{equation}
and the introduction of (\ref{ray_870}) into (\ref{ray_880}) gives rise to the linear system of equations for the $D_{\mu}$ only:
\begin{equation}\label{ray_910}
D_{\mu}=-\frac{2c^{i}}{\beta_{\mu}}\sec(k \beta_{\mu}2h)K_{\mu,0}^{+}+\frac{w}{\imath 2d}\frac{\sec(k \beta_{\mu}2h)}{\beta_{\mu}}\sum_{m=1}^{\infty}D_{m}\sin[k\beta_{m}2h]
\sum_{n\in\mathbb{Z}}c_{n}K_{\mu,n}^{+}K_{m,n}^{-}~;~
\forall \mu\in \{1,2,...\}~.
\end{equation}
I chose to obtain the $D_{\mu}$ via (\ref{ray_910}) and the $B_{j}$, after introduction of the $D_{\mu}$ into (\ref{ray_870}).
\subsection{Numerical resolution of the linear systems for $D_{\mu}$}
Eq. (\ref{ray_910}) can be cast into the form (for $M\rightarrow\infty$ and $N\rightarrow\infty$)
\begin{equation}\label{ray_920}
\sum_{m=1}^{M} E^{[N]}_{\mu,m}D^{[M,N]}_{m}=F_{\mu}~;~\mu=1,2,...,M~,
\end{equation}
in which
\begin{equation}\label{ray_930}
E^{[N]}_{\mu,m}=\delta_{\mu,m}-\frac{w}{\imath 2d}\frac{\sin(k \beta_{m}2h)}{\beta_{\mu}\cos(k \beta_{\mu}2h)}\sigma^{(N)}_{\mu,m}~~,~
F_{\mu}=-2c^{i}\frac{K^{-}_{\mu,0}}{\beta_{\mu}\cos(k\beta_{\mu}2h)}~~,~
\sigma_{\mu,m}^{[N])}=\sum_{n=-N}^{N}c_{n}K^{+}_{\mu,n}K^{-}_{m,n}~.
\end{equation}
The numerical procedure is the same as in the full Rayleigh theory except that two ($M,N$), instead of one ($N$) parameters are progressively increased until stabilization is obtained for the successive values of $D_{m}^{[M,N]}$.
\subsection{Zeroth-order high-frequency perturbation approximation of the solution deriving from the modal theory for gratings whose grooves have rectangular shapes}\label{zeroth}
I now assume, as was done previously for the Rayleigh theory, that the temporal frequency of the excitation is so high that
\begin{equation}\label{ray_1000}
kd>>2\pi~,
\end{equation}
so it is legitimate to make the (zeroth-order) approximations:
\begin{equation}\label{ray_1010}
s_{n}\sim s^{i}~~,~~c_{n}\sim c^{i}~,
\end{equation}
whence
\begin{equation}\label{ray_1020}
\sigma_{\mu,m}\sim\widetilde{\sigma}_{\mu,m}=c^{i}\sum_{n=-\infty}^{\infty}K^{+}_{\mu,n}K^{-}_{m,n}
~,\end{equation}
or, on account of (\ref{ray_890})
\begin{equation}\label{ray_1030}
\widetilde{\sigma}_{\mu,m}=-4c^{i}
\int_{0}^{w}\frac{d\xi}{w}\sin(k\alpha_{\mu}\xi)\int_{0}^{w}\frac{d\xi'}{w}\sin(k\alpha_{m}\xi')
\sum_{n\in\mathbb{Z}}\exp[\imath ks_{n}(\xi-\xi')]~.
\end{equation}
The Poisson sum formula \cite{mf53} leads to
\begin{equation}\label{ray_1040}
\sum_{n\in\mathbb{Z}}\exp\left[\imath \frac{2\pi n}{d}(\xi-\xi')\right]=d\sum_{n\in\mathbb{Z}}\delta(\xi-\xi'+nd)~,
\end{equation}
so that (recalling that $\mu,m\ge 1$)
\begin{equation}\label{ray_1050}
\widetilde{\sigma}_{\mu,m}=-4c^{i}
\int_{0}^{w}\frac{d\xi}{w}\sin(k\alpha_{\mu}\xi)\exp(\imath ks^{i}\xi)\int_{0}^{w}\frac{d\xi'}{w}\sin(k\alpha_{m}\xi')\exp(-\imath ks^{i}\xi')
\delta(\xi-\xi')=-2c^{i}\frac{d}{w}\delta_{\mu,m}~,
\end{equation}
whence
\begin{equation}\label{ray_1060}
D_{\mu}\sim -\frac{2c^{i}K_{\mu,0}^{+}}{\beta_{\mu}\cos(k\beta_{\mu} 2h)-c^{i}\imath \sin(k\beta_{\mu} 2h)}
~.
\end{equation}
If, in addition, I assume that
\begin{equation}\label{ray_1070}
kw>>2\pi
~,
\end{equation}
while maintaining intact the ratio $w/d$, then
\begin{equation}\label{ray_1080}
\alpha_{m}\sim 0~~,~~\beta_{m}\sim 1
~,
\end{equation}
so that I find
\begin{equation}\label{ray_1090}
D_{\mu}\sim \widetilde{D}_{\mu}=\frac{-2c^{i}K_{\mu,0}^{+}}{\cos(k 2h)-c^{i}\imath \sin(k  2h)}
~.
\end{equation}

The final step is to obtain the $B_{n}$ from the $D_{\mu}$. On account of (\ref{ray_1070}) I find
\begin{multline}\label{ray_1100}
B_{j}\sim \widetilde{B}j=-\delta_{j,0}+\frac{w}{\imath 2d}\sin(k2h)\sum_{m=1}^{\infty}\widetilde{D}_{m}K_{m,j}^{-}=\\
-\delta_{j,0}-\left(\frac{wc^{i}}{\imath d}\right)\left(\frac{\sin(k2h)}{\cos(k 2h)-c^{i}\imath \sin(k  2h)}\right)\sum_{m=1}^{\infty}K_{m0}^{+}K_{m,j}^{-}~;~
\forall j\in \mathbb{Z}~,
\end{multline}
and, proceeding as previously, I find
\begin{equation}\label{ray_1110}
\sum_{m=1}^{\infty}K_{m0}^{+}K_{m,j}^{-}=
-4\exp[\imath k(s_{j}-s_{0})w/2]\int_{0}^{w}\frac{d\xi}{w}\exp(\imath ks_{0}\xi)\int_{0}^{w}
\frac{d\xi'}{w}\exp(-\imath ks_{j}\xi')\tau(\xi,\xi')
~,
\end{equation}
wherein
\begin{equation}\label{ray_1120}
\tau(\xi,\xi')=\sum_{m=1}^{\infty}\sin(k\alpha_{m}\xi)\sin(k\alpha_{m}\xi')
~,
\end{equation}
becomes, by virtue of the Poisson sum formula:
\begin{equation}\label{ray_1130}
\tau(\xi,\xi')=\frac{w}{4}\sum_{m=-\infty}^{\infty}\left[\delta(\xi-\xi'+mw)+\delta(\xi'-\xi+mw)-
\delta(\xi+\xi'+mw)-\delta(-\xi-\xi'+mw)\right]
~,
\end{equation}
whence
\begin{multline}\label{ray_1140}
\sum_{m=1}^{\infty}K_{m0}^{+}K_{m,j}^{-}=\\
-\frac{w}{4}\exp[\imath k(s_{j}-s_{0})w/2]\int_{0}^{w}\frac{d\xi}{w}\exp(\imath ks_{0}\xi)\int_{0}^{w}
\frac{d\xi'}{w}\exp(-\imath ks_{j}\xi')\delta(\xi-\xi')=-2\text{sinc}(\pi j w/d)
~,
\end{multline}
so that, finally:
\begin{equation}\label{ray_1150}
\widetilde{B}_{j}=
-\delta_{j,0}+\left(\frac{2wc^{i}}{\imath d}\right)\left(\frac{\sin(k2h)}{\cos(k 2h)-c^{i}\imath \sin(k  2h)}\right)\text{sinc}(\pi j w/d)~;~
\forall j\in \mathbb{Z}~.
\end{equation}

If one recalls that $B_{j}^{[0]}$ (see (\ref{ray_670}) is the zeroth-order $\epsilon-$ perturbation approximation of the Rayleigh theory amplitude $B_{j}$, {\it for normal incidence} (i.e., $s^{i}=0$ $\rightarrow$ $c^{i}=1$) I find
\begin{equation}\label{ray_1160}
B_{j}^{[0]}=\widetilde{B}_{j}=
-\delta_{j,0}+\left(\frac{2w}{\imath d}\right)\sin(k2h)\exp(\imath k 2h)\text{sinc}(\pi j w/d)~;~
\forall j\in \mathbb{Z}~.
\end{equation}
 This result shows that the Rayleigh and modal theories give rise to the same zeroth-order high frequency perturbation approximation (only) for normal incidence. This is as one might expect, since, in this case, the incident plane wave does not "see" the vertical side walls of the rectangular grating grooves, as is what is implicitly assumed in the full Rayleigh theory for this type of grating.
\clearpage
\subsection{Numerical results for gratings with grooves of rectangular shape via the modal theory as compared to the zeroth-order perturbation approximation deriving from this theory and to its counterpart deriving from the Rayleigh theory}
\begin{figure}[!ht]
  \begin{center}
    \subfloat[]{
      \includegraphics[width=0.5\textwidth]{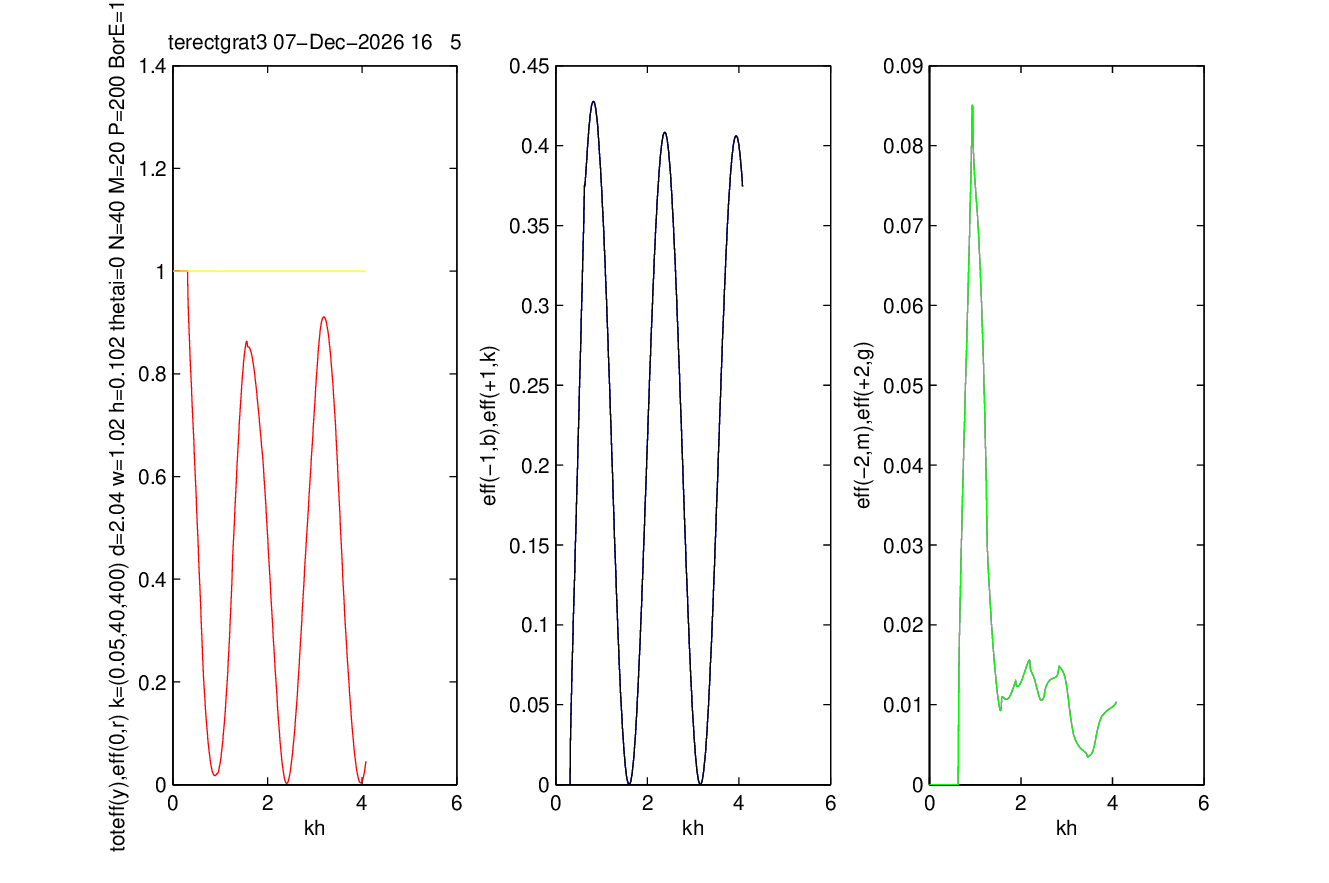}
                         }
    \subfloat[]{
      \includegraphics[width=0.5\textwidth]{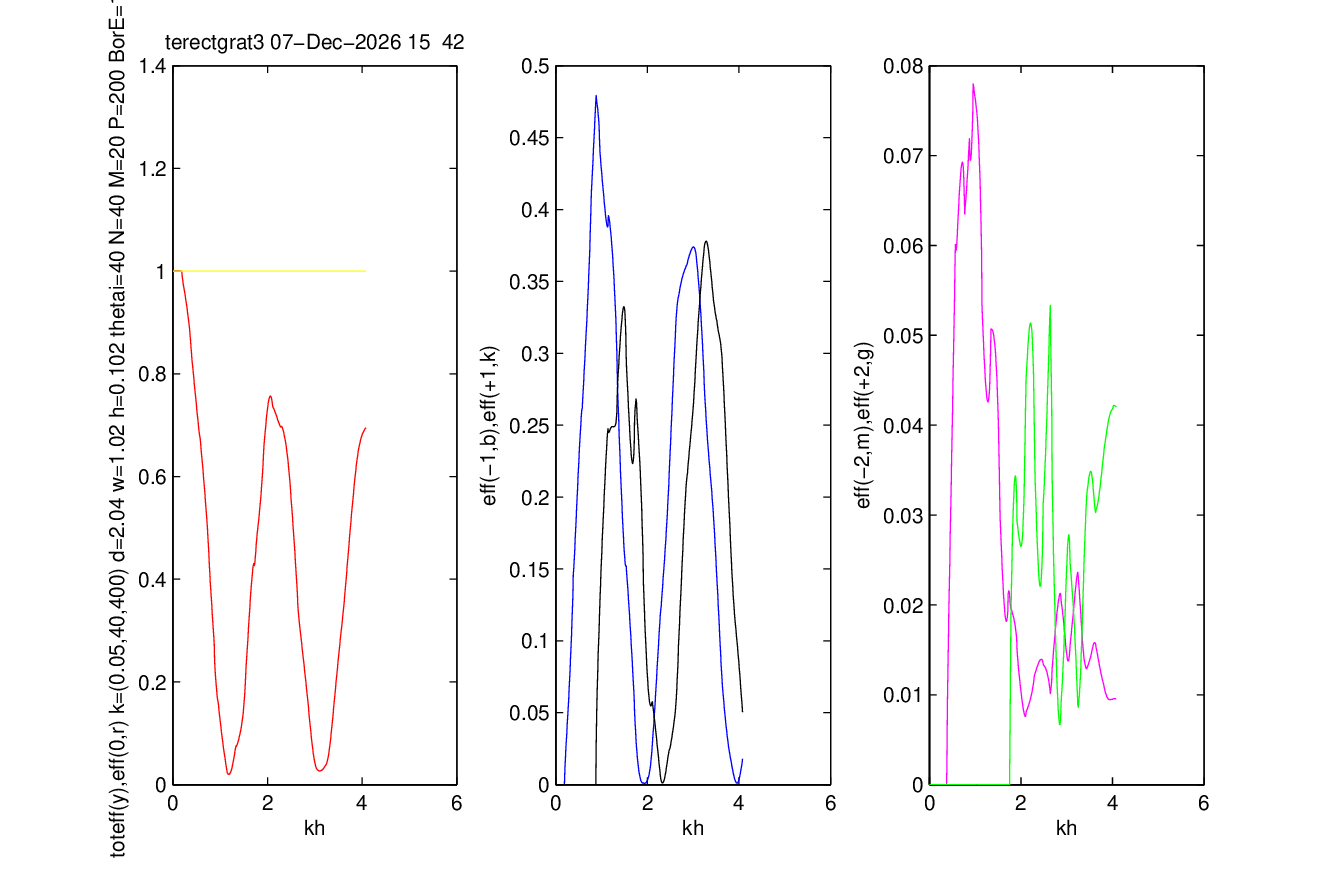}
                         }
\caption{Fluxes for a rectangular profile grating,~~$d=2.04,~~w=1.02,~~ h=0.102,~~M=20,~~N=40$:\\
(a) $\theta^{i}=0^{\circ},$  (b) $\theta^{i}=40^{\circ}$}
    \label{comp12}
  \end{center}
\end{figure}
\begin{figure}[!ht]
  \begin{center}
    \subfloat[]{
      \includegraphics[width=0.5\textwidth]{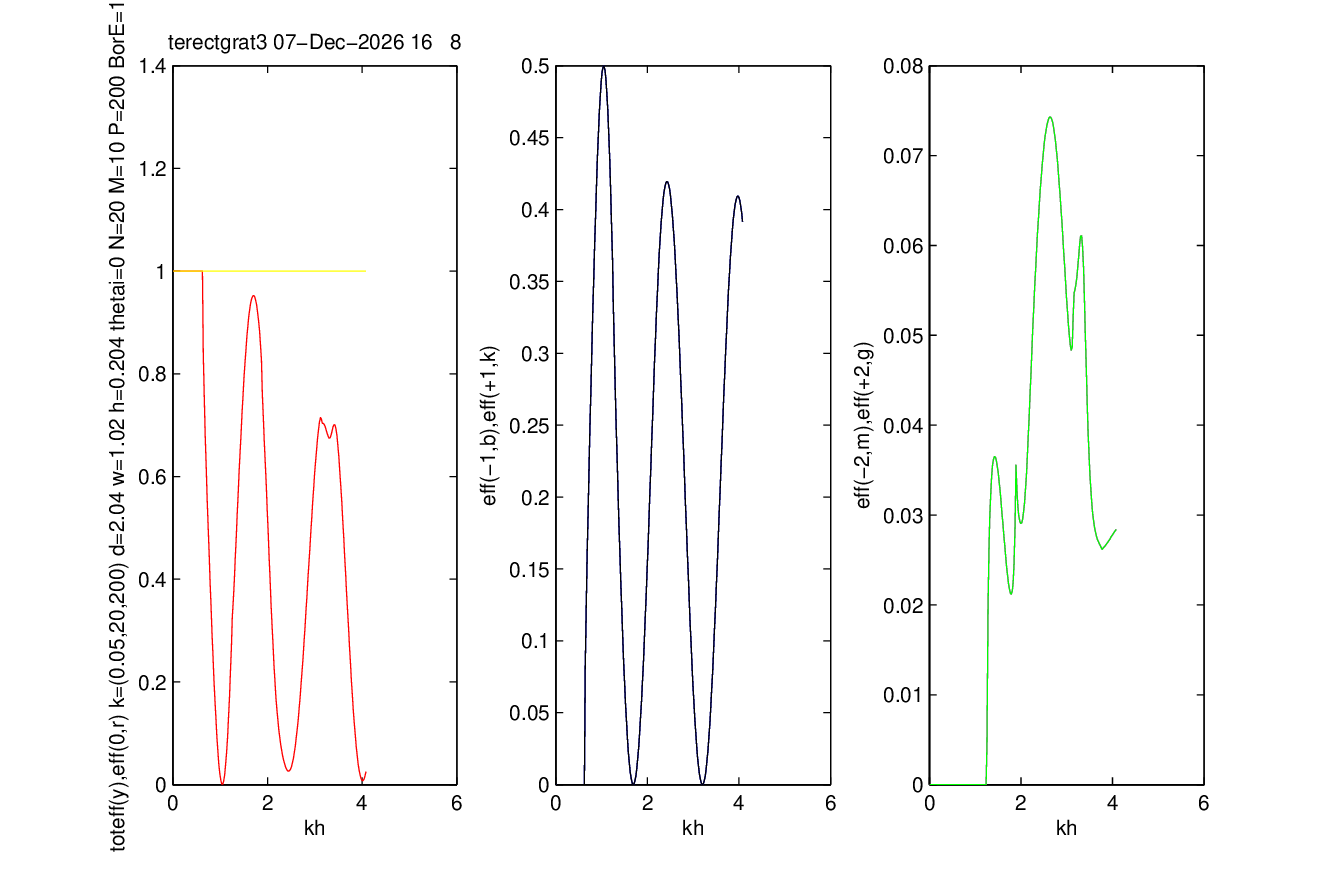}
                         }
    \subfloat[]{
      \includegraphics[width=0.5\textwidth]{terectgrat3-071226-1542.eps}
                         }
\caption{Fluxes for a rectangular profile grating,~~$d=2.04,~~w=1.02,~~ h=0.204,~~M=10,~~N=20$:\\
(a) $\theta^{i}=0^{\circ},$  (b) $\theta^{i}=40^{\circ}$}
    \label{comp13}
  \end{center}
\end{figure}
The above two figures show that the conservation of flux relation is satisfied by the modal theory predictions of the response of rectangular profile gratings, even for rather deep grooves and skew incidence. This  led me to have reasonable confidence in all the modal theory predictions that I present hereafter.

\begin{figure}[!ht]
  \begin{center}
      \includegraphics[width=0.5\textwidth]{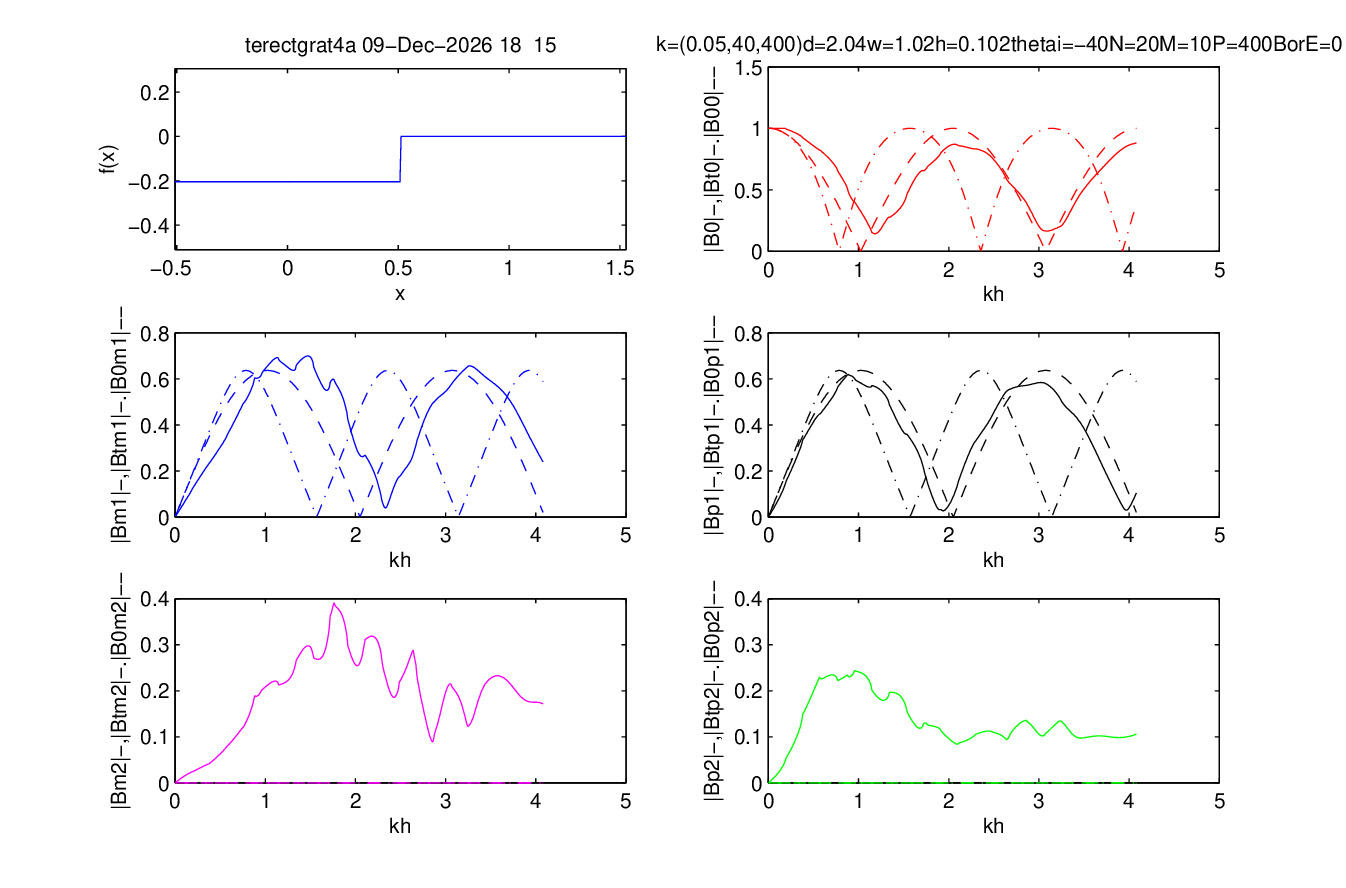}
\caption{Plane wave amplitudes for a rectangular profile grating,~~$d=2.04,~~w=1.02,~~ h=0.102,~~\theta^{i}=40^{\circ}, ~~M=20,~~N=40$. ------- full modal theory prediction,
- - - zeroth perturbation order prediction resulting from the Rayleigh theory, - . - . - . zeroth perturbation order prediction resulting from the modal theory.}
\label{comp14}
  \end{center}
\end{figure}
The above figure shows, for skew incidence, that the zeroth perturbation order predictions resulting from the modal theory are systematically dephased by a large amount from the corresponding full modal theory prediction as well as the zeroth perturbation order prediction resulting from the Rayleigh theory. This unsatisfactory result was also obtained in other computations, so that I conclude that the zeroth perturbation order modal theory predictions are, for some at present unexplained reason,  in error, albeit only for skew incidence, so that I preferred to replace them by the zeroth perturbation order perturbation order Rayleigh predictions in all that follows.
\begin{figure}[!ht]
  \begin{center}
    \subfloat[]{
      \includegraphics[width=0.4\textwidth]{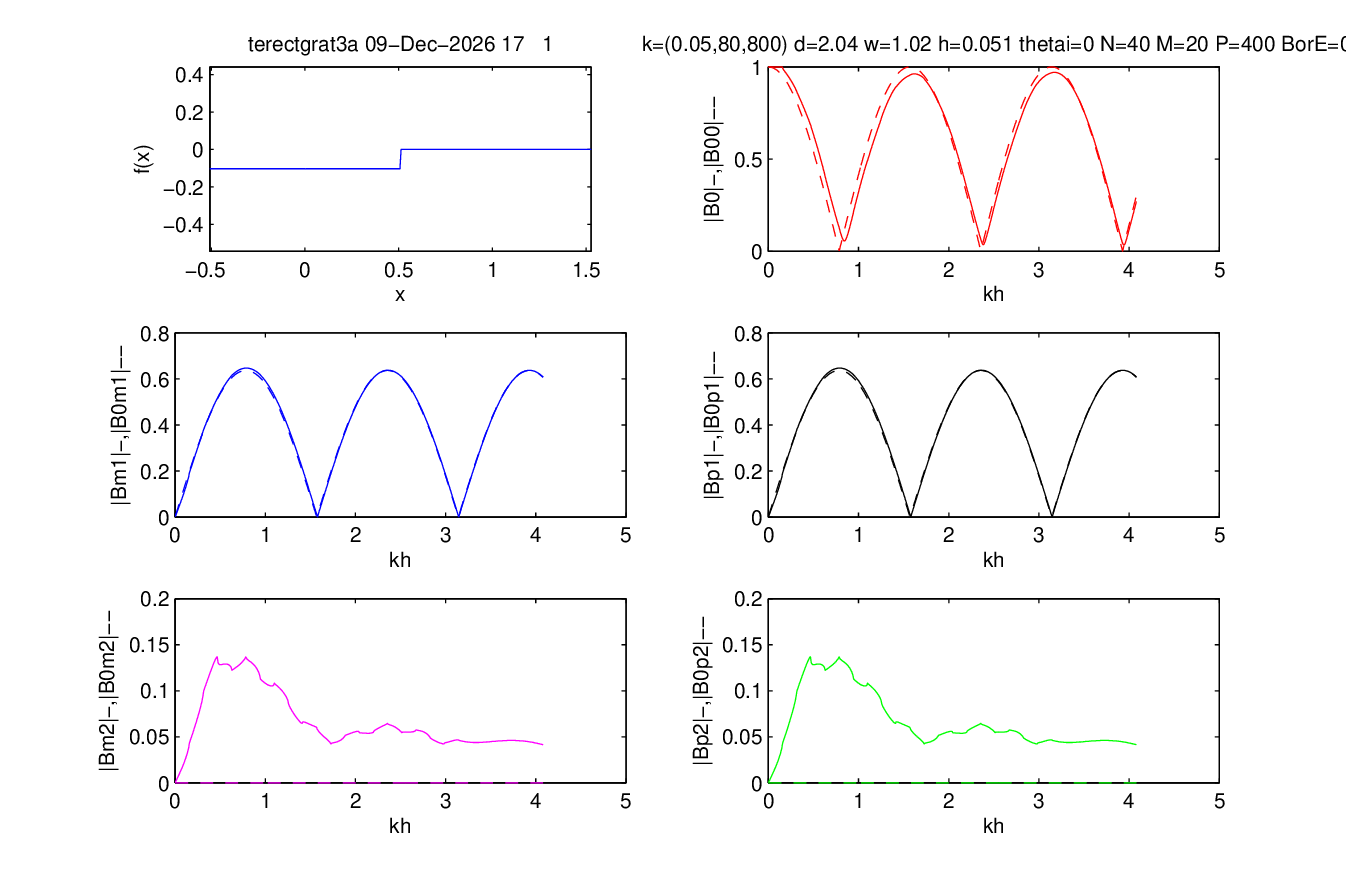}
                         }
    \subfloat[]{
      \includegraphics[width=0.4\textwidth]{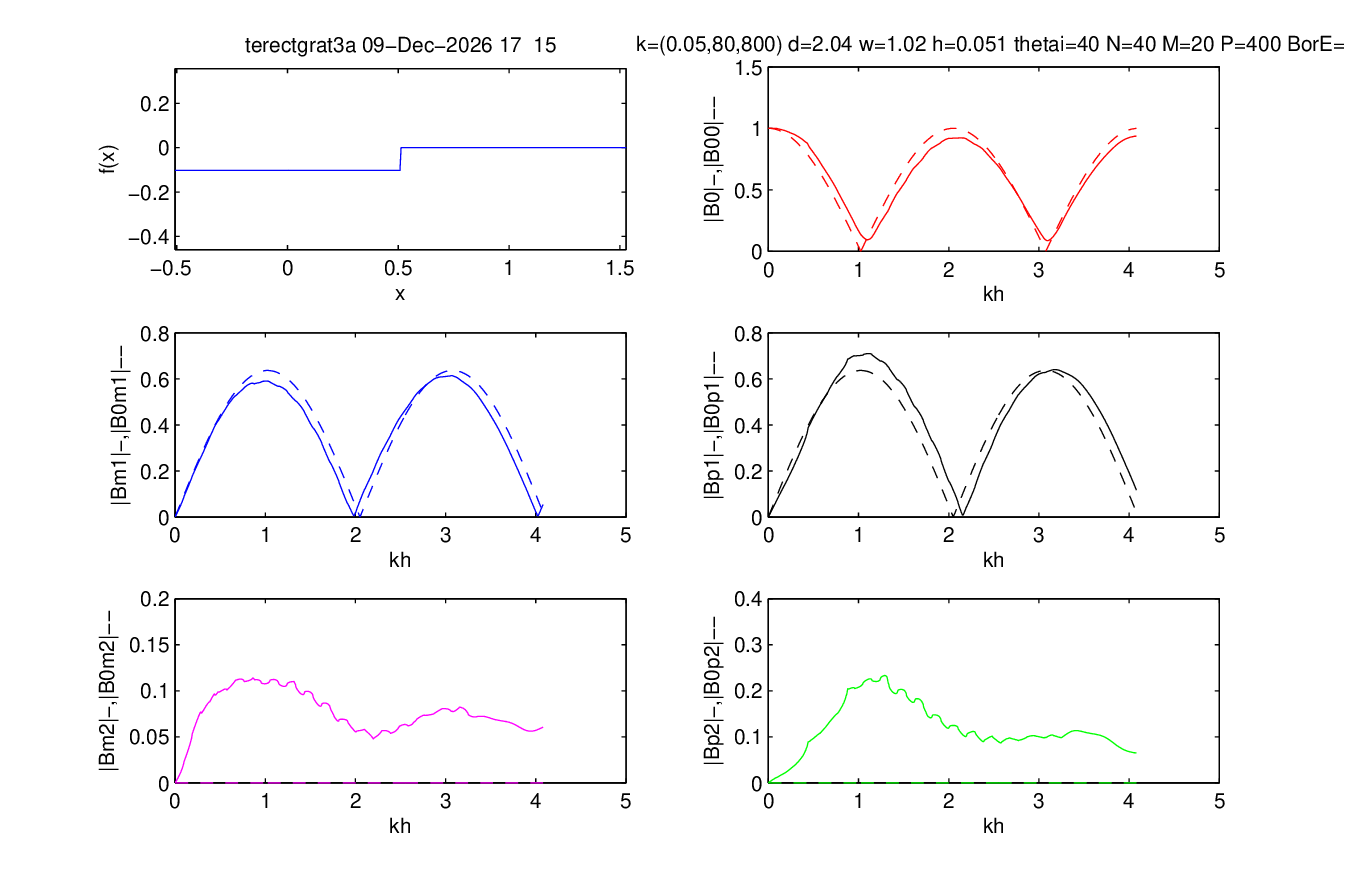}
                         }
\caption{Plane wave amplitudes for a rectangular profile grating,~~$d=2.04,~~w=1.02,~~ h=0.051,~~M=20,~~N=40$:\\
(a) $\theta^{i}=0^{\circ},$  (b) $\theta^{i}=40^{\circ}$}
    \label{comp15}
  \end{center}
\end{figure}
\begin{figure}[!ht]
  \begin{center}
    \subfloat[]{
      \includegraphics[width=0.4\textwidth]{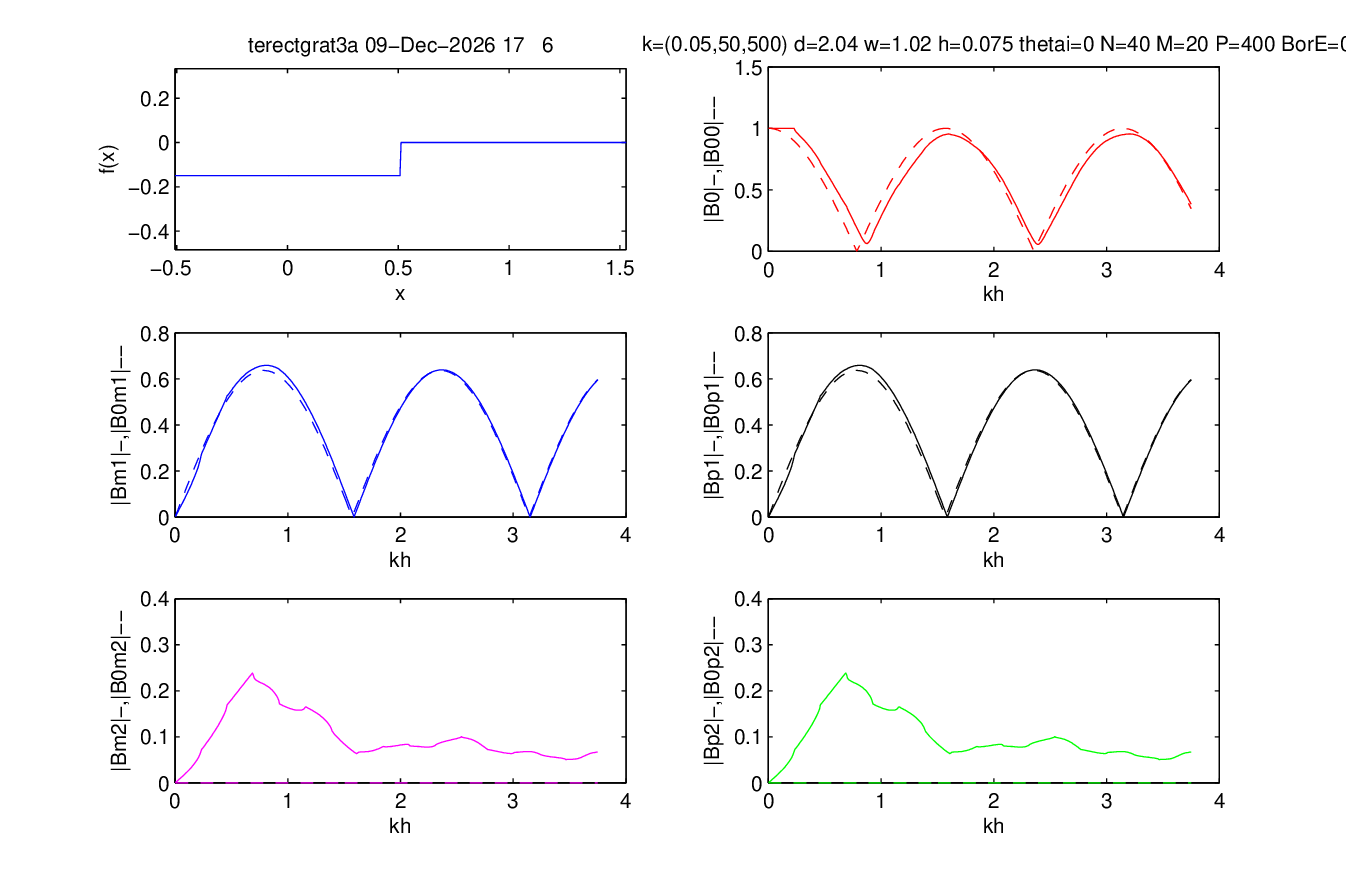}
                         }
    \subfloat[]{
      \includegraphics[width=0.4\textwidth]{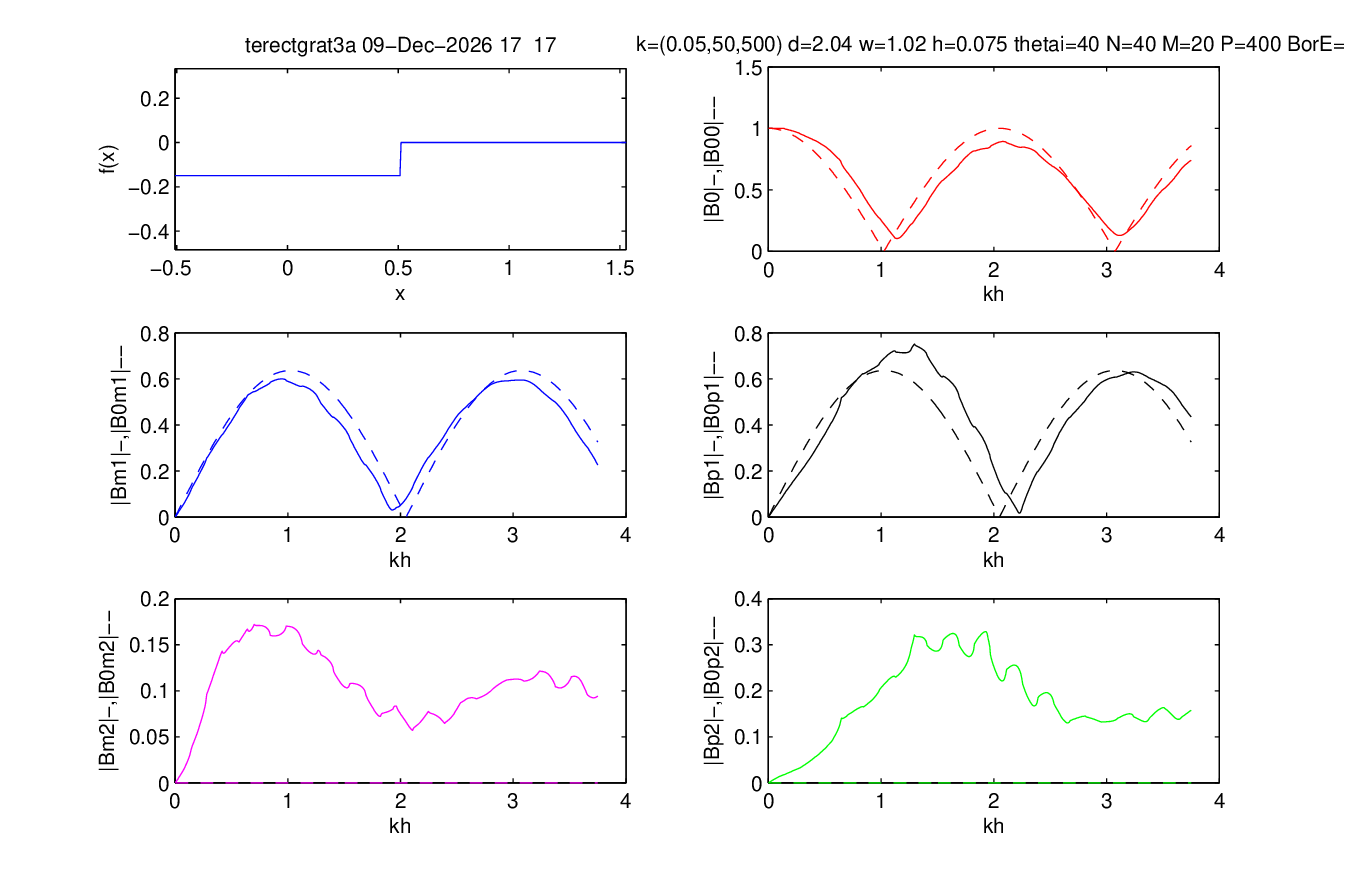}
                         }
\caption{Plane wave amplitudes for a rectangular profile grating,~~$d=2.04,~~w=1.02,~~ h=0.075,~~M=20,~~N=40$:\\
(a) $\theta^{i}=0^{\circ},$  (b) $\theta^{i}=40^{\circ}$}
    \label{comp16}
  \end{center}
\end{figure}
\begin{figure}[!ht]
  \begin{center}
    \subfloat[]{
      \includegraphics[width=0.4\textwidth]{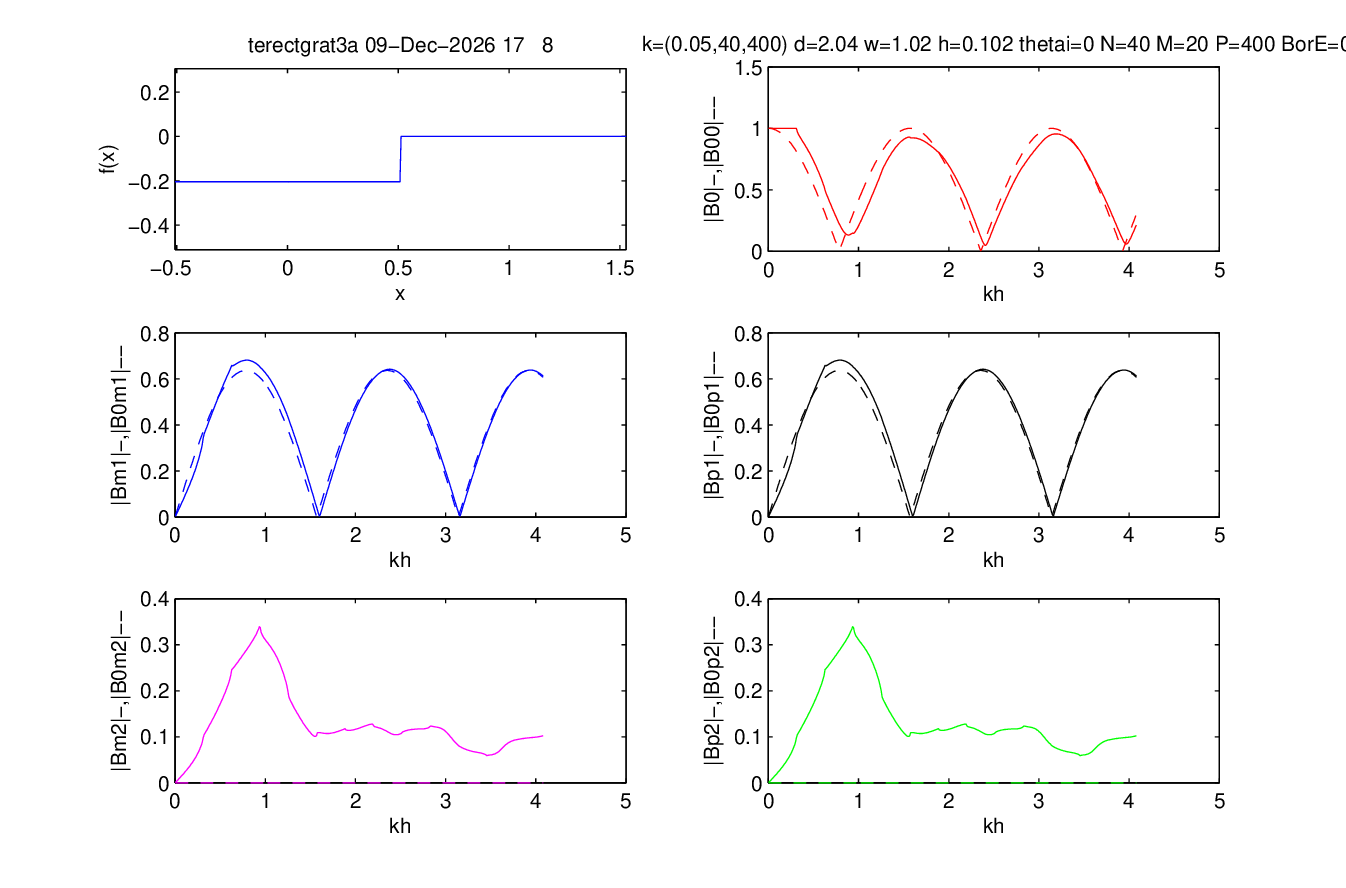}
                         }
    \subfloat[]{
      \includegraphics[width=0.4\textwidth]{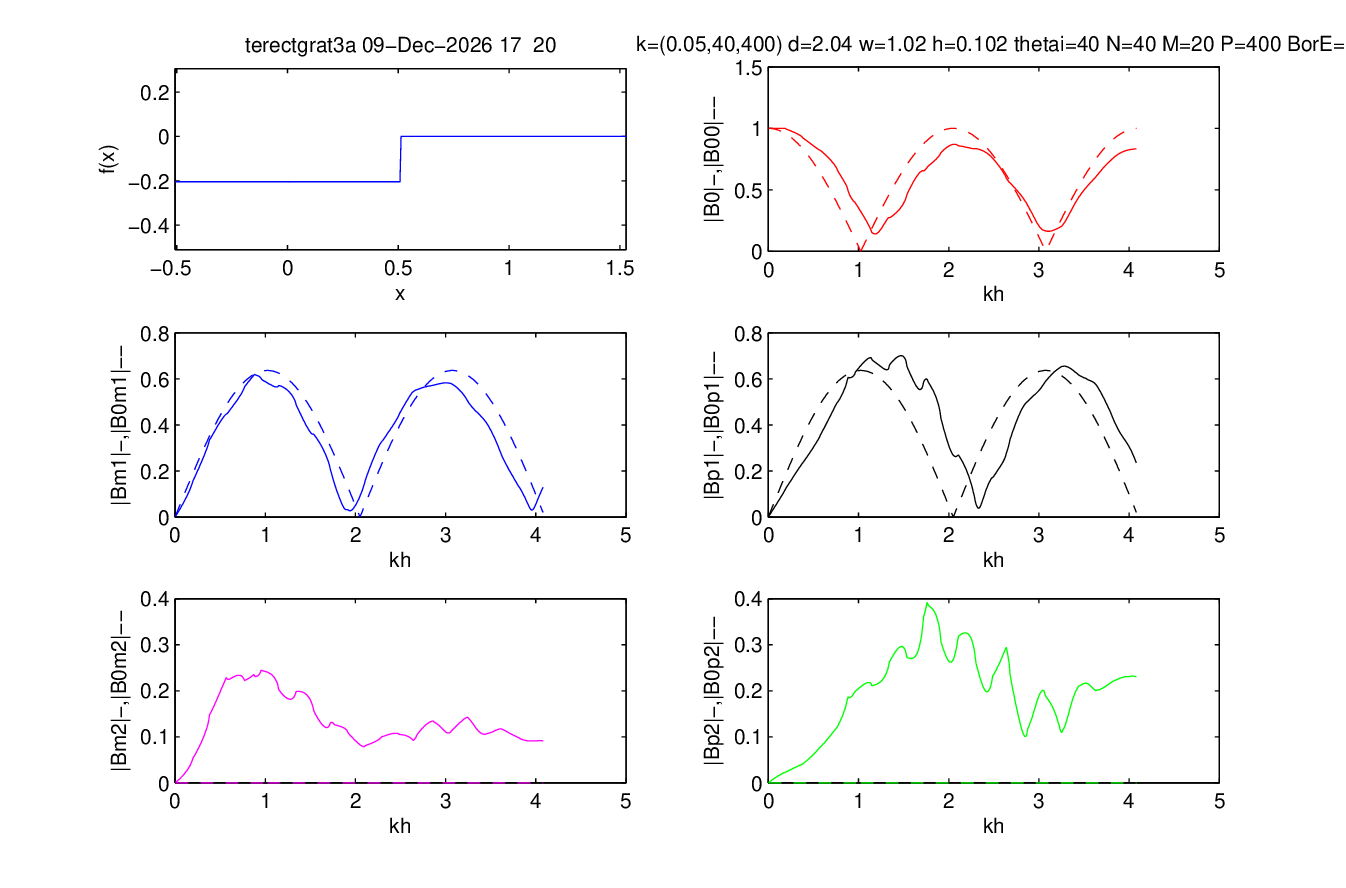}
                         }
\caption{Plane wave amplitudes for a rectangular profile grating,~~$d=2.04,~~w=1.02,~~ h=0.102,~~M=20,~~N=40$:\\
(a) $\theta^{i}=0^{\circ},$  (b) $\theta^{i}=40^{\circ}$}
    \label{comp17}
  \end{center}
\end{figure}
\clearpage
\begin{figure}[!ht]
  \begin{center}
    \subfloat[]{
      \includegraphics[width=0.4\textwidth]{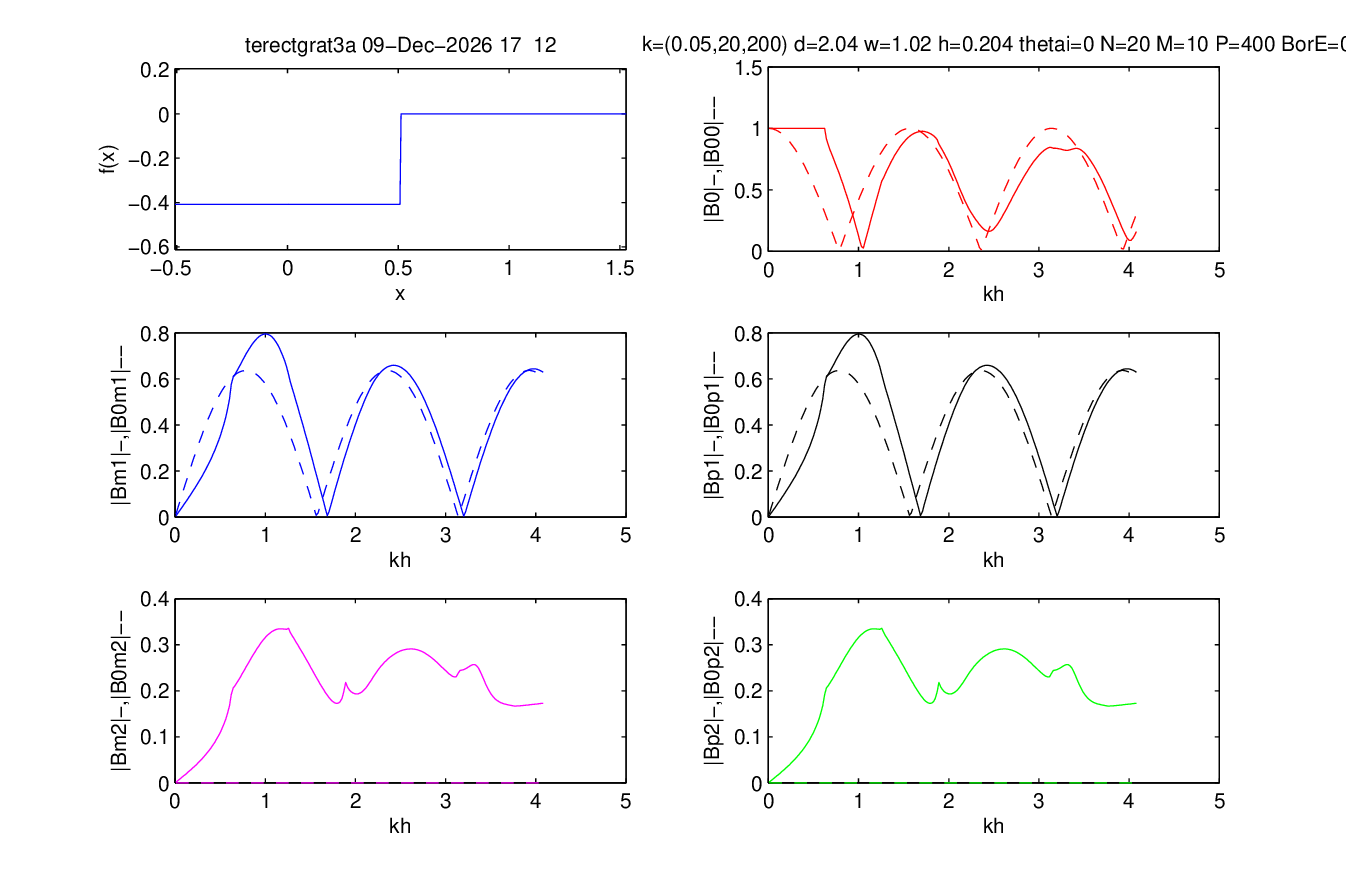}
                         }
    \subfloat[]{
      \includegraphics[width=0.4\textwidth]{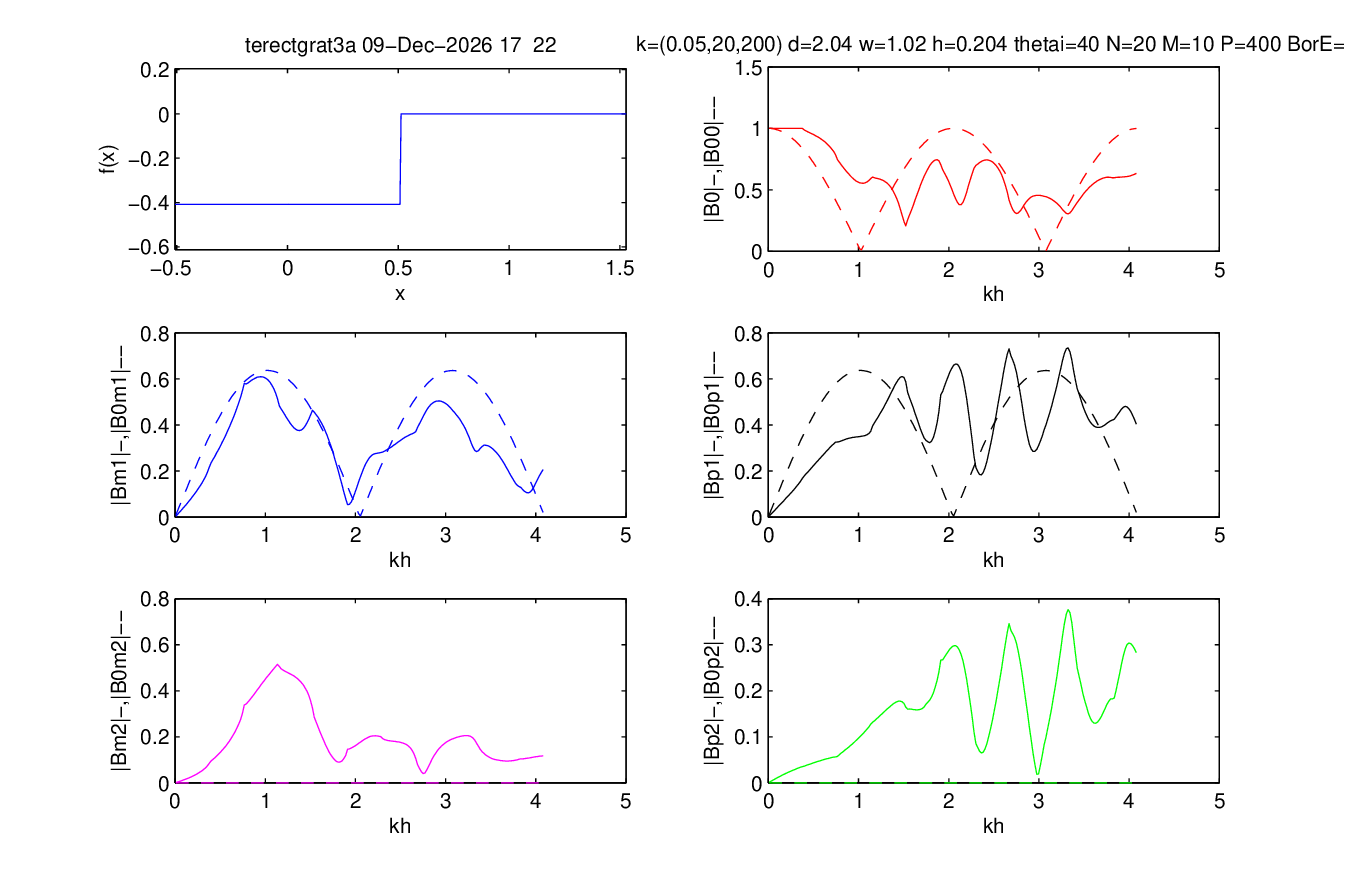}
                         }
\caption{Plane wave amplitudes for a rectangular profile grating,~~$d=2.04,~~w=1.02,~~ h=0.204,~~M=10,~~N=20$:\\
(a) $\theta^{i}=0^{\circ},$  (b) $\theta^{i}=40^{\circ}$}
    \label{comp18}
  \end{center}
\end{figure}
\newpage
The results concerning the plane wave amplitudes show that: 1) the comparison between the full modal and zeroth-order Rayleigh perturbation results is satisfactory for normal incidence, but only fair for skew incidence, 2) this is all the more pronounced the deeper are the grating grooves and/or the frequency is small, 3) the zeroth-order Rayleigh perturbation predictions are unsatisfactory for the deepest $h=.204$ grating at skew incidence, 4) the predictions of both the full modal and zeroth-order Rayleigh perturbation methods suggest a periodic behavior as a function of $kh$ for $|B_{0}|$, especially at normal, but also skew incidence, except for the deepest grating (at skew incidence). We shall show hereafter that this latter result is in agreement with Rayleigh's prediction in \cite{ra07} and with my own generalized Rayleigh zeroth-order perturbation theory.
%
\subsection{On the meaning of Rayleigh's introductory remarks and their extensions}
What Rayleigh terms 'Fresnel' principles' in \cite{ra07}  seems to signify that the rectangular groove grating can be visualized as a superposition of two horizontally-oriented perfectly-reflecting mirrors displaced vertically by distance $2h$, which, under the action of  an incoming vertical plane wave (i.e., $c^{i}=1$), produces two outgoing vertical reflected plane waves which interfere since the phase of one of these waves is in advance by $4kh$ with respect to that of the other wave. This picture reduces the action of the grating to that of an interferometer, thus taking no account of diffraction, and can only be valid for large mirror widths compared to the wavelength of the incoming wave.

More, precisely, since the grating is periodic (spatial period $d$) in the horizontal sense, it suffices to examine what happens in just one such period, assuming that the first mirror ($M_{1}$) occupies $z=-2h$ in the interval $-w/2<x<w/2$ and the second mirror ($M_{2}$) occupies $z=0$ in the interval $w/2<x<d-w/2$. Thus, the width of $M_{1}$ is $w$, and that of $M_{2}$ is $d-w$. The total field in $0<x<d$ is composed of the incoming (incident) wave and the outgoing (reflected wave)
\begin{equation}\label{ray_1200}
u(x,z)=\exp(-ikz)+(R_{1}+R_{2})\exp(ikz)
~,
\end{equation}
with $R_{2}$ simply equal to the portion of the width of $M_{2}$ with respect to $d$, i.e.,
$R_{2}=-(d-w)/d$, the minus sign being due to the assumed TE polarization of the excitation. Since, concerning $M_{1}$, the wave has to travel a distance $2h$ downwards and an equal distance upwards before attaining $z=0$ where it combines with the reflected wave emerging from $M_{2}$, it is in advance of phase by the amount $2kh+2kh=4kh$, which means that $R_{1}=-\frac{w}{d}\exp(\imath 4kh)$. It ensues that the global reflection coefficient of the reflected ($\exp(ikz)$ wave in (\ref{ray_1200}) is
\begin{equation}\label{ray_1210}
R=R_{1}+R_{2}=-\frac{(d-w)}{d}-\frac{w}{d}\exp(\imath 4kh)~.
\end{equation}
Rayleigh then assumes that $w=d/2$ so that both mirrors have the same width $d/2$. It ensues that
\begin{equation}\label{ray_1220}
R=R_{1}+R_{2}=-\frac{1}{2}-\frac{1}{2}\exp(\imath 4kh)~,
\end{equation}
which, due to his assumption about the quarter wavelength depth of the grating grooves, amounts to $kh=\pi/4$, and leads to

\begin{equation}\label{ray_1230}
R=-\frac{1}{2}-\frac{1}{2}\exp(\imath \pi)=-\frac{1}{2}+\frac{1}{2}=0~,
\end{equation}
which is another way of saying (as written by Rayleigh) that the vertically-reflected wave vanishes (under his assumed conditions).

In \cite{ra07}, Rayleigh writes "...this conclusion is approximately correct and could be verified by experiment". However, the experimental results of La Casce and Tamarkin \cite{lt56} apply only to gratings with sinusoidal profiles and those of Wirgin and Deleuil \cite{wd69}, although applying to gratings with rectangular grooves, do not satisfy the condition $kd>>2\pi$. Thus, the question of how accurate is the conclusion expressed by (\ref{ray_1230}) is, at this stage, open.

It turns out that the answer to this question is, to a large extent, provided by the $\epsilon$-perturbation analysis originated by Rayleigh in \cite{ra96} for sinusoidal gratings, and generalized by myself to other grating profiles in \cite{wi26a}. In fact, I applied it to gratings whose grooves have the rectangular shape although this is not possible beyond the zeroth perturbation order. The corresponding analysis was given in section \ref{zeroth} and led to the following result:
\begin{equation}\label{ray_1240}
B_{0}^{[0]}=-\left(\frac{d-w}{d}\right)-\frac{w}{d}
\exp(\imath 4kh)~,
\end{equation}
when
\begin{equation}\label{ray_1250}
u(x,z)=\exp(\imath kz)+B_{0}^{[0]}\exp(ikz)+\text{terms involving} ~B_{\pm 1}^{[0]}, B_{\pm 2}^{[0]},...~,
\end{equation}
whence $B_{0}^{[0]}=R$ and $B_{0}^{[0]}=R=0$ when $w=d/2$, which fact is in agreement with Rayleigh's conclusion that the "regularly-reflected" wave vanishes (under the conditions: $c^{i}=1$, $kd>>1$, $w=d/2$ and $kh=\pi/4$). For further reference I rewrite this conclusion as follows:
\begin{equation}\label{ray_1255}
B_{0}^{[0]}=0~~;~~s^{i}=0,~kd>>2\pi,~w=d/2,~kh=\pi/4~.
\end{equation}

However, the total-reflected (i.e., diffracted) wavefield (which involves $B_{\pm 1}^{[0]}, B_{\pm 2}^{[0]},...$ does not vanish under these conditions since (as shown in sect. \ref{zeroth})
\begin{equation}\label{ray_1260}
B_{j\ne 0}^{[0]}=-\frac{w}{d}
\left(\exp(\imath 4c^{i}kh)-1\right)\text{sinc}(\pi jw/d)~,
\end{equation}
which, under the assumptions $c^{i}=1$, $w=d/2$ and $kh=\pi/4$, becomes
\begin{equation}\label{ray_1270}
B_{j\ne 0}^{[0]}=\text{sinc}(\pi j/2)~.
\end{equation}

A question of some importance is: if, as Rayleigh writes, the reflected (i.e., diffracted) wavefield disappears, then the flux (or energy) associated with this wavefield should likewise disappear, which is in violation with the conservation of flux (energy) relation (\ref{ray_194}). In \cite{wi26a} I showed, as concerns the zeroth-order $\epsilon$-perturbation scheme, that the  conservation relation reduces to:
\begin{equation}\label{ray_1290}
\mathfrak{F}^{(0)}=\sum_{j=-\infty}^{\infty}|B_{j}^{(0)}|^{2}~,
\end{equation}
which, on account of $B_{0}^{[0]}=0$ and (\ref{ray_1270}, (\ref{ray_1290}) takes the form
\begin{equation}\label{ray_1300}
\mathfrak{F}^{(0)}=\sum_{j=-\infty, j\ne 0}^{\infty}|B_{j}^{(0)}|^{2}=
\sum_{j=-\infty, j\ne 0}^{\infty}\left(\frac{\sin(j\pi/2)}{(j\pi/2}\right)^{2}=
\frac{8}{\pi^{2}}\sum_{j=1}^{\infty}\frac{1}{(2j-1)^{2}}=1~.
\end{equation}
This result \cite{ho57} shows that, in reality, flux (energy) {\it is conserved} in the context of Rayleigh's high-frequency prediction.

The second somewhat intriguing prediction in Rayleigh's introduction to \cite{ra07} is easier to address. He remains in the situation of normal incidence (i.e., $s^{i}=0$), and writes that, for $d<\lambda$ (i.e., $kd<2\pi$ or $kh<2\pi h/d)$), "...there are no lateral spectra and the whole of the incident energy is necessarily thrown into the regular reflection which is necessarily total...", the translation of which is
\begin{equation}\label{ray_1310}
|B_{0}|^{2}=1~~;~~kd<2\pi,~s^{i}=0,~\forall h~.
\end{equation}
To explain the origin of (\ref{ray_1310}), recall that: $s_{n}=s^{i}+2n\pi/kd=2n\pi/kd$, so that $s_{0}=0$ and $|s_{|n|>0}|>1$, the consequence of which is $c_{0}=1$ and $\Re c_{|n|>0}=\Re[\sqrt(1-s_{|n|>0}^{2})]=0$, so that Rayleigh's conservation of flux relation (\ref{ray_194}) reduces to none other than (\ref{ray_1310}) thus confirming Rayleigh's assertion.

Finally, I consider to what extent Rayleigh's two predictions, embodied in (\ref{ray_1255}) and (\ref{ray_1310}), are confirmed by the {\it numerical} results.

Consider (\ref{ray_1310}) first. The question I address is: is the theoretical prediction, for normal incidence of a plane wave on a reflection grating with rectangular grooves: $|B_{0}|=1$ for $kd<2\pi\Leftrightarrow 2\pi h/d>kh$ regardless of the particular values of $h$, validated by my numerical predictions deriving from the {\it modal theory}~? The answers, based on what is shown in figs. \ref{comp15}-\ref{comp18}, are 'yes'.

Next, consider (\ref{ray_1240}) which I re-write as:
\begin{equation}\label{ray_1330}
B_{0}^{[0]}=b_{1}+b_{2}+\exp(i\phi)~,
\end{equation}
wherein:
\begin{equation}\label{ray_1340}
b_{1}=-(\frac{d-w)}{d}~~,~~b_{2}=-\frac{w}{d}~~,~~\phi=4c^{i}kh
~,
\end{equation}
by which  I find that not only is $|B_{0}^{[0]}|^{2}=b_{1}^{2}+b_{2}^{2}+2b_{1}b_{2}\cos(\phi)$ a periodic function of $\phi$, but also that $|B_{0}^{[0]}|$ has extrema for $kh=l\frac{\pi}{4c^{i}}~;~l=0,1,2,...$. In particular:
\begin{equation}\label{ray_1350}
|B_{0}^{[0]}|\Big|_{\phi=l\pi}=\delta_{l,2p}+|-1+2w/d|\delta_{l,2p+1}~;~p=0,1,2....~~.
\end{equation}
My numerical results, which, in figs. \ref{comp15}-\ref{comp18}, compare the modal theory ($|B_{0}|$) to zeroth-order $\epsilon$-perturbation ($|B_{0}^{[0]}|$) responses, are relative to the two cases: (a) $w/d=1/2$, $\theta^{i}=0^{\circ}\Rightarrow c^{i}=0$, and (b) $w/d=1/2$, $\theta^{i}=40^{\circ}\Rightarrow c^{i}=0.766$, so that the extrema of $|B_{0}^{[0]}|$ should occur and take on the following values in case (a)
\begin{equation}\label{ray_1360}
|B_{0}^{[0]}|\Big|_{kh=.7854l}=1\delta_{l,2p}+0\delta_{l,2p+1}~;~p=0,1,2....~~,
\end{equation}
and in case (b)
\begin{equation}\label{ray_1370}
|B_{0}^{[0]}|\Big|_{kh=1.025l}=1\delta_{l,2p}+0\delta_{l,2p+1}~;~p=0,1,2....~~.
\end{equation}
These predictions are subject to the sole restriction that $kd>>2\pi$ so that it can be anticipated that the quality of the approximation to which they correspond will lessen as $kd$ decreases. That this is true is confirmed for $|B_{0}^{[0]}|\Big|_{kh=.7854}$, as is shown in the table below.
\\\\
\begin{equation}\label{ray_1380}
\begin{tabular}{|c|c|c|c|c|c|}
  \hline
  $h$ & $d$ & $kd$ \text{at} $(kh)_{pre}^{(0)}=\pi/4$ & $(kh)_{pre}^{(0)}$  & $(kh)_{num}$  & \text{fig.} \\
  \hline
  .051 & 2.04 & 31.4 & .785 & .850 & \ref{comp15}(a) \\
  .075 & 2.04 & 21.4 & .785 & .867 & \ref{comp16}(a) \\
  .102 & 2.04 & 15.7 & .785 & .883 & \ref{comp17}(a) \\
  .204 & 2.04 & 7.85 & .785 & 1.05 & \ref{comp18}(a) \\
  \hline
\end{tabular}
\end{equation}
\\\\
Moreover, the four figures confirm the predictions, which constitute extensions of those of Rayleigh in \cite{ra07}: 1) the periodic nature of $|B_{0}^{[0]}|$ as a function of $c^{i}kh$, 2) the extrema of $|B_{0}^{[0]}|\Big|_{kh=.7854l}$ and $|B_{0}^{[0]}|\Big|_{kh=1.025l}$ oscillating between zero and one, and 3) the degradation of the quality of these predictions as $kd$ decreases. Overall, the predictive capacity, both qualitative and quantitative, of the perturbative $|B_{0}^{[0]}|$ is quite acceptable, as shown by the comparisons to their modal theory counterparts $|B_{0}|$ over a rather large range of rectangular groove depths, all the more so, the closer the incident angle is to zero.
\section{Conclusions}
The opening remarks in Rayleigh's second publication \cite{ra07} on diffraction gratings, whose purpose was to show that diffraction phenomena should be treated mathematically as boundary value problems in the manner of his first publication (on diffraction gratings) \cite{ra96}, were: 1) relative to reflection gratings whose grooves are of rectangular shape, and 2) essentially based on a heuristic theory (named by him 'Fresnel's principles'), presumably applicable only when the grating period is small relative to the wavelength. Unfortunately, neither of these publications show, for grooves of general (and in particular rectangular) shape, (a) how to express mathematically the heuristic theory, (b) nor how the latter is related to his boundary value theory, nor (c) give concrete indications on the domains of validity of these two theories.

My objective in \cite{wi26a} was to extend Rayleigh's boundary value theory to gratings whose grooves are of arbitrary shape and to show that the plane wave amplitudes of this theory can be obtained either numerically by solving an infinite-order linear system of equations (which I call the 'full Rayleigh method'), or in explicit mathematical manner, by means of a high frequency (which I named '$\epsilon-$') perturbation method.

Tasks (b) and (c) were addressed in the present contribution, and I now reveal (thereby providing the answer to (a)) that the heuristic theory to which Rayleigh referred is expressible by none other than the zeroth-order $\epsilon-$ perturbation solution extracted from the Rayleigh theory. Moreover, I showed herein that the first and second order $\epsilon-$ perturbation solutions constitute improvements of their zeroth-order counterparts, but that it is not possible to go beyond the zeroth-order for gratings whose grooves (such as those of rectangular shape) have vertical segments.

I focused on Rayleigh's perturbation analysis because it is the most complete to date to explain {\it mathematically} many of the unique features (such as the 'blaze effect' \cite{wd69}) of diffraction gratings. His full-blown theory and perturbation analysis can easily be extended to Neumann reflection and transmission boundary conditions.
\newpage

\end{document}